\documentclass[a4paper,fleqn]{cas-dc}

\ExplSyntaxOn
\cs_set:Npn \__first_footerline:
{
  \group_begin:
  \small
  \sffamily \__short_authors: :~
  { \rmfamily \itshape Accepted~manuscript,~Journal~of~Network~and~Computer~Applications,~23~December~2026%
  }
  \group_end:
}

\RenewDocumentEnvironment { Abstract } { o }
{
  \group_begin:
  \IfNoValueTF { #1 } { }
  { \tex_gdef:D \abstractname { #1 } }
  \parindent 0pt
  \box_if_empty:NTF \g_stm_key_box
  { \leftskip = .35 \textwidth }
  {
    \dim_gset:Nn \l_tmpa_dim { \box_ht:N \g_stm_key_box }
    \dim_gadd:Nn \l_tmpa_dim { \box_dp:N \g_stm_key_box }
    \leftskip .35\textwidth
    \hspace*{-.35 \textwidth }
    \noindent\hbox_overlap_right:n { \box \g_stm_key_box }
    \skip_vertical:n { - \l_tmpa_dim }
  }
  \noindent \abstractname \par
  \skip_vertical:n { -4pt}
  \noindent \rule{.65\textwidth}{.2pt}\par \footnotesize
  \ignorespaces \everypar { \parindent=1.5em }
}
{ \par \group_end: }
\ExplSyntaxOff

\usepackage[numbers,sort&compress]{natbib}
\usepackage{silence}
\usepackage{placeins}
\usepackage{tabulary}
\usepackage{enumitem}
\usepackage{float}

\usepackage{xcolor}
\usepackage{soul}

\usepackage{algorithm}
\usepackage{algpseudocode}
\usepackage{multicol}
\usepackage{amsmath}
\usepackage{amssymb}
\usepackage{mathtools}
\usepackage{caption}
\makeatletter\newenvironment{algobox}[1][htb]{\@float{figure}[#1]}{\end@float}\makeatother
\algnewcommand\algorithmicinput{\textbf{Input:}}
\algnewcommand\algorithmicoutput{\textbf{Output:}}
\algnewcommand\Input{
\item[\algorithmicinput]}
\algnewcommand\Output{
\item[\algorithmicoutput]}

\usepackage{supertabular}

\usepackage[T1]{fontenc}
\usepackage{array}
\usepackage{booktabs}
\usepackage{tabularx}
\usepackage{ragged2e}
\usepackage{xurl}
\usepackage{mdframed}
\usepackage{needspace}

\usepackage{tikz}
\usetikzlibrary{positioning,fit,backgrounds,arrows.meta,calc}
\definecolor{fgClient}{HTML}{009E73}  %
\definecolor{fgTpp}{HTML}{E69F00}     %
\definecolor{fgBank}{HTML}{0072B2}    %
\definecolor{fgAccent}{HTML}{D55E00}  %
\definecolor{fgInk}{HTML}{333333}     %
\definecolor{fgGrey}{HTML}{6E7377}    %

\tikzset{
  fgcard/.style={draw, line width=0.7pt, rounded corners=2.5pt, fill=white,
                 align=center, inner sep=5pt, text=fgInk},
  fgband/.style={rounded corners=4pt, line width=0.6pt},
  fgtag/.style={font=\scriptsize\bfseries, text=white, inner sep=2.5pt,
                rounded corners=2pt},
  fgaccentbox/.style={draw=fgAccent, dash pattern=on 2pt off 1.5pt,
                      rounded corners=2pt, fill=fgAccent!8, align=center,
                      inner sep=3pt, font=\scriptsize\bfseries, text=fgAccent!75!black},
  fgflow/.style={->, line width=0.7pt, fgInk, rounded corners=1pt},
  fgdflow/.style={->, line width=0.7pt, fgInk, densely dashed},
  fglab/.style={font=\scriptsize, text=fgInk, align=center, inner sep=1.5pt},
  fgnum/.style={circle, fill=fgBank, text=white, font=\scriptsize\bfseries,
                inner sep=0pt, minimum size=3.4mm},
}

\usepackage{amsthm}
\theoremstyle{plain}
\newtheorem{theorem}{Theorem}%
\theoremstyle{definition}
\newtheorem{remark}{Remark}%
\newtheorem{definition}{Definition}%
\newtheorem{game}{Game}%

\usepackage{enumitem}
\setlist[itemize]{
  leftmargin=0pt,
  itemindent=0pt,
  labelwidth=0pt,
  labelsep=0.5em,
  align=left,
  nosep,
  after=\vspace{0\baselineskip}
}
\def\tsc#1{\csdef{#1}{\textsc{\lowercase{#1}}\xspace}}
\tsc{WGM}
\tsc{QE}
\tsc{EP}
\tsc{PMS}
\tsc{BEC}
\tsc{DE}

\makeatletter
\let\nipok@font@warning\@font@warning
\let\@font@warning\@font@info
\let\nipok@orig@fussy\fussy
\renewcommand{\fussy}{\nipok@orig@fussy\hbadness=10000\hfuzz=1000pt}
\makeatother
\AtBeginEnvironment{algorithmic}{\hbadness=10000\hfuzz=1000pt}
\newlength{\casparindent}\AtBeginDocument{\setlength{\casparindent}{\parindent}}
\AfterEndEnvironment{algorithmic}{\setlength{\parindent}{\casparindent}}
\AtBeginEnvironment{tabularx}{\hbadness=10000\hfuzz=1000pt}
\usepackage[none]{hyphenat}
\usepackage{etoolbox}

\hypersetup{pdfauthor={Dong Bui-Huu, Thang Trinh-Cao, Vinh Pham-An, Tan Le-Nhat, Khuong Nguyen-An},
  pdfsubject={Journal of Network and Computer Applications, accepted for publication 23 December 2026},
  pdfkeywords={NIPoK-SE framework; End-to-End Authentication; Zero-Knowledge Proofs (ZKPs); OAuth 2.0 Authorization; Open Banking APIs Security; Privacy-Preserving Authentication}}
\newenvironment{textpart}{\par}{\par}
\newenvironment{floatpart}{}{}
\begin{document}
\hypersetup{hypertexnames=false}

\newcommand{\Adversary}{\mathcal{A}}
\newcommand{\Simulator}{\mathsf{Sim}}
\newcommand{\Reduction}{\mathcal{R}}
\newcommand{\Customer}{\mathsf{Customer}}
\newcommand{\Bank}{\mathsf{Bank}}
\newcommand{\TPP}{\mathsf{TPP}}
\newcommand{\Prover}{\texttt{Prover}}
\newcommand{\Verifier}{\texttt{Verifier}}

\newcommand{\IDScheme}{\mathcal{ID}}
\newcommand{\NIDScheme}{\mathcal{NID}}
\newcommand{\Sig}{\mathcal{S}}

\newcommand{\pp}{\mathsf{pp}}
\newcommand{\pk}[1]{\mathsf{pk}_{#1}}
\newcommand{\sk}[1]{\mathsf{sk}_{#1}}
\newcommand{\Proof}{\pi}
\newcommand{\signature}{\sigma}
\newcommand{\accesstoken}{\mathsf{AT}}
\newcommand{\authcode}{\mathsf{AC}}
\newcommand{\com}{\mathsf{com}}
\newcommand{\ch}{\mathsf{ch}}
\newcommand{\resp}{\mathsf{resp}}

\newcommand{\algprover}{\mathsf{Prover}}
\newcommand{\algverifier}{\mathsf{Verifier}}
\newcommand{\algkeygen}{\mathsf{KeyGen}}
\newcommand{\algsign}{\mathsf{Sign}}
\newcommand{\algverify}{\mathsf{Verify}}

\newcommand{\cmdRegister}{\mathsf{Register}}
\newcommand{\cmdRegistered}{\mathsf{Registered}}
\newcommand{\cmdAuthRequest}{\mathsf{AuthRequest}}
\newcommand{\cmdProve}{\mathsf{Prove}}
\newcommand{\cmdProofVerified}{\mathsf{ProofVerified}}
\newcommand{\cmdAuthenticated}{\mathsf{CustomerAuthenticated}}
\newcommand{\cmdIssueAC}{\mathsf{IssueAC}}
\newcommand{\cmdACIssued}{\mathsf{ACIssued}}
\newcommand{\cmdACForward}{\mathsf{ACForward}}
\newcommand{\cmdACReceived}{\mathsf{ACReceived}}
\newcommand{\cmdSign}{\mathsf{Sign}}
\newcommand{\cmdACSign}{\mathsf{ACSign}}
\newcommand{\cmdSigned}{\mathsf{Signed}}
\newcommand{\cmdACSigned}{\mathsf{ACSigned}}
\newcommand{\cmdIssueAT}{\mathsf{IssueAT}}
\newcommand{\cmdATIssued}{\mathsf{ATIssued}}
\newcommand{\cmdATSign}{\mathsf{ACSign}}
\newcommand{\cmdATSigned}{\mathsf{ACSigned}}

\newcommand{\uniformly}{\xleftarrow{\$}}
\newcommand{\negl}{\mathsf{negl}}

\newcommand{\condprob}[2]{\Pr\left[\begin{array}{l}#1\end{array}\;\middle\vert\;\begin{array}{l}#2\end{array} \right]}

\newcommand{\tabitem}{~~\llap{\textbullet}~~}

\newcommand{\SuppSecPop}{S1}%
\newcommand{\SuppSecProtocolText}{S2}%
\newcommand{\SuppSecComb}{S3}%
\newcommand{\SuppSecProofs}{S4}%
\newcommand{\SuppSecOwasp}{S5}%
\newcommand{\SuppSecTopology}{S6}%
\newcommand{\SuppSecBlocks}{S7}%
\newcommand{\SuppSecLoadDetail}{S8}%
\newcommand{\SuppSecMicro}{S9}%
\newcommand{\SuppSecCostTests}{S10}%
\newcommand{\SuppSecConformance}{S11}%
\newcommand{\SuppTabComb}{S1}%
\newcommand{\SuppTabStride}{S2}%
\newcommand{\SuppTabOwasp}{S3}%
\newcommand{\SuppTabParameters}{S4}%
\newcommand{\SuppFigTopology}{S1}%
\newcommand{\SuppFigMicroCost}{S2}%
\newcommand{\SuppFigPareto}{S3}%
\newcommand{\SuppFigRadar}{S4}%
\newcommand{\SuppFigHops}{S5}%
\newcommand{\SuppFigTwoBanks}{S6}%
\newcommand{\SuppGameShvzk}{S1}%
\newcommand{\SuppGameReal}{S2}%
\newcommand{\SuppGameSim}{S3}%
\newcommand{\SuppGameFork}{S4}%

\newcommand{\ProofSize}{64\,bytes}                 %
\newcommand{\CombLookups}{64}                       %
\newcommand{\CombDoublings}{4}                      %
\newcommand{\CombTableSize}{${\approx}30$\,KB}      %

\newcommand{\VerifyLatStraus}{97.77}    %

\newcommand{\VerifyLatFBC}{68.17}       %

\newcommand{\VerifyLatGainPct}{30.3}    %

\newcommand{\VerifyThrptGainPct}{46.5}  %

\newcommand{\FbcMemOverheadPct}{11.8}   %

\newcommand{\FbcGcCountOverheadPct}{52.7} %
\newcommand{\FbcGcTimeOverheadPct}{44.0} %

\newcommand{\FairNipokKeygen}{36.2}     %
\newcommand{\FairNipokProve}{38.0}      %
\newcommand{\FairNipokVerify}{67.2}     %

\newcommand{\FairEdDsaSign}{73.9}       %
\newcommand{\FairEdDsaVerify}{68.9}     %
\newcommand{\FairSchnorrProve}{36.6}    %

\newcommand{\FairMtlsSign}{72.5}        %
\newcommand{\FairMtlsVerify}{90.1}      %

\newcommand{\FairJwtVerify}{89.8}       %
\newcommand{\FairMlDsaSign}{411.0}      %
\newcommand{\FairMlDsaVerify}{99.4}     %
\newcommand{\FairPasswordVerifyMs}{99}  %

\newcommand{\PasswordVsNipokX}{1{,}480} %
\newcommand{\PayloadNipok}{96}                     %

\newcommand{\PayloadMlDsa}{3{,}341}
\newcommand{\PayloadMlDsaRatio}{35}              %

\newcommand{\LtNipokKnee}{96}           %
\newcommand{\LtNipokThrpt}{82.6}        %
\newcommand{\LtNipokCpuMs}{11.3}        %
\newcommand{\LtNipokEff}{88.6}          %
\newcommand{\LtNipokVerifySharePct}{0.59} %
\newcommand{\LtHealthyRate}{58.0}       %

\newcommand{\LtNipokKneeServed}{87}       %
\newcommand{\LtNipokKneeServedExact}{86.6} %
\newcommand{\LtPwdKnee}{19}               %
\newcommand{\LtPwdKneeServed}{18.9}       %
\newcommand{\LtPwdOwaspKnee}{68}          %
\newcommand{\LtPwdOwaspKneeServed}{67.0}  %
\newcommand{\LtServedRatioLo}{1.2}        %
\newcommand{\LtServedRatioHi}{4.6}        %
\newcommand{\LtNipokServedLong}{83}       %
\newcommand{\LtNipokServedLongExact}{82.8} %
\newcommand{\LtCpuRatioVuLo}{4.8}         %
\newcommand{\LtCpuRatioVuHi}{30}          %
\newcommand{\LtCpuRatioEightOwasp}{1.9}   %
\newcommand{\LtCpuRatioEightLo}{9}        %
\newcommand{\LtCpuRatioEightHi}{15}       %

\newcommand{\CsevVerifyPrepUs}{65.07}     %
\newcommand{\CsevVerifyColdUs}{93.09}     %
\newcommand{\CsevCacheMissMs}{1.51}       %
\newcommand{\CsevAuthTotalUs}{66.65}      %
\newcommand{\CsevUnsealUs}{1.06}          %
\newcommand{\CsevSealedOverheadUs}{1.29}  %
\newcommand{\CsevNonceOneUs}{0.304}       %
\newcommand{\CsevNonceEightUs}{3.83}      %
\newcommand{\CsevCbUs}{0.285}             %
\newcommand{\CsevTlsEcdsaUs}{561.9}       %
\newcommand{\CsevTlsRsaRatio}{3.4}        %
\newcommand{\CsevTokenSunecUs}{393.2}     %
\newcommand{\CsevTokenSignSunecUs}{379.7} %
\newcommand{\CsevTokenConscryptUs}{16.38} %
\newcommand{\CsevAuditUs}{371.0}          %
\newcommand{\CsevAuditSignUs}{366.7}      %
\newcommand{\CsevJarmUs}{292.1}           %
\newcommand{\CsevRsVerifyUs}{375.0}       %
\newcommand{\CsevSumAsMs}{1.20}           %
\newcommand{\CsevSumRsUs}{387.6}          %
\newcommand{\CsevEnvSignedMs}{1.06}       %
\newcommand{\CsevEnvSignedPct}{88}        %
\newcommand{\CsevCpuAsMs}{9.58}           %
\newcommand{\CsevCpuGwMs}{4.00}           %
\newcommand{\CsevCpuAgentMs}{13.45}       %
\newcommand{\CsevShareAsPct}{12.5}        %
\newcommand{\CsevShareGwPct}{14.4}        %
\newcommand{\CsevShareAgentPct}{0.3}      %
\newcommand{\CsevShareAsTabEightPct}{10.6} %
\newcommand{\CsevTlsConnPerJourney}{1.02} %
\newcommand{\CsevSignTimerUs}{438.0}      %
\newcommand{\CsevJcaVerifyPrepUs}{64.2}   %
\newcommand{\CsevJcaVerifyColdUs}{91.8}   %
\newcommand{\CsevJcaGainPct}{30.0}        %
\newcommand{\CsevSessionDiff}{4--6}        %
\newcommand{\CsevJourneyNipokMs}{47.9}    %
\newcommand{\CsevGatewayNipokMs}{27.3}    %
\newcommand{\CsevOutsideNipokMs}{20.6}    %
\newcommand{\CsevAuthReqMinMs}{4.0}       %
\newcommand{\CsevAuthReqMaxMs}{4.2}       %
\newcommand{\CsevAuthReqPwdMs}{100.7}     %
\newcommand{\CsevPwdAuthSharePct}{65}     %
\newcommand{\CsevDataReqMinMs}{15.5}      %
\newcommand{\CsevDataReqMaxMs}{17.5}      %
\newcommand{\CsevVerifyShareAuthPct}{1.6} %
\newcommand{\CsevRsShareDataPct}{2.3}    %
\newcommand{\CsevBlocksMaxBelowPct}{0.7}  %
\newcommand{\CsevRegMinMs}{7.9}           %
\newcommand{\CsevRegMaxMs}{9.6}           %
\newcommand{\CsevRegPwdMs}{112.4}         %
\newcommand{\CsevFirstLoginMinS}{21.2}    %
\newcommand{\CsevFirstLoginMaxS}{21.5}
\newcommand{\CsevFirstLoginMs}{60.4}      %
\newcommand{\CsevLoginRefMs}{8.9}         %
\newcommand{\CsevRejectEarlyMinMs}{2.4}   %
\newcommand{\CsevRejectEarlyMaxMs}{5.6}
\newcommand{\CsevRejectVerifyMinMs}{7.6}  %
\newcommand{\CsevRejectVerifyMaxMs}{9.3}
\newcommand{\CsevUnlockS}{60.2}           %
\newcommand{\CsevConcFirstMs}{43.4}       %
\newcommand{\CsevBurstPreMinMs}{54}       %
\newcommand{\CsevBurstPreMaxMs}{57}
\newcommand{\CsevBurstMinMs}{99}          %
\newcommand{\CsevBurstMaxMs}{147}
\newcommand{\CsevBurstNipokMs}{147}
\newcommand{\CsevBurstPostMinMs}{54}      %
\newcommand{\CsevBurstPostMaxMs}{58}
\newcommand{\CsevBurstRunNipokMinMs}{100} %
\newcommand{\CsevBurstRunNipokMaxMs}{177}
\newcommand{\CsevBurstRunOthersMinMs}{85} %
\newcommand{\CsevBurstRunOthersMaxMs}{653}
\newcommand{\CsevBurstKneeMinPct}{67}     %
\newcommand{\CsevBurstKneeMaxPct}{70}     %
\newcommand{\CsevBurstPwdKneeX}{3.4}      %
\newcommand{\CsevPwdDropMin}{1{,}441}     %
\newcommand{\CsevPwdDropMax}{1{,}453}
\newcommand{\CsevPwdDoneMin}{156}         %
\newcommand{\CsevPwdDoneMax}{174}
\newcommand{\CsevPwdFailPct}{30}          %
\newcommand{\CsevPwdOpenMin}{304}         %
\newcommand{\CsevPwdOpenMax}{311}
\newcommand{\CsevTxMemOrigMiB}{400}       %

\newcommand{\CeiVecTotal}{45}
\newcommand{\CeiVecValid}{4}
\newcommand{\CeiVecInvalid}{31}
\newcommand{\CeiVecKeys}{10}
\newcommand{\CeiImplWord}{four}

\let\WriteBookmarks\relax
\renewcommand{\topfraction}{0.9}
\renewcommand{\bottomfraction}{0.6}
\renewcommand{\textfraction}{0.07}
\renewcommand{\floatpagefraction}{0.75}
\renewcommand{\dbltopfraction}{0.9}
\renewcommand{\dblfloatpagefraction}{0.9}
\setcounter{totalnumber}{4}
\setcounter{dbltopnumber}{2}
\makeatletter
\def\fps@figure{t}
\makeatother
\shorttitle{A Privacy-Preserving Framework Using NIPoK for \texorpdfstring{\mbox{End-to-End}}{End-to-End} Secure Authentication in Open Banking}
\shortauthors{Dong Bui-Huu et~al.}

\title [mode = title]{
\textbf{\texorpdfstring{A Privacy-Preserving Framework using Non-Interactive Proofs of Knowledge for End-to-End Secure Authentication in Open Banking}{A Privacy-Preserving Framework using Non-Interactive Proofs of Knowledge for End-to-End Secure Authentication in Open Banking}}}

\author[1,2,3]{Dong Bui-Huu}
[orcid=0009-0007-6617-8505]
\ead{dong.buihuu@hcmut.edu.vn}
\ead{dongbh@hub.edu.vn}

\author[1,2]{Thang Trinh-Cao}
[orcid=0009-0009-4617-6056]
\ead{tcthang.sdh242@hcmut.edu.vn}

\affiliation[1]{organization={Faculty of Computer Science and Engineering, Ho Chi Minh City University of Technology (HCMUT)},
  addressline={268 Ly Thuong Kiet Street},
  state={Dien Hong Ward},
  city={Ho Chi Minh City},
  country={Vietnam}
}

\author[1,2]{Vinh Pham-An}
[orcid=0009-0001-0320-5306]
\ead{vinhpham@hcmut.edu.vn}

\author[4]{Tan Le-Nhat}
[orcid=0000-0001-6019-8635]
\ead{tan.le@fulbright.edu.vn}

\affiliation[2]{organization={Vietnam National University Ho Chi Minh City},
  addressline={Linh Xuan
  Ward},
  city={Ho Chi Minh City},
country={Vietnam}}

\author[1,2]{Khuong Nguyen-An}
[orcid=0000-0002-9910-6387]
\cormark[1]
\cortext[cor1]{Corresponding author}
\nonumnote{\textbf{Author accepted manuscript.} Accepted for publication in the \emph{Journal of Network and Computer Applications} (Elsevier) on 23 December 2026. \copyright\ 2026. This manuscript version is made available under the CC-BY-NC-ND 4.0 license \url{https://creativecommons.org/licenses/by-nc-nd/4.0/}.}
\ead{nakhuong@hcmut.edu.vn}

\affiliation[3]{organization={Faculty of Management Information Systems, Ho Chi Minh University of Banking},
  addressline={36 Ton That Dam Street},
  state={Sai Gon Ward},
  city={Ho Chi Minh City},
  country={Vietnam}
}
\affiliation[4]{organization={Undergraduate Faculty, Fulbright University Vietnam},
  addressline={105 Ton Dat Tien Street},
  state={Tan My Ward},
  city={Ho Chi Minh City},
country={Vietnam}}

\begin{abstract}
  \textbf{Open Banking} exposes customer-permissioned accounts to licensed
  third parties through application programming
  interfaces (APIs), yet customers often authenticate with stored
  passwords or bearer artifacts that impersonate their holder when
  stolen. NIPoK-SE is a
  privacy-preserving framework that removes this class of credential: the
  customer proves knowledge of a long-term secret with a Schnorr non-interactive
  proof of knowledge (NIPoK) over edwards25519, and the bank
  stores only the public key, so, under the discrete-logarithm
  assumption in the random oracle model, a credential-database
  leak yields no impersonation capability. By design, the witness stays in a
  sealed software wallet (authenticated encryption with an off-heap key; client
  device assumed uncompromised),
  and the Fiat--Shamir challenge binds every proof to a one-time nonce,
  the server's Transport Layer Security endpoint, and both
  identities. A Security Envelope integrates the proof into the
  OAuth~2.0 flow with pushed authorization
  requests, proof keys for code exchange, signed responses, and
  certificate-bound tokens. Formal assurance spans three tiers: the
  $\Sigma$-protocol core is machine-checked in
  EasyCrypt, the composed authentication step is bounded in CryptoVerif,
  and all seven end-to-end ProVerif queries hold; the models omit the
  prover identifier.
  On one workstation, verification takes
  \textbf{\FairNipokVerify}~\textmu s, within 5\% of an Ed25519
  check, in a \textbf{\PayloadNipok}-byte payload ${\approx}\mathbf{\PayloadMlDsaRatio}\times$ smaller than a
  post-quantum baseline. Over six replicate blocks,
  NIPoK-SE serves \textbf{\LtNipokServedLong--\LtNipokKneeServed}~journeys/s at the testbed limit, like the
  application-layer signature baselines, and \textbf{\LtServedRatioLo--\LtServedRatioHi} times
  password login, depending on its Argon2id parameters,
  with median 99th-percentile latency below \textbf{120}~ms across the
  30--60\% operating band, without emulated wide-area delay.
\end{abstract}


\maketitle
\hypersetup{pdftitle={A Privacy-Preserving Framework using Non-Interactive Proofs of Knowledge for End-to-End Secure Authentication in Open Banking},pdfauthor={Dong Bui-Huu, Thang Trinh-Cao, Vinh Pham-An, Tan Le-Nhat, Khuong Nguyen-An},pdfsubject={Journal of Network and Computer Applications, accepted for publication 23 December 2026}}

\section{Introduction}\label{sec:intro}

Open Banking (OB) obliges banks to expose customer-permissioned account data and
payment initiation to licensed third parties through standardized
application programming interfaces (APIs)~\cite{laplante2021open,psd2-2015}. Initially driven by regulation, OB
has since become mainstream financial infrastructure. In the UK alone,
the Financial Conduct Authority counted more than 16 million open
banking users by the end of 2025, with payment volumes up 53\% year on
year~\cite{fca2025progress}. Every API call in this ecosystem crosses organizational
boundaries: a third-party provider (TPP) acts on data a bank holds, on
the strength of an authorization a customer granted. Consequently, the
security of that delegation chain (who authenticated whom, over which
channel, and for what scope) underpins the entire OB model.

The threat evidence justifies this emphasis: the Open Worldwide
Application Security Project (OWASP) ranks Broken Object
Level Authorization first among API security risks~\cite{owasp2023api},
and authorization rather than transport is where the reported failures
concentrate. Regulators have responded with layered obligations: Strong Customer
Authentication (SCA) under the revised Payment Services Directive
(PSD2), data minimization under the General Data Protection
Regulation (GDPR)~\cite{gdpr2016}, and authenticator-assurance levels in
Special Publication (SP)~800-63B of the National Institute of
Standards and Technology (NIST)~\cite{nist80063b}. In parallel, the industry has converged
on the Financial-grade API (FAPI) profiles, whose FAPI~2.0 Security Profile
reached final status in 2025~\cite{fapi2-securityprofile}.

However, these defenses are asymmetrically distributed. Channel and session
security have hardened considerably: Pushed Authorization
Requests (PAR)~\cite{rfc9126} and Proof Key for Code Exchange
(PKCE)~\cite{rfc7636} protect the authorization request, the JSON
Web Token (JWT) Secured Authorization Response Mode (JARM)~\cite{jarm}
the response, and mutual Transport Layer Security (TLS), or mTLS, binds
access tokens to client certificates~\cite{rfc8705}, backed by formal analyses of the
OAuth and FAPI families~\cite{fett2016oauth,fett2019fapi,hosseyni2025fapi2}.
In contrast, the authentication of the customer (the resource owner whose
consent everything else exists to protect) has seen less progress:
in many deployments it still starts from a password checked against a stored
credential database, with a second factor where SCA applies, or from a
bearer artifact that impersonates its holder
when stolen. Private-key JWT assertions~\cite{rfc7523}, designed for
OAuth client authentication, are bound to an audience and an expiry time
but not to a server challenge or the TLS channel. Client-side mTLS imports a public-key infrastructure
(PKI) lifecycle onto end users. Fast IDentity Online~2
(FIDO2), though free of server-side secrets and resistant to phishing,
requires an authenticator and a client that supports it, a dependency
that our software-only design avoids at the cost of weaker key custody
(\S\ref{sec:related}).
Consequently, resource-owner authentication often remains the weakest credential
in the flow, even though it guards the most valuable asset.

This paper addresses that residual layer. We present NIPoK-SE, a framework
that couples a \emph{Non-Interactive Proof of Knowledge} (NIPoK) with a
\emph{Security Envelope} (SE) of standardized controls. NIPoK instantiates
the resource-owner authentication step of the OAuth~2.0 authorization-code
flow~\cite{rfc6749} with a Schnorr proof over edwards25519, made
non-interactive by the strong Fiat--Shamir transform: the customer proves
knowledge of a long-term secret $x$ without transmitting anything reusable,
and the bank stores only the public key $X$, so a full disclosure of the
credential database yields no impersonation capability under the
discrete-logarithm assumption in the random oracle model (\S\ref{sec:security}).
By privacy-preserving we mean only that the customer's secret is
neither disclosed to the bank nor stored by it. We claim neither
anonymity nor unlinkability toward the bank, which receives the
customer's identifier with every proof.

Two decisions set
the construction apart from prior proposals based on zero-knowledge
proofs (ZKPs): the witness is
confined to a \emph{sealed wallet}, kept under authenticated
encryption with an off-heap key-encryption key, its plaintext transient
and zeroized on every path, so a client heap disclosure does not expose
the credential in the design, a guarantee that \S\ref{subsec:threat-model}
limits to an uncompromised client device and that our Java realization
only approximates (\S\ref{subsec:nipok-protocol}); and the Fiat--Shamir challenge binds every proof to a
one-time server nonce, a TLS channel-binding value, and both
identities, so a captured proof cannot be replayed once its nonce is
consumed, nor relayed to another server endpoint
(Theorem~\ref{thm:cv-bound} and query~A1, \S\ref{sec:security}). The question the paper answers is whether
resource-owner authentication in a regulated open banking network can be
strengthened to a breach-resilient proof of knowledge without a
capacity penalty on the infrastructure that carries it.
We call the proof zero-knowledge in the following sense only: the
interactive protocol is perfectly honest-verifier zero-knowledge, and the
deployed non-interactive proof is simulatable without the secret in the
random oracle model, with the loss stated in Remark~\ref{rem:det-nonce}.
On the single-workstation testbed of \S\ref{sec:impl_eval},
NIPoK-SE needs the same server central processing unit (CPU) time per
journey as the application-layer signature baselines, within 10\%
(Table~\ref{tab:lt-stats}), and reaches the same capacity knee (the knee is
the highest offered load of which at least 90\% is served,
\S\ref{subsec:performance-evaluation}). That knee is the ceiling of the
testbed and not of the authentication step, so the answer is that we
measure no penalty in this setting, within the limitations discussed
there.
Section~\ref{subsec:experimental-evaluation} states these limitations
first; it then measures the cost of each security layer, tests the
credential lifecycle, failures, concurrency and bursts, and closes with
conformance test vectors.

\noindent
\textbf{Our contributions.} The Schnorr proof itself follows the
construction specified in Request for Comments (RFC)~8235~\cite{rfc8235}. The contribution of this paper lies in
its integration as the resource-owner authentication step of an
OAuth~2.0/FAPI flow, together with the witness custody, context binding,
formal verification, and performance evaluation that this integration
requires. The contributions are fourfold:
\begin{itemize}
  \item \textbf{\textit{Protocol and custody design.}} We design the NIPoK protocol
  together with a sealed software wallet, in which, by design, only the
  public key and generated proofs cross the custody boundary
  (\S\ref{sec:proposed-framework}).
  \item \textbf{\textit{End-to-end architecture.}} We embed NIPoK-SE in a standards-based OAuth~2.0 flow spanning three mutually
  distrusting trust domains (customer, TPP, and bank) using PAR, PKCE,
  JARM, and mTLS-bound tokens, so that the strengthened
  authentication core integrates with existing OB infrastructure rather
  than replacing it.
  \item \textbf{\textit{Three-tier formal security analysis.}} We analyze the
  framework at three complementary levels: game-based reductions to
  the discrete-logarithm assumption, with the $\Sigma$-protocol core
  machine-checked in EasyCrypt in a development adapted from
  the Schnorr example of its distribution; a computational analysis of the composed
  authentication step in CryptoVerif; and symbolic verification of the
  end-to-end flow in ProVerif. A system-level STRIDE
  assessment (spoofing, tampering, repudiation, information
  disclosure, denial of service, and elevation of privilege) complements them
  (\S\ref{sec:security}).
  \item \textbf{\textit{Implementation and measurement.}} We implement a
  three-cluster deployment and evaluate it at two separate
  levels. Java Microbenchmark Harness (JMH) microbenchmarks measure the cryptographic core, and a k6 load test, repeated in six
  replicate blocks, measures the complete authorization journey. Verification
  costs the same as a plain Ed25519 check within 5\%, and NIPoK-SE reaches the
  capacity knee of the signature baselines. Its advantage over password login,
  in throughput and in server CPU time per
  journey, depends on the Argon2id parameters and on the load point;
  \S\ref{subsec:performance-evaluation} gives the ranges.
\end{itemize}
Table~\ref{tab:claims-scope} (\S\ref{sec:security}) separates, for each
layer of the framework, what is established formally, what is assumed,
and what is only measured.
Table~\ref{tab:related-comparison} and \S\ref{sec:related} compare
NIPoK-SE with established passwordless, public-key, and proof-of-possession
approaches, state what is new at the protocol, systems, and deployment
levels, and relate the design to an Ed25519 signature over the same
context.

\noindent
\textbf{Structure of the paper.}
Section~\ref{sec:related} positions our approach, \S\ref{sec:background}
collects the background, \S\ref{sec:proposed-framework} specifies the
framework, \S\ref{sec:security} verifies it at three tiers,
\S\ref{sec:impl_eval} evaluates it end to end, and
\S\ref{sec:conclusion} concludes.
Supplementary material, in a separate file, contains the proofs of
Theorems~{\ref{thm:completeness}--\ref{thm:shvzk}}, the game sequence behind
Theorem~\ref{thm:fs-euf}, the STRIDE and OWASP
assessments, further detail of the testbed and of the measurements, and
the full account of the tests of \S\ref{subsec:c7-ablation} and
\S\ref{subsec:c8-conformance}. Supplementary
Sections~\SuppSecPop--\SuppSecConformance{} are listed at the end
of the article.

\section{Related Work}\label{sec:related}

Our work sits at the intersection of three research threads:
standardized hardening of the OAuth~2.0 framework,
passwordless user authentication, and zero-knowledge authentication
protocols; Supplementary Section~\SuppSecPop{} adds identity models in
OB. We review each in turn and position NIPoK-SE against them.
Table~\ref{tab:related-comparison} summarizes the comparison.

\noindent
\textbf{\textit{Hardening the OAuth 2.0 framework.}}
The Financial-grade API profiles are the industrial answer to OAuth's known
weaknesses. FAPI~1.0 Advanced~\cite{fapi1-advanced} requires signed
request objects, a signed authorization response (an ID token or
JARM~\cite{jarm}), and access tokens bound to the client certificate by
mutual TLS~\cite{rfc8705}. Its successor
FAPI~2.0, approved as a final specification in
2025~\cite{fapi2-securityprofile}, requires PAR~\cite{rfc9126} and
PKCE~\cite{rfc7636} and binds tokens to the client by
mutual TLS or Demonstrating Proof of Possession
(DPoP)~\cite{rfc9449}. A distinguishing strength
of this line of work is formal assurance: the Web Infrastructure
Model has been used to formally verify OAuth~2.0~\cite{fett2016oauth},
FAPI~1.0~\cite{fett2019fapi}, the emerging Grant Negotiation and
Authorization Protocol (GNAP)~\cite{helmschmidt2024gnap}, and, accompanying the standardization
process itself, FAPI~2.0~\cite{hosseyni2025fapi2}. These analyses, however,
take the resource-owner authentication step as given, since the
profiles leave it to the authorization server: FAPI secures the channels, sessions, and tokens \emph{around}
the customer, while the customer still typically authenticates with a
password or an out-of-band app. That unaddressed step is precisely the layer
NIPoK instantiates, and our Security Envelope takes PAR, PKCE, and
certificate-bound tokens from FAPI~2.0 and JARM from FAPI~1.0 Advanced,
so that the strengthened core composes with, rather than replaces, the
standardized flow.

Several of these controls rest on proofs of possession of a private
key, but the key belongs to the OAuth client, not to the customer. NIPoK-SE keeps them for the
TPP, which authenticates with its X.509 certificate and receives
certificate-bound tokens (\S\ref{subsec:system-arch}). When the same
mechanisms are repurposed for the customer, as in the private-key-JWT and
mTLS baselines of \S\ref{sec:impl_eval}, their limits become apparent.
Table~\ref{tab:related-comparison} states these limits for private-key JWT,
DPoP, and customer certificates, and Supplementary
Section~\SuppSecPop{} discusses them.

\noindent
\textbf{\textit{Passwordless user authentication.}} FIDO2, comprising
Web Authentication (WebAuthn) and the Client to Authenticator Protocol
(CTAP), is the leading passwordless standard, and its
authentication guarantees have been proved in the computational
model~\cite{barbosa2021fido2} and extended to CTAP~2.1 with post-quantum
instantiations~\cite{bindel2023fido2}. Like NIPoK, FIDO2 stores only public
keys at the server and binds assertions to a challenge and an origin. It is,
however, a signature-based possession proof anchored in an authenticator
ecosystem. Table~\ref{tab:related-comparison} gives the basis of its phishing
resistance and the effect of syncable credentials. In the redirect flow the customer authenticates
at the bank's own origin, where a browser with WebAuthn support meets
these dependencies; a software agent that acts for the customer without
a WebAuthn client does not. NIPoK targets
the same server-breach and relay threats with
a deliberately smaller footprint: a software wallet whose sealed custody
(AES-256-GCM, the Advanced Encryption Standard with a 256-bit
key in Galois/Counter Mode, under an off-heap key-encryption key) substitutes for
authenticator hardware, and a proof that binds to the server's TLS
endpoint and the verifier identity rather than to a browser origin.

That substitution is not a claim of equivalent trust. A FIDO2
authenticator keeps its key inside a hardware boundary that survives a
compromised host operating system, whereas the sealed wallet is designed
to resist a
heap snapshot but not an adversary reading the whole address space of a
rooted client. NIPoK-SE accepts that residual exposure in return for
independence from authenticators and WebAuthn clients. Where both are
available, FIDO2 gives stronger custody and we claim no advantage over
it. Where a platform keystore is available without a WebAuthn client, as
in a mobile banking application, it holds a key better than the sealed
wallet. It signs with standard algorithms (the Elliptic Curve Digital Signature
Algorithm (ECDSA) on P-256 and, on recent
Android devices, Ed25519) and cannot compute the proof of
Algorithm~\ref{alg:wallet-proof-gen}. An Ed25519 key held there would sign
the same context, whose binding (\S\ref{subsec:nipok-protocol}) does not
depend on the sealed wallet and which the models of Tiers~1 and~2 cover
(\S\ref{subsec:tier2}). \S\ref{sec:conclusion} states the boundary and the
hardware-backed custody that would close it.

The other standardized way to keep an impersonable credential out of the
bank's database is an augmented password-authenticated key exchange
(aPAKE) such as OPAQUE~\cite{rfc9807,jarecki2018opaque}
(Table~\ref{tab:related-comparison}). It starts from something the customer already remembers, a
smaller deployment step than provisioning a wallet. Two properties
separate it from NIPoK-SE; neither decides the comparison. First, the customer's secret keeps password
entropy, so an aPAKE deployment remains exposed to online guessing at
whatever rate the server permits, whereas the witness here is a full
$256$-bit key. Second,
OPAQUE authenticates a key exchange rather than an authorization step:
binding an OPAQUE session to a TLS endpoint and to the OAuth~2.0 exchange
requires the same envelope of standardized controls this paper builds. We measure neither OPAQUE
nor its cost here; it is the baseline that
a subsequent study should add.

\noindent
\textbf{\textit{Zero-knowledge authentication protocol.}}
Zero-knowledge identification goes back to Feige, Fiat, and
Shamir~\cite{feige1988zkid}; surveys document its appeal for
privacy-preserving authentication, chiefly that no reusable secret ever
crosses the network~\cite{chen2023zkasurvey}. Non-interactive variants via
the Fiat--Shamir transform have been deployed for constrained environments,
e.g., Internet of Things (IoT) authentication by Mart\'in-Fern\'andez et
al.~\cite{martin2016nizk}, and Schnorr's non-interactive
zero-knowledge (NIZK) proof is specified in
RFC~8235~\cite{rfc8235}. In OB specifically, Liao et
al.~\cite{liao2022bimac} decentralize identity and access control on a
consortium blockchain (BIMAC), eliminating passwords but inheriting
blockchain costs: low account-binding throughput, per-operation consensus
latency, and a key-custody burden discharged by a central recovery
authority. That last burden NIPoK-SE relocates rather than removes: a
lost wallet is recovered by re-enrollment over a channel we assume
authentic and model at no tier (\S\ref{sec:conclusion}). Across this thread, however, ZKP-based schemes are analyzed as
isolated protocols, with an unmanaged secret on the client, without binding
to the transport channel, and without integration into the authorization
frameworks that regulated ecosystems actually run.

\noindent
\textbf{\textit{Positioning.}}
NIPoK-SE closes this gap by integration into the OAuth~2.0/FAPI
flow, software custody of the witness, context binding, and assurance; the
next paragraph states what is new at each level. In particular, each proof is bound
to a one-time nonce, the TLS server endpoint, and the prover--verifier
pair, a binding that password, one-time password
(OTP), and NIZK schemes analyzed as isolated protocols
lack.
Several of the classes of Table~\ref{tab:related-comparison}
are not only positioned but measured: \S\ref{sec:impl_eval} implements
password login, mTLS, private-key-JWT, a plain Ed25519 signature, interactive
Schnorr, and post-quantum ML-DSA-65 (Module-Lattice-Based Digital
Signature Algorithm) behind one provider interface and
evaluates all seven mechanisms through the identical authorization journey.

Compared with the standardized mechanisms of
Table~\ref{tab:related-comparison}, NIPoK-SE is not new in its primitive:
a Schnorr proof, like the signatures of FIDO2, private-key JWT, and mTLS,
demonstrates possession of a private key. What is new lies at three
levels. At the protocol level, the proof fills the resource-owner
authentication step that FAPI~2.0 leaves unspecified, and its challenge
binds a one-time server nonce, the TLS server endpoint, and both
identities, so that one verification checks freshness, channel, and
verifier together. At the systems level, the customer's key is
held in a sealed software wallet rather than in authenticator hardware, a
synchronized credential store, or a per-device certificate store, and the
verifier runs inside the authorization server with its one-time nonce
store, lockout, rate limits, and tamper-evident audit log
(\S\ref{subsec:system-arch}, \S\ref{subsec:lifecycle}). At the deployment
level, the bank stores one public key per customer and the channel-binding
value of its own endpoint, with no customer PKI, authenticator
attestation, or ledger. The costs, set against those of each alternative
in Table~\ref{tab:related-comparison}, are that the wallet does not resist
a rooted device, browsers offer no native support, and recovery relies on
out-of-band re-enrollment. The closest alternative is an Ed25519 signature
over the same context, the Pure-EdDSA baseline of \S\ref{sec:impl_eval}.
Our analysis does not separate the two. The model of \S\ref{subsec:tier2}
treats the proof as a deterministic signature that is existentially
unforgeable under chosen-message attack (EUF-CMA,
Definition~\ref{def:eufcma}), which Ed25519 is~\cite{brendel2021provable},
and the models of \S\ref{subsec:tier1} treat it as an ideal signature. The
measurements find verification cost and throughput equivalent within 5\%.
The contribution is therefore the construction specified and analyzed as
a whole (context binding, nonce derivation, wallet custody, and envelope),
for either instantiation.

\begin{table*}[tbp]
  \centering
  \caption[NIPoK-SE versus established authentication approaches]{NIPoK-SE versus passwordless, public-key, and proof-of-possession
    approaches, from the cited sources (NIPoK-SE:
    \S\S\ref{sec:proposed-framework}, \ref{sec:security}, and
    \ref{sec:conclusion} and Table~\ref{tab:claims-scope}). The Ed25519
    baseline of \S\ref{sec:impl_eval} signs the same context as NIPoK-SE.
    Being itself a Fiat--Shamir Schnorr scheme (\S\ref{subsec:prelim-sig}),
    it differs from NIPoK-SE in its hash layout and nonce derivation.}
  \label{tab:related-comparison}
  \begin{floatpart}
  \scriptsize
  \setlength{\tabcolsep}{2.2pt}
  \begin{tabularx}{\linewidth}{@{}>{\raggedright\arraybackslash}p{1.75cm}>{\raggedright\arraybackslash\hsize=1.3\hsize}X>{\raggedright\arraybackslash\hsize=1.2\hsize}X>{\raggedright\arraybackslash\hsize=0.78\hsize}X>{\raggedright\arraybackslash\hsize=0.8\hsize}X>{\raggedright\arraybackslash\hsize=0.9\hsize}X>{\raggedright\arraybackslash\hsize=1.02\hsize}X@{}}
    \toprule
    \textbf{Approach} & \textbf{Security goal and analysis} & \textbf{Trust assumptions} & \textbf{Usability} & \textbf{Recovery} & \textbf{Deployability} & \textbf{Phishing and relay} \\
    \midrule
    Password $+$ SCA app \cite{psd2-2015} &
      Two-factor login required by PSD2; not formally verified &
      Server stores password verifiers, open to offline guessing after a breach &
      Password plus approval in the app &
      Password reset; device re-registration &
      Incumbent &
      Not phishing-resistant \cite{nist80063b}; relayable in real time \\
    \addlinespace[1pt]
    aPAKE (OPAQUE) \cite{rfc9807,jarecki2018opaque} &
      Password-based mutual authentication and key exchange; proved secure &
      Per-user record, no password equivalent; offline guessing after a breach, without precomputation &
      Password; any device with a client &
      Password reset and re-registration &
      No PKI; dedicated client; no native browser support &
      Password hidden from impostor servers, not from fake clients; not bound to TLS or OAuth \\
    \addlinespace[1pt]
    FIDO2 / WebAuthn \cite{barbosa2021fido2,bindel2023fido2} &
      Passwordless login by an authenticator signature; proved secure &
      Public keys only; the authenticator protects the key; syncable keys exportable to the provider \cite{nist80063b} &
      Local gesture or biometric; syncable keys across devices &
      Sync provider, or a second authenticator for device-bound keys &
      Native browser and operating-system support; attestation optional &
      Verifier name binding: phishing-resistant per NIST \cite{nist80063b} \\
    \addlinespace[1pt]
    mTLS client certificates \cite{rfc8705} &
      TLS client authentication; analyzed for OAuth clients \cite{hosseyni2025fapi2} &
      Public keys only; certificate authority; a TLS-terminating gateway forwards the certificate &
      Certificate on each device &
      Revocation and re-issuance &
      Customer PKI lifecycle &
      Client signs the handshake: no relay to another endpoint \\
    \addlinespace[1pt]
    Private-key JWT \cite{rfc7523} &
      OAuth client authentication; analyzed in that role \cite{hosseyni2025fapi2} &
      Registered public key; reuse blocked only if identifiers are recorded &
      None (software clients) &
      New public key registered &
      Standard in OAuth and FAPI; no PKI &
      Audience and expiry only: relayable until expiry or first use \\
    \addlinespace[1pt]
    DPoP-bound tokens \cite{rfc9449} &
      Binds tokens to a client key; no customer authentication; analyzed in FAPI~2.0 \cite{hosseyni2025fapi2} &
      Client protects its key &
      Transparent to the customer &
      New key, new tokens &
      Application level; FAPI~2.0 option \cite{fapi2-securityprofile} &
      Bound to the request and an optional server nonce, not to TLS \\
    \addlinespace[1pt]
    Ed25519 challenge--\allowbreak response \cite{rfc8032} &
      Signature over nonce, endpoint, and identities (\S\ref{sec:impl_eval} baseline); scheme proved \cite{brendel2021provable}; Theorem~\ref{thm:cv-bound} abstracts the proof as a deterministic EUF-CMA signature, which this baseline is, and query~A1 as an ideal one &
      Public key only; Ed25519 unforgeability &
      As NIPoK-SE &
      As NIPoK-SE &
      As NIPoK-SE &
      Same binding as NIPoK-SE; the same models apply \\
    \addlinespace[1pt]
    BIMAC (blockchain) \cite{liao2022bimac} &
      Decentralized identity and access control; not formally verified &
      Consortium blockchain &
      Passwordless &
      Central recovery authority &
      Ledger throughput and consensus latency &
      No channel binding \\
    \addlinespace[1pt]
    NIZK for IoT \cite{martin2016nizk} &
      Device authentication and key agreement; not formally verified &
      Secret known to all legitimate nodes &
      Device to device &
      Not described &
      No extra infrastructure &
      No channel binding \\
    \addlinespace[1pt]
    \textbf{NIPoK-SE (ours)} &
      Customer authentication in the OAuth flow by a Schnorr proof of knowledge, bound to nonce, endpoint, and both identities; three-tier analysis (\S\ref{sec:security}) &
      Public key only; discrete logarithm, random oracle; wallet designed to resist a heap snapshot, not a rooted device; authentic (re-)enrollment &
      Nothing to memorize in the prototype; a second SCA factor at wallet unlock is not implemented (\S\ref{sec:conclusion}); no user study &
      Re-enrollment after out-of-band identity check; old key revoked (\S\ref{subsec:lifecycle}) &
      Client wallet and verifier module; no customer PKI, attestation, or ledger; no native browser support &
      Replay and relay rejected (Theorem~\ref{thm:cv-bound}, query~A1); broader phishing not analyzed \\
    \bottomrule
  \end{tabularx}
  \end{floatpart}
  \vspace{-1.5em}
\end{table*}

\section{Preliminaries}\label{sec:background}

This section fixes the terminology, the algebraic setting, and the
cryptographic notions on which the remainder of the paper is built.

\subsection{Open Banking and OAuth 2.0 Terminology}\label{subsec:prelim-oauth}

Open banking regulation (in Europe, the PSD2 directive~\cite{psd2-2015})
obliges banks to expose payment-account data and payment initiation to
licensed third parties through APIs, conditional on explicit customer
consent and Strong Customer Authentication (SCA). Three actors recur: the
\emph{Payment Service User} (PSU), the customer who owns the account and
grants consent; the \emph{Third-Party Provider} (TPP), the regulated
fintech consuming the bank's APIs on the PSU's behalf; and the \emph{bank},
operating the \emph{Authorization Server} (AS) and the \emph{Resource
Servers} (RS). These instantiate, respectively, the resource owner, client,
and authorization/resource servers of the OAuth~2.0 authorization-code
grant~\cite{rfc6749}, the flow mandated by essentially all OB profiles.

Two communication paths face different adversaries: the browser-mediated
\emph{front channel}, which traverses an endpoint the bank does not
control, and the direct TLS \emph{back channel} between TPP and bank;
\S\ref{sec:proposed-framework} hardens both. What OAuth~2.0 deliberately leaves open
is \emph{how} the AS authenticates the resource owner, the step that in
deployed systems still defaults to passwords, and that NIPoK replaces.

\subsection{Notation}\label{subsec:prelim-notation}

We write $Y \gets \mathsf{Alg}(X)$ when algorithm $\mathsf{Alg}$ on input $X$
outputs $Y$, and $y \uniformly S$ when $y$ is sampled uniformly at random from
the finite set $S$. An algorithm is PPT if it runs in probabilistic polynomial
time in the security parameter $\lambda$; a function is negligible, written
$\negl(\lambda)$, if it vanishes faster than the inverse of every polynomial.
$\Adversary$ denotes an adversary. The operator
$\|$ denotes concatenation of length-prefixed byte fields (each field preceded
by its 4-byte big-endian length; points and the 32-byte nonce are fixed-width,
identities variable-width), which makes the
encoding injective: no two distinct input tuples yield the same byte string,
a property the Fiat--Shamir hash of \S\ref{subsec:prelim-fs} requires.
When a tuple, such as the session context $\mathsf{ctx}$ of
Table~\ref{tab:cryto-notation}, appears as an operand of $\|$, its fields
are encoded in order, each with its own length prefix. This convention
applies to the inputs of the challenge hash and of the nonce-derivation
hashes (Table~\ref{tab:cryto-notation}). Fields of fixed width that are
joined without being hashed, as in the sealed blob of
Algorithm~\ref{alg:wallet-seal-x} and in the payload $N \,\|\, V \,\|\, s$
of Figure~\ref{fig:nipok-phase2-sequence}, carry no length prefix.
Table~\ref{tab:cryto-notation} summarizes the notation with global scope used
throughout this paper; symbols local to a single algorithm are defined at first
use.

\begin{table}[tbp]
  \centering
  \caption{Summary of notations with global scope. Symbols local to a single algorithm are defined at first use.}
  \label{tab:cryto-notation}
  \footnotesize
  \begin{tabularx}{\columnwidth}{@{}l>{\arraybackslash}X@{}}
    \toprule
    \textbf{Symbol} & \textbf{Description} \\
    \midrule
    \multicolumn{2}{@{}l}{\emph{Algebraic setting}} \\
    $\mathbb{G}$            & Prime-order subgroup of edwards25519 hosting all protocol operations; the full curve group has cofactor $8$. \\
    $\ell$                  & Prime order of $\mathbb{G}$; $\ell = 2^{252} + 27742317777372353535851937790883648493$. \\
    $B$                     & Distinguished base point (generator) of $\mathbb{G}$. \\
    $\mathcal{O}$           & Identity element of the curve group. \\
    $\mathbb{Z}_{\ell}$     & Ring of scalars modulo $\ell$; $\mathbb{Z}_{\ell}^{*}$ its nonzero elements. \\
    $[k]P$                  & Scalar multiplication of point $P$ by an integer $k$; for $P \in \mathbb{G}$ it depends only on $k \bmod \ell$. \\
    \addlinespace
    \multicolumn{2}{@{}l}{\emph{Keys and wallet custody}} \\
    $x$                     & PSU's long-term secret key (witness), drawn uniformly from $\mathbb{Z}_{\ell}^{*}$; by design, it stays in the wallet. \\
    $X = [x]B$              & PSU's public point, enrolled at the AS after the encoding and subgroup checks of \S\ref{subsec:prelim-dl}; the only PSU key material stored server-side. \\
    $\mathcal{W}$           & Sealed wallet (custody boundary) in the customer-agent; holds $x$, exposes only $X$ and $\mathsf{Prove}$. \\
    $\bar{x}$               & Sealed witness, resides in $\mathcal{M}_{\mathrm{on}}$. \\
    $\kappa_{\mathrm{off}}$ & 256-bit key-encryption key sealing $x$; sole copy lives in $\mathcal{M}_{\mathrm{off}}$, never persisted. \\
    $\mathcal{M}_{\mathrm{on}}$  & On-heap memory, readable by a heap-snapshot adversary; holds $\bar{x}$ only. \\
    $\mathcal{M}_{\mathrm{off}}$ & Off-heap memory holding $\kappa_{\mathrm{off}}$; recovering $x$ requires \emph{both} regions. \\
    \addlinespace
    \multicolumn{2}{@{}l}{\emph{Protocol values}} \\
    $N$                     & One-time 32-byte server nonce; consumed on use (anti-replay). \\
    $\mathit{cb}$           & Channel binding (\texttt{tls-server-end-point}) tying the proof to the server's TLS endpoint (anti-relay); per-session uniqueness comes from $N$. \\
    $\mathrm{id}_P$, $\mathrm{id}_V$ & Prover (PSU) and verifier (bank AS) identities, bound into the challenge. \\
    $\mathsf{ctx}$ & Session context $(X, \mathrm{id}_P, N, \mathit{cb}, \mathrm{id}_V)$, bound into both $v$ and $e$; input to Algorithms~\ref{alg:wallet-proof-gen} and~\ref{alg:server-verify-proof}. \\
    $H(\cdot)$              & Hash-to-scalar: SHA-512 (Secure Hash Algorithm with a 512-bit digest) over length-prefixed input, reduced modulo $\ell$. \\
    $H_{v}, H_{\kappa}$     & Nonce-derivation hashes, domain-separated instances of $H$ ($H_{\bullet}(\cdot) = H(\tau_{\bullet} \,\|\, \cdot)$, tags $\tau_{v} \neq \tau_{\kappa}$, both distinct from the untagged challenge hash). \\
    $\kappa_v$              & Secret nonce prefix, $\kappa_v = H_{\kappa}(x)$, domain-separated from the challenge hash; zeroized after use. \\
    $v$                     & Per-proof nonce, derived deterministically from the witness and the full context, $v = H_{v}(\kappa_v \,\|\, \mathsf{ctx})$; distinct contexts yield distinct $v$ up to a collision of $H_{v}$; zeroized after use. \\
    $V = [v]B$              & Prover commitment (first $\Sigma$-protocol message). \\
    $e$                     & Fiat--Shamir challenge, $e = H(B \,\|\, V \,\|\, \mathsf{ctx})$. \\
    $s$                     & Prover response, $s = v - e\,x \bmod \ell$. \\
    $\pi = (V, s)$          & The NIPoK proof (64 bytes); accept iff $V = [s]B + [e]X$. \\
    \bottomrule
  \end{tabularx}
  \vspace{-1.5em}
\end{table}

\subsection{The Discrete-Logarithm Assumption}\label{subsec:prelim-dl}

All protocol algebra takes place on the twisted Edwards curve
edwards25519~\cite{bernstein2006curve25519,rfc8032}, whose group of rational
points has order $8\ell$ for the prime $\ell$ of
Table~\ref{tab:cryto-notation}; every protocol operation is confined to the
subgroup $\mathbb{G} = \langle B \rangle$ of prime order $\ell$. Working in
$\mathbb{G}$ requires guarding against inputs of small order contributed by the
cofactor~$8$. The registration endpoint therefore accepts $X$ only
if its 32 bytes are the canonical encoding of a point (RFC~8032, \S5.1.3)
with $[8]X \neq \mathcal{O}$, which excludes the identity and every
small-order point, and $[\ell]X = \mathcal{O}$, which places $X$ in
$\mathbb{G}$. Verifiers on different curve libraries then accept the
same keys, and the hypothesis $X \in \mathbb{G}$ of \S\ref{sec:security}
is checked rather than assumed. The verifier repeats the cofactor guard
once per credential (Algorithm~\ref{alg:server-verify-proof}, Phase~A)
and accepts a response $s$ only if $0 \le s < \ell$, the rule
RFC~8032 sets for the $S$ of a signature.

\begin{definition}[Discrete-logarithm (DL) assumption in $\mathbb{G}$]\label{def:dl}
For a PPT adversary $\Adversary$, define
\[
  \mathsf{Adv}^{\mathrm{DL}}_{\Adversary}
  \;=\; \Pr\!\left[\, x' = x \;:\;
        x \uniformly \mathbb{Z}_{\ell}^{*},\;
        x' \gets \Adversary(B, [x]B) \,\right].
\]
The DL assumption for $\mathbb{G}$ states that
$\mathsf{Adv}^{\mathrm{DL}}_{\Adversary} \le \negl(\lambda)$ for every PPT
$\Adversary$.
\end{definition}
This is the elliptic-curve discrete-logarithm problem restricted to
$\mathbb{G}$~\cite{hankerson2004guide}. No algorithm better than the generic
$O(\sqrt{\ell}\,)$ attacks (Pollard's rho) is known for this curve, placing the
cost of the best known attack near $2^{126}$ group
operations~\cite{bernstein2006curve25519}. Every unforgeability result in
\S\ref{sec:security} reduces to Definition~\ref{def:dl}, with the
non-tight loss that Remark~\ref{rem:fs-status} evaluates.

\subsection{Proofs of Knowledge and \texorpdfstring{$\Sigma$}{Sigma}-Protocols}\label{subsec:prelim-sigma}

Let $\mathcal{R} \subseteq \mathcal{X} \times \mathcal{Y}$ be a binary relation
between statements and witnesses. A \emph{zero-knowledge proof of
knowledge}~\cite{goldwasser1989knowledge} for $\mathcal{R}$ lets a prover,
holding a witness $w$ with $(\mathsf{st}, w) \in \mathcal{R}$ for a public
statement $\mathsf{st}$, convince a verifier that it \emph{knows} such a
$w$, while revealing nothing about $w$ beyond that fact. (In NIPoK the
statement will be the enrolled public point $X$ and the witness the secret
scalar $x$; see Definition~\ref{def:rel}.) The proofs used in this paper are
$\Sigma$-protocols~\cite{damgard2002sigma}: three-move protocols in which
the prover sends a commitment $\com$, the verifier replies with a
challenge $\ch \uniformly \mathbb{Z}_{\ell}$, and the prover answers with
a response $\resp$, and which are complete, special-sound, and special
honest-verifier zero-knowledge (SHVZK). Supplementary
Section~\SuppSecProofs{} recalls the definition, and
Theorems~{\ref{thm:completeness}--\ref{thm:shvzk}} state the three
properties for NIPoK.

Special soundness formalizes knowledge (a witness is extractable from any
prover able to answer two distinct challenges on one commitment), and the
honest-verifier restriction of SHVZK is immaterial in our setting because,
after the transform of the next subsection, the challenge is computed by a
hash function rather than chosen by any verifier.

\subsection{The Fiat--Shamir Transform and Non-Interactive Proofs}\label{subsec:prelim-fs}

The Fiat--Shamir transform~\cite{fiat1986prove} removes the interaction from a
$\Sigma$-protocol by replacing the verifier's random challenge with a hash of
the transcript so far, evaluated by the prover itself as
\begin{equation}\label{eq:fs-challenge}
  \ch \;=\; H\big(\mathsf{st} \,\|\, \com \,\|\, \mbox{$\mathsf{aux}$}\big),
\end{equation}
where $\mathsf{st}$ is the statement and $\mathsf{aux}$ is optional
public auxiliary input. The resulting proof $\pi = (\com, \resp)$ is verified by recomputing
$\ch$ and checking the $\Sigma$-protocol equation; one message replaces three.
Security is analyzed in the random oracle model
(ROM)~\cite{bellare1993random}, which treats $H$ as a truly random function
that all parties, including the adversary, may only query. In the ROM, applying
Fiat--Shamir to a special-sound SHVZK $\Sigma$-protocol with
high-entropy commitments and a hard relation, such as Schnorr's, yields a
non-interactive proof of knowledge whose unforgeability reduces to the
underlying hard problem via the forking
lemma~\cite{pointcheval2000security,bellare2006forking}; the concrete,
non-tight bound and its mechanization status are stated in
\S\ref{sec:security} (Theorem~\ref{thm:fs-euf}).

Deployed systems have failed on both of the following points of
Eq.~\eqref{eq:fs-challenge}: the hash \emph{must} include the
statement $\mathsf{st}$ (the ``weak'' variant that hashes only the
commitment admits practical forgeries~\cite{bernhard2012fiatshamir}), and
every public value folded into $\mathsf{aux}$ becomes part of what the
proof attests to, so a fresh nonce, a channel identifier, and party
identities render the proof unusable outside that exact session, at zero
protocol cost.
Schnorr's protocol~\cite{schnorr1991efficient} in this non-interactive form
is specified in RFC~8235~\cite{rfc8235}, which computes the challenge as a hash of
the generator, the commitment, the public key, a user identifier, and
optional other information, in that order.
The protocol of \S\ref{subsec:nipok-protocol} follows this construction over
$\mathbb{G}$, with $\mathrm{id}_P$ as the user identifier and
$(N, \mathit{cb}, \mathrm{id}_V)$ as the other information. We collect
the values to which a proof is bound in the session context
$\mathsf{ctx} = (X, \mathrm{id}_P, N, \mathit{cb}, \mathrm{id}_V)$
(Table~\ref{tab:cryto-notation}), so that, with $\mathsf{st} = (B, X)$
and $\com = V$, the challenge, in the order of RFC~8235 rather than that
of~\eqref{eq:fs-challenge}, is
$e = H(B \,\|\, V \,\|\, \mathsf{ctx}) = H(B \,\|\, V \,\|\, X \,\|\,
\mathrm{id}_P \,\|\, N \,\|\, \mathit{cb} \,\|\, \mathrm{id}_V)$,
injectively encoded as in \S\ref{subsec:prelim-notation}. This hashed sequence, with $\mathsf{ctx}$ as defined here, is used
throughout \S\ref{sec:proposed-framework} and \S\ref{sec:security}. It carries no domain-separation tag,
which is sound here because no key pair is ever used both as a
NIPoK witness and as an Ed25519 signing key.

\subsection{Digital Signatures and Ed25519}\label{subsec:prelim-sig}

A signature scheme is a triple
$\Sig = (\algkeygen, \algsign, \algverify)$ with the usual syntax and
perfect correctness.

\begin{definition}[EUF-CMA~\cite{goldwasser1988signature}]\label{def:eufcma}
A signature scheme is existentially unforgeable under adaptive chosen-message
attack if every PPT $\Adversary$, given $\pk{}$ and a signing oracle
$\algsign(\sk{}, \cdot)$, outputs a valid pair $(m^{*}, \signature^{*})$ on a
message never submitted to the oracle with probability at most
$\negl(\lambda)$; we write
$\mathsf{Adv}^{\text{\normalfont EUF-CMA}}_{\Adversary}$ for this forgery
probability.
\end{definition}

Where the framework needs signatures (JARM and access tokens bound to
TPP certificates), it uses Ed25519~\cite{ed25519-jcen2012,rfc8032},
the Edwards-curve Digital Signature Algorithm (EdDSA) over
edwards25519 with SHA-512, yielding 64-byte signatures with
deterministic nonces; its EUF-CMA security (indeed strong unforgeability
for the variant of RFC~8032~\cite{rfc8032})
is formally established~\cite{brendel2021provable}.
Ed25519 is itself a Fiat--Shamir-transformed Schnorr scheme over the same
group $\mathbb{G}$, so NIPoK and the envelope's signatures share the same
algebraic setting and hash function, a deliberate design choice; the
implementations differ (\S\ref{subsec:system-impl} and \S\ref{subsec:c7-ablation}).

\subsection{Channel Binding, Freshness, and Authenticated Encryption}\label{subsec:prelim-ops}

\emph{TLS channel binding}~\cite{rfc5929} exports from a TLS connection a
value that names it, tying an application-layer authentication to the
channel on which it was performed. We use the certificate-based
\texttt{tls-server-end-point} binding of RFC~5929 (the hash of the
server's end-entity certificate), which depends only on that certificate
and not on the handshake, so it is stable across sessions to the same server.
Because $\mathit{cb}$ names the \emph{server endpoint}, a proof relayed
toward any other endpoint fails verification, while per-session
uniqueness is supplied by the one-time nonce below (the
per-session \texttt{tls-exporter} binding that RFC~9266~\cite{rfc9266}
defines for TLS~1.3 would be stronger, but the gateway that terminates
TLS would then have to pass the value of each connection to the authorization
server, which our deployment does not do). The
deployment of \S\ref{sec:impl_eval} computes
$\mathit{cb} = \mathrm{SHA}\mbox{-}256\big(\mathrm{DER}(\text{gateway
leaf certificate})\big)$, the value
Figure~\ref{fig:nipok-phase2-sequence} carries (DER denotes the
Distinguished Encoding Rules, and SHA-256 the Secure Hash Algorithm with a
256-bit digest). Fixing the digest
instead of deriving it from the certificate's signature algorithm makes
this a variant of RFC~5929, \S4.1, and \S\ref{sec:security} needs only
that $\mathit{cb}$ name the endpoint injectively. The value
$\mathit{cb}$ enters the NIPoK challenge via $\mathsf{ctx}$. A \emph{one-time nonce} $N$, issued by the verifier, stored, and
atomically consumed on first use, makes every proof single-use by
construction once folded into the challenge. The randomness in this
work, the server's nonce $N$, the PSU key $x$ generated at enrollment,
and the wallet's sealing material of
\S\ref{sec:proposed-framework}, is drawn from the default
cryptographically secure pseudorandom number generator
(CSPRNG) of the Java platform on Linux (NativePRNG), which is not an
SP~800-90A generator; a deployment that requires one selects the deterministic random bit
generator (DRBG) of the Java platform, which implements SP~800-90A~\cite{sp800-90a};
the proof nonce $v$ is not part of it, being
derived deterministically (Table~\ref{tab:cryto-notation}). Authenticated
encryption with associated data (AEAD), instantiated with
AES-256-GCM~\cite{fips197,sp800-38d}, is used on no NIPoK message
(NIPoK messages carry no secrets beyond TLS) but seals the witness at
rest inside the sealed wallet (\S\ref{subsec:nipok-protocol}).

\section{The Proposed Secure Framework}\label{sec:proposed-framework}

This section specifies \textbf{NIPoK-SE}, a security framework that couples
an authentication protocol built on a Non-Interactive Proof of
Knowledge (\textbf{NIPoK}) with a \emph{Security Envelope} (\textbf{SE}), a
layered set of standardized controls hardening the authorization flow through
which a customer grants a TPP access to their banking data. NIPoK is embedded
directly into the OAuth~2.0 framework~\cite{rfc6749} to instantiate the
resource-owner authentication step; the SE protects the surrounding flow
at three enforcement layers, the browser-mediated front-channel, the
TPP--bank back-channel, and the bank-internal service mesh, whose
controls \S\ref{subsec:system-arch} specifies. Two
principles guide the design: NIPoK supplies one possession
element of SCA, embedded in the OAuth~2.0 lifecycle
without interrupting the user workflow (\S\ref{sec:conclusion}
states what an SCA-compliant deployment adds), and the
non-interactive Fiat--Shamir transform collapses the three-move interactive
proof into a single challenge--response round trip, whose only server state is
an $O(1)$ one-time-nonce entry.

The flows specified and evaluated here exercise resource-owner
authentication and account-information consent;
\S\ref{sec:conclusion} delimits the framework's scope relative to
payment initiation and its dynamic-linking requirement.

\subsection[The NIPoK Protocol and Sealed Wallet]{The NIPoK Protocol and \protect{}Sealed Wallet}\label{subsec:nipok-protocol}

The defining requirement of NIPoK is that the witness
$x \in \mathbb{Z}_{\ell}^{*}$ never leave the custody boundary in plaintext.
We therefore encapsulate witness custody and proof generation in a
\textit{sealed wallet} exposing no accessor for $x$, so that only the public point
$X=[x]B$ and proofs $\pi=(V,s)$ cross its boundary (\S\ref{sec:security} states in what sense
$\pi$ gives an adversary without $x$ nothing it can use to recover $x$). Three measures close the remaining leakage
vectors, under a custody assumption we state rather than leave implicit:
the adversary may capture a heap snapshot of the client, but not the
whole address space of a rooted device (\S\ref{subsec:threat-model}).
The witness is sealed under AES-256-GCM~\cite{sp800-38d,fips197} with its
key-encryption key (KEK) held off-heap, so that, by design, no
plaintext of $x$ resides on the heap between proofs; unsealing is transient, with the plaintext zeroized on every path
including aborts; and the per-proof nonce is derived deterministically
inside the wallet, $\kappa_v = H_{\kappa}(x)$ and
$v = H_{v}(\kappa_v \,\|\, \mathsf{ctx})$ in the style of
RFC~8032~\cite{rfc8032}, so proof generation consumes no runtime
randomness. Reusing $v$ with two different challenges would reveal
$x$. The derivation excludes this in a fault-free execution, because $v$
binds the full context. Equal contexts give the same nonce and the same
proof, not a second equation in $x$, and distinct contexts give distinct
nonces except with probability at most $q^{2}/(2\ell)$ over $q$ proofs
when $H_{v}$ is modeled as a random oracle.
Algorithm~\ref{alg:wallet-seal-x} establishes the sealed state.

\begin{algobox}[!htb]
\noindent\rule{\linewidth}{1pt} \vspace{-2em}
\captionof{algorithm}{$\mathsf{Wallet\text{.}Seal}$: sealed custody of the witness} \vspace{-0.6em}
\label{alg:wallet-seal-x}
\noindent\rule{\linewidth}{0.4pt}
\begin{algorithmic}[1]
  \Input witness $x \in \mathbb{Z}^{*}_\ell$; group $\mathbb{G}=\langle B\rangle$.
  \Output wallet $\mathcal{W}=(X,\bar{x},\kappa_{\mathrm{off}})$, where
  $\bar{x}$ resides in on-heap memory $\mathcal{M}_{\mathrm{on}}$ and
  $\kappa_{\mathrm{off}}$ in off-heap memory $\mathcal{M}_{\mathrm{off}}$.
  \State $X \gets [x]B$ \Comment{public point, computed once}
  \State $k \xleftarrow{\$} \{0,1\}^{256}$ \Comment{sample KEK (on-heap, transient)}
  \State $\kappa_{\mathrm{off}} \gets k$ \Comment{keep the sole surviving copy off-heap}
  \State $\mathrm{iv} \xleftarrow{\$} \{0,1\}^{96}$ \Comment{GCM nonce; $k$ encrypts exactly once, so nonce reuse cannot occur}
  \State $(c\,\|\,\tau) \gets \mathsf{Enc}^{\mathrm{GCM}}_{k}(\mathrm{iv},\,x)$ \Comment{AES-256-GCM; tag $\tau\in\{0,1\}^{128}$, no associated data}
  \State $\bar{x} \gets \mathrm{iv}\,\|\,c\,\|\,\tau$ \Comment{sealed blob; $|\bar{x}|=|x|+28$ bytes}
  \State $\mathsf{zeroize}(k)$;\quad $\mathsf{zeroize}(x)$ \Comment{erase both plaintexts; only $(\bar{x},\kappa_{\mathrm{off}})$ survive}

  \State \Return $\mathcal{W}=(X,\bar{x},\kappa_{\mathrm{off}})$ \Comment{no accessor for $x$}

\end{algorithmic} \vspace{-0.5em}
\noindent\rule{\linewidth}{0.3pt}
\end{algobox}

The blob $\bar{x}$ is both confidential and integrity-protected, with
tampering detected at unsealing time
(Algorithm~\ref{alg:wallet-proof-gen} aborts with $\bot$). Recovering
$x$ requires \emph{both} the on-heap ciphertext
$\bar{x}\in\mathcal{M}_{\mathrm{on}}$ and the off-heap key
$\kappa_{\mathrm{off}}\in\mathcal{M}_{\mathrm{off}}$, so a heap dump
yields only ciphertext, and because $\kappa_{\mathrm{off}}$ is never
persisted, termination of the wallet renders $\bar{x}$ permanently
undecryptable.
These are properties of the algorithms, which our Java
realization (\S\ref{subsec:system-impl}) only approximates: the
cryptographic provider copies the key-encryption key into the heap at
each sealing and unsealing, and the arithmetic library keeps $x$ in
immutable scalar objects. The wallet cannot erase these copies, so a heap
snapshot taken before they are overwritten can expose~$x$.

\begin{algobox}[!htb]
\noindent\rule{\linewidth}{1pt} \vspace{-2em}
\captionof{algorithm}{$\mathsf{Wallet\text{.}Prove}$: proof generation (deterministic
nonce)} \vspace{-0.6em}
\label{alg:wallet-proof-gen}
\noindent\rule{\linewidth}{0.4pt}
\begin{algorithmic}[1]
\Input wallet $\mathcal{W}=(X,\bar{x},\kappa_{\mathrm{off}})$;
context $\mathsf{ctx}=(X,\mathrm{id}_P,N,\mathit{cb},\mathrm{id}_V)$;
\textbf{precomputed} basepoint table $T_B=\mathsf{Comb}(B)$.
\Output proof $\pi$. \emph{Postcondition:} no plaintext secret survives the
call: the nonce $v$, its secret prefix $\kappa_v$, and the transient plaintext of $x$ are zeroized on
every path, including abort. \vspace{0.3em}

\State \textbf{abort if} $\mathsf{ctx}.X \neq \mathcal{W}.X$
\Comment{the wallet proves only for its own public point}
\State $k \gets \kappa_{\mathrm{off}}$;\; $x \gets \mathsf{Dec}^{\mathrm{GCM}}_{k}(\bar{x})$;\;
$\mathsf{zeroize}(k)$;\; \textbf{abort if} $x=\bot$
\Comment{authenticated unseal; tag mismatch yields $\bot$; heap KEK copy erased on every path}
\State $\kappa_v \gets H_{\kappa}(x)$
\Comment{secret nonce prefix, domain-separated from $H$}
\State $v \gets H_{v}(\kappa_v \,\|\, \mathsf{ctx})$
\Comment{deterministic nonce; binds full context (RFC 8032-style)}
\State $\mathsf{zeroize}(\kappa_v)$
\State $V \gets \mathsf{CombMul}(T_B,\,v)$
\Comment{commitment $[v]B$, fixed-base comb via shipped $T_B$}
\State $e \gets H(B \,\|\, V \,\|\, \mathsf{ctx})$
\Comment{$H$ reduces modulo $\ell$}
\State $s \gets (v - e\cdot x) \bmod \ell$
\Comment{response}
\State $\mathsf{zeroize}(v)$;\quad $\mathsf{zeroize}(x)$
\State \Return $\pi=(V,s)$
\Comment{only $\pi$ leaves the wallet}
\end{algorithmic} \vspace{-0.5em}
\noindent\rule{\linewidth}{0.3pt}
\end{algobox}

The plaintext of $x$ reappears only inside
Algorithm~\ref{alg:wallet-proof-gen}, whose authenticated unseal (line~2)
verifies the GCM tag before it releases any plaintext. In our implementation the check of line~1 is made by the
caller, which builds $\mathsf{ctx}$ from the wallet's own public point; the
wallet does not repeat the comparison.

In Algorithm~\ref{alg:wallet-proof-gen}, with every field
length-prefixed (\S\ref{subsec:prelim-notation}) and SHA-512 reduced
modulo $\ell$, $H_{\kappa}$ hashes $(\tau_{\kappa}, x)$, $H_{v}$ hashes
$(\tau_{v}, \kappa_v, \mathsf{ctx})$, and $H$ hashes $(B, V, \mathsf{ctx})$,
with the tags $\tau_{\kappa} = \texttt{NIPoK-nonce-key-v1}$ and
$\tau_{v} = \texttt{NIPoK-nonce-v1}$. The first fields (18, 14, and
32~bytes) give the three inputs distinct length prefixes, which separates
their domains. Two messages cross the wire: the login page carries $N$,
and the login request carries $\mathrm{id}_P$ with the 96-byte
concatenation of $N$, $V$, and $s$; each side
takes $X$, $\mathit{cb}$, and $\mathrm{id}_V$ from its own state. As $v$
hashes every input of $e$ except the constant $B$ and $V=[v]B$, equal
contexts give equal nonces and equal challenges, so a repeated context
reproduces the same proof, and distinct contexts give distinct nonces up
to a collision of $H_{v}$. The derivation follows RFC~8032 in principle but not byte for
byte: Ed25519 takes its nonce key from the second half of a hashed seed
and uses neither tags nor length prefixes, whereas $x$ is a uniform scalar
here. The encoding concerns the prover alone, since the verifier never
recomputes $v$. The context separates accounts ($\mathrm{id}_P$, even
under a shared key, which an adversary can bring about because the
prototype's registration asks for no proof of possession,
\S\ref{subsec:c8-conformance}), verifiers and their TLS endpoints ($\mathrm{id}_V$,
$\mathit{cb}$), and sessions ($N$, fresh for each login page). The single
deployed version is labeled only by the two tags. A later version must
change the tags whenever it changes $\mathsf{ctx}$ or the challenge;
otherwise one nonce could be paired with two different challenges.

Both the commitment $V=[v]B$ and the verifier's recomputation are
fixed-base multiplications, which
Algorithms~\ref{alg:wallet-proof-gen} and~\ref{alg:server-verify-proof}
compute with a fixed-base
comb~\cite{limlee1994comb,pippenger1980powers}: $\mathsf{Comb}(P)$
precomputes a table $T_P$ once per point, from which
$\mathsf{CombMul}(T_P,a)$ returns $[a]P$. Section~\ref{subsec:system-impl}
gives the cost of the table and the implementation properties on which
we rely, and Supplementary Section~\SuppSecComb{} its construction.

We next specify how the Authorization Server validates this proof $\pi$ using only public information as Algorithm~\ref{alg:server-verify-proof} below.

\begin{algobox}[!htb]
\noindent\rule{\linewidth}{1pt} \vspace{-2em}
\captionof{algorithm}{$\mathsf{Server\text{.}Verify}$: proof verification with
fixed-base-comb precomputation for $X$} \vspace{-0.6em}
\label{alg:server-verify-proof}
\noindent\rule{\linewidth}{0.4pt}
\begin{algorithmic}[1]
\Input enrolled public point $X$; proof $\pi=(V,s)$;
context $\mathsf{ctx}=(X,\mathrm{id}_P,N,\mathit{cb},\mathrm{id}_V)$;
\textbf{precomputed} basepoint table $T_B=\mathsf{Comb}(B)$.
\Output $\mathsf{true}$ iff $\pi$ is valid for $(X,\mathsf{ctx})$;
$\mathsf{false}$ otherwise. \vspace{0.3em}

\Statex \hspace{-1.2em}\textbf{Phase A: $\mathsf{Precompute}(X)$,
executed \emph{once per credential}; result cached.}
\State $P_X \gets \mathsf{Decompress}(X)$;\; \textbf{abort if} $P_X=\bot$
\Comment{on-curve check, paid once and never on the hot path}
\State \textbf{assert } $\neg\,\mathsf{SmallOrder}(P_X)$
\Comment{$[8]P_X \neq \mathcal{O}$: cofactor guard, once per credential}
\State $T_X \gets \mathsf{Comb}(P_X)$
\Comment{fixed-base comb table of $X$}

\Statex \hspace{-1.2em}\textbf{Phase B: per authentication.}
\State \textbf{abort if} $s \ge \ell$
\Comment{canonical response, checked when $\pi$ is decoded}
\State \textbf{abort if} $\neg\,\mathsf{ConsumeNonce}(N)$
\Comment{atomic compare-and-delete; rejects spent or expired $N$ before any curve work}
\State $e \gets H(B \,\|\, V \,\|\, \mathsf{ctx})$
\Comment{recompute Fiat--Shamir challenge; $H$ reduces modulo $\ell$}
\State $R \gets \mathsf{CombMul}(T_X,\,e) + \mathsf{CombMul}(T_B,\,s)$
\Comment{two fixed-base combs $+$ one add; no decompress/guard here}
\State \Return $\big[\ \mathsf{Compress}(R) = V\ \big]$
\Comment{accept iff $V = [s]B + [e]X$}
\end{algorithmic} \vspace{-0.8em}
\noindent\rule{\linewidth}{0.3pt}
\end{algobox}
Phase~A of Algorithm~\ref{alg:server-verify-proof} runs once per
credential and its result is cached; Phase~B runs at each authentication
and rejects a non-canonical response ($s \ge \ell$) before it consumes
the nonce.
Operationally, the nonce store is keyed by $N$ alone, with a
time-to-live (TTL) equal to the authentication window. It has to be: the AS
issues $N$ before it learns which PSU will answer, since
$\mathrm{id}_P$ first reaches it with the proof. Verification consumes
the entry by an atomic compare-and-delete, and a proof arriving after
expiry is rejected exactly as one whose nonce is already spent. Binding
to the prover is not the store's job but the challenge's: $\mathrm{id}_P$
enters $e$, so a proof replayed under another identity fails the
verification equation rather than the lookup.
Figure~\ref{fig:nipok-phase2-sequence} renders the resulting
interaction, with the messages specified in \S\ref{subsec:c8-conformance}, between the \emph{customer-agent} (the prover, acting for the
PSU) and the bank's \emph{auth-server} (the verifier), with the wallet
boundary drawn explicitly.

\newsavebox{\nipokseqfigbox}
\begin{figure}
\centering
\sbox{\nipokseqfigbox}{%
\begin{tikzpicture}[x=1cm, y=1cm,
  >={Stealth[length=2.6mm]},
  font=\footnotesize,
  lifeline/.style={thick, black!60},
  actor/.style={draw, thick, fill=black!8, align=center, inner sep=4pt,
                minimum width=3.0cm},
  msg/.style={->, very thick},
  block/.style={draw, thick, fill=black!4, align=left, inner sep=5pt,
                rounded corners=1pt},
  walletbox/.style={draw, very thick, dashed, fill=black!6, align=left,
                    inner sep=5pt},
  note/.style={align=left, font=\scriptsize, text=black!70},
]

\node[actor] (AG) at (0,0)
  {\textbf{customer-agent}\\[-1pt](PSU prover)\\[-1pt]\scriptsize\textsc{customer cluster}};
\node[actor] (AS) at (8.4,0)
  {\textbf{auth-server}\\[-1pt](NIPoK verifier)\\[-1pt]\scriptsize\textsc{bank cluster}};
\draw[lifeline] (AG.south) -- (0,-15.55);
\draw[lifeline] (AS.south) -- (8.4,-15.55);

\draw[dashed, black!45] (4.2,-0.75) -- (4.2,-15.35);
\node[note, align=center, fill=white, inner sep=1.5pt] at (4.2,-1.15)
  {TLS 1.3 channel\\[-1pt]
   $\mathit{cb}=\mathrm{SHA}\mbox{-}256\big(\mathrm{DER}(\text{gateway leaf
   cert})\big)$};

\node[note, anchor=north east, align=right, fill=white, inner sep=1.5pt] at (9.7,-1.9)
  {stores only \mbox{$X=[x]B$} (public key)\\ one-time nonce store $N$};

\node[walletbox, anchor=north west, text width=3.5cm] at (-1.5,-1.9)
  {\textbf{Wallet boundary (\textsc{sealed})}\\[1pt]
   $\bar{x}=\mathsf{Enc}^{\mathrm{GCM}}_{\kappa_{\mathrm{off}}}(x)$ on-heap\\
   $\kappa_{\mathrm{off}}$ (KEK) off-heap\\
   no getter for $x$ };

\draw[<->, densely dashed, black!55] (0,-4.35) -- (8.4,-4.35)
  node[midway, above=1pt, font=\scriptsize, fill=white, inner sep=1pt]
  {(0)\;\; enrolled \mbox{$X=[x]B$} \ $\cdot$ \ TLS session established};

\draw[msg] (0,-5.1) -- (8.4,-5.1)
  node[midway, above=1pt, fill=white, inner sep=1pt]
  {(1)\;\; \texttt{GET /authorize}: request login challenge};

\draw[msg] (8.4,-5.9) -- (0,-5.9)
  node[midway, above=1pt, fill=white, inner sep=1pt]
  {(2)\;\; \mbox{login page with challenge $\{\,N \text{ (one-time nonce)}\,\}$}};
\node[note, anchor=east, align=right, fill=white, inner sep=1.5pt] at (8.3,-6.35)
  {sample fresh $N$;\; $\mathrm{store}(N)$};

\node[block, anchor=north west, text width=4.6cm] at (-1.5,-6.45)
  {\textbf{$\mathsf{Wallet.Prove}$: inside the boundary}\\[2pt]
   \mbox{$\mathsf{ctx}=(X,\mathrm{id}_P,N,\mathit{cb},\mathrm{id}_V)$}\\
   $x \gets \mathsf{Dec}^{\mathrm{GCM}}_{\kappa_{\mathrm{off}}}(\bar{x})$\\
   $\kappa_v \gets H_{\kappa}(x)$\\
   \mbox{$v \gets H_{v}(\kappa_v \,\|\, \mathsf{ctx})$;\;\; $\mathsf{zeroize}(\kappa_v)$}\\
   \mbox{$V \gets [v]B$}\\
   \mbox{$e \gets H(B \,\|\, V \,\|\, \mathsf{ctx})$}\\
   $s \gets (v - e\cdot x) \bmod \ell$\\
   \mbox{$\mathsf{zeroize}(v)$;\;\; $\mathsf{zeroize}(x)$}\\
   $\pi \gets (V,s)$\\
   \emph{only $X$ and $\pi$ cross the boundary}};

\draw[msg] (0,-11.6) -- (8.4,-11.6)
  node[midway, above=1pt, fill=white, inner sep=1pt]
  {(3)\;\; \mbox{\texttt{POST /psu/auth}\ $\{\,\mathrm{id}_P,\ N \,\|\, V \,\|\, s\,\}$}
   {\scriptsize(application layer over TLS)}};

\node[block, anchor=north east, text width=4.6cm] at (9.7,-12.15)
  {\textbf{$\mathsf{Verify}$ (server)}\\[2pt]
   \mbox{\textbf{abort if} $s \ge \ell$}\\
   \mbox{\textbf{abort if} $\neg\,\mathsf{ConsumeNonce}(N)$}\\
   \mbox{$e \gets H(B \,\|\, V \,\|\, \mathsf{ctx})$, own $\mathit{cb}$}\\
   \mbox{\textbf{accept} $\iff\; [s]B + [e]X = V$}};

\draw[msg] (8.4,-15.15) -- (0,-15.15)
  node[midway, above=1pt, fill=white, inner sep=1pt]
  {(4)\;\; \mbox{redirect} $\rightarrow$ \texttt{authorization\_code}\;
   {\scriptsize($\rightarrow$ PKCE token exchange)}};

\end{tikzpicture}%
}%
\ifdim\dimexpr\ht\nipokseqfigbox+\dp\nipokseqfigbox\relax>0.82\textheight
  \resizebox{!}{0.82\textheight}{\usebox{\nipokseqfigbox}}%
\else
  \resizebox{\columnwidth}{!}{\usebox{\nipokseqfigbox}}%
\fi
\caption[NIPoK authentication]{NIPoK authentication: the agent obtains a one-time nonce and
forms $\pi=(V,s)$ inside the sealed wallet; the bank
rejects a non-canonical response, consumes the nonce, recomputes the challenge
with its own channel-binding value, and accepts iff
$V=[s]B+[e]X$.}
\label{fig:nipok-phase2-sequence} \vspace{-1.5em}
\end{figure}
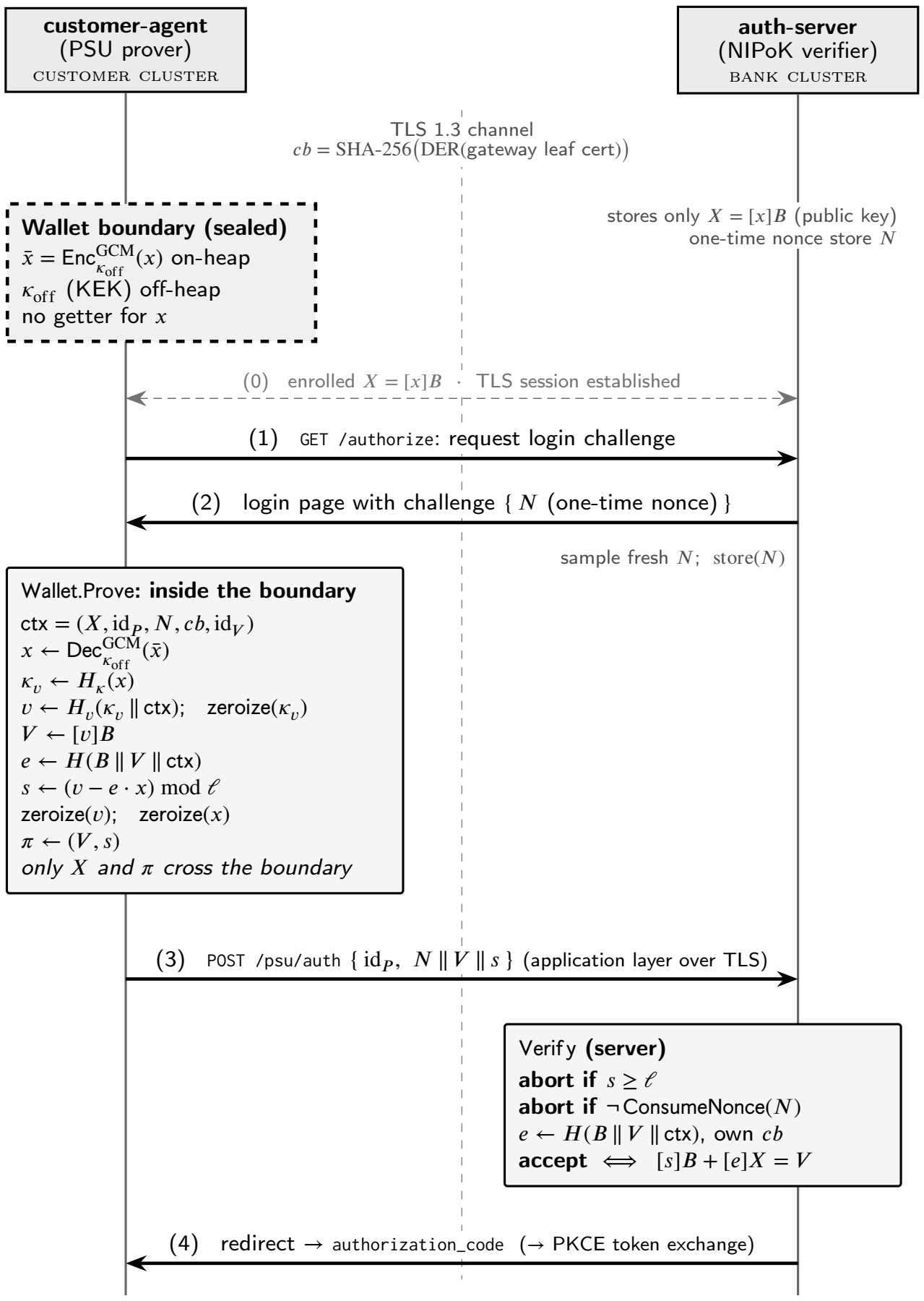

Two properties of this exchange matter below. \emph{First}, by design no long-term customer secret exists outside the
wallet: the verifier stores
only $X=[x]B$, so even a full disclosure of the database reveals no PSU
credential and, under the DL assumption in the ROM, provides no means of
impersonating the PSU (Theorem~\ref{thm:fs-euf} with
Remark~\ref{rem:det-nonce}). Once its nonce is consumed, a proof need not be secret. Until then
it is protected only by the confidentiality of TLS: the nonce store is not
tied to the session that requested the challenge, so whoever obtains an
unspent proof can submit it first (last paragraph of this subsection). \emph{Second}, the proof is bound to its nonce and endpoint: $e$ hashes
$N$, $\mathit{cb}$, the prover's key, and both identities, so an intercepted
$\pi$ can neither be replayed once its nonce is consumed nor
relayed to another endpoint, given the one-time
nonce store (Theorem~\ref{thm:cv-bound} and query~A1 of
\S\ref{subsec:tier1}).

The challenge, valid for 60~s in our implementation, must also
survive the lifecycle and failures of a deployment; Supplementary
Section~\SuppSecProtocolText{} gives the argument case by case. Revocation applies to
the next submission, even one answering an earlier challenge, and rotating the PSU's
key is revocation followed by re-enrollment (\S\ref{subsec:lifecycle});
no nonce material outlives the old key. Rotating the gateway certificate changes $\mathit{cb}$, so the
verifier's single expected value must be re-provisioned at the switch.
Concurrent
submissions of one $N$ meet at the compare-and-delete, which admits one
winner (\S\ref{subsec:tier1}). An AS crash empties
the in-memory store: outstanding challenges fail closed, and one consumed
just before the crash stays spent. A wallet
restored from a snapshot cannot repeat a nonce under a new challenge, and
no consumed entry can return, since the store is not persisted. Finally,
the store is not tied to the browser session that fetched the login page,
so a fresh challenge can be answered from another browser session of the
same AS. Exploiting this requires an unspent proof, hence a TLS compromise
or control of the client endpoint (\S\ref{subsec:threat-model}); binding
$N$ to its issuing session, which our implementation does not do, would
remove the case. The argument also relies on the agent taking
$\mathit{cb}$ from the TLS connection that delivered $N$, as ours does;
the models do not cover a wallet that does otherwise.

\subsection{System Architecture and Security Envelope}\label{subsec:system-arch}

\newsavebox{\archfigbox}
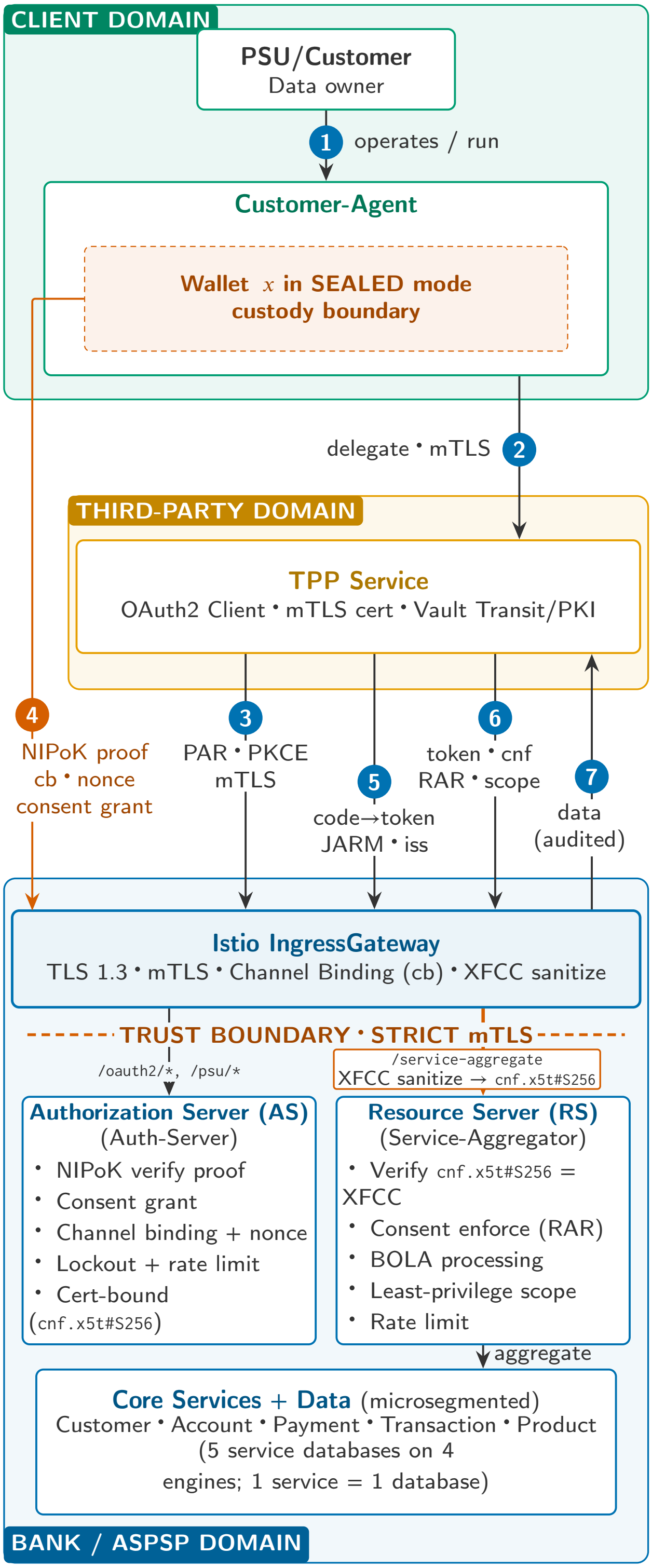
\begin{figure}
  \centering
  \sbox{\archfigbox}{\resizebox{\columnwidth}{!}{%
\begin{tikzpicture}[x=1mm, y=1mm,
  font=\small,
  >={Stealth[length=2.2mm,width=1.8mm]},
  fgnum/.append style={font=\footnotesize\bfseries, minimum size=4.2mm},
  fglab/.append style={font=\footnotesize},
  fgtag/.append style={font=\footnotesize\bfseries},
  cardtitle/.style={font=\small\bfseries},
  chip/.style={fglab, fill=white, rounded corners=1pt, inner sep=1.5pt, align=center},
]
\def\fgD{\,\scalebox{1.8}{$\cdot$}\,}

\node[fgband, draw=fgClient, fill=fgClient!8, minimum width=80mm, minimum height=49mm]
  (clientband) at (0,-24.5) {};
\node[fgband, draw=fgTpp, fill=fgTpp!8, minimum width=72mm, minimum height=24mm]
  (tppband) at (4,-73) {};
\node[fgband, draw=fgBank, fill=fgBank!5, minimum width=80mm, minimum height=85mm]
  (bankband) at (0,-151) {};

\node[fgtag, fill=fgClient!85!black, anchor=north west] at (clientband.north west) {CLIENT DOMAIN};
\node[fgtag, fill=fgTpp!85!black, anchor=north west] at (tppband.north west) {THIRD-PARTY DOMAIN};
\node[fgtag, fill=fgBank!85!black, anchor=south west] at (bankband.south west) {BANK / ASPSP DOMAIN};

\node[fgcard, draw=fgClient, minimum width=32mm, minimum height=10mm]
  (psu) at (0,-8) {\textbf{PSU/Customer}\\[-1pt] \footnotesize Data owner};

\node[fgcard, draw=fgClient, minimum width=70mm, minimum height=24mm]
  (ca) at (0,-34) {};
\node[cardtitle, anchor=north, text=fgClient!75!black] at ([yshift=-1.5pt]ca.north)
  {Customer-Agent};
\node[fgaccentbox, font=\footnotesize\bfseries, minimum width=60mm, minimum height=13mm]
  (wallet) at ($(ca.center)+(0,-2.5)$)
  {Wallet\, $x$ in SEALED mode\\ \footnotesize custody boundary};

\node[fgcard, draw=fgTpp, minimum width=70mm, minimum height=14mm]
  (tpp) at (4,-73.5)
  {\textbf{\textcolor{fgTpp!75!black}{TPP Service}}\\[-1pt]
   \footnotesize OAuth2 Client\fgD mTLS cert\fgD Vault Transit/PKI};

\node[fgcard, draw=fgBank, fill=fgBank!8, line width=0.9pt,
      minimum width=78mm, minimum height=12mm]
  (gw) at (0,-118.5)
  {\textbf{\textcolor{fgBank!75!black}{Istio IngressGateway}}\\[-1pt]
   \footnotesize TLS 1.3\fgD mTLS\fgD Channel Binding (cb)\fgD XFCC sanitize};

\node[fgcard, draw=fgBank, inner sep=2pt, align=center, anchor=north]
  (as) at (-19.5,-135.5)
  {{\footnotesize\bfseries\textcolor{fgBank!75!black}{Authorization Server (AS)}}\\[-2pt]
   {\footnotesize\textcolor{fgInk}{(Auth-Server)}}\\[1pt]
   \begin{tabular}{@{}>{\RaggedRight\footnotesize}p{35mm}@{}}
   \fgD~NIPoK verify proof\\
   \fgD~Consent grant\\
   \fgD~Channel binding $+$ nonce\\
   \fgD~Lockout $+$ rate limit\\
   \fgD~Cert-bound (\texttt{cnf.x5t\#S256})
   \end{tabular}};
\node[fgcard, draw=fgBank, inner sep=2pt, align=center, anchor=north]
  (rs) at (19.5,-135.5)
  {{\footnotesize\bfseries\textcolor{fgBank!75!black}{Resource Server (RS)}}\\[-2pt]
   {\footnotesize\textcolor{fgInk}{(Service-Aggregator)}}\\[1pt]
   \begin{tabular}{@{}>{\RaggedRight\footnotesize}p{35mm}@{}}
   \fgD~Verify \texttt{cnf.x5t\#S256} $=$ XFCC\\
   \fgD~Consent enforce (RAR)\\
   \fgD~BOLA processing\\
   \fgD~Least-privilege scope\\
   \fgD~Rate limit
   \end{tabular}};

\node[fgcard, draw=fgBank, minimum width=72mm, text width=68mm, align=center,
      minimum height=18mm]
  (core) at (0,-178.5)
  {\textbf{\textcolor{fgBank!75!black}{Core Services $+$ Data}}\ \footnotesize(microsegmented)\\[-1pt]
   \footnotesize Customer\fgD Account\fgD Payment\fgD Transaction\fgD Product\\[-2pt]
   \footnotesize (5 service databases on 4 engines; 1 service $=$ 1 database)};

\coordinate (tbL) at ($(gw.south)!0.30!(gw.south |- as.north)$);
\draw[fgAccent, dash pattern=on 3pt off 2pt, line width=1pt]
  ([xshift=3mm]bankband.west |- tbL) -- ([xshift=-3mm]bankband.east |- tbL);

\draw[fgflow] (psu.south) -- (ca.north -| psu.south) node[fgnum, pos=0.45](b1){1};
\node[chip, fill=fgClient!8, right=2pt of b1] {operates / run};

\draw[fgflow] (ca.south -| 24,0) -- (tpp.north -| 24,0) node[fgnum, pos=0.45](b2){2};
\node[chip, left=2pt of b2] {delegate\fgD mTLS};

\draw[fgflow, fgAccent] (wallet.west) -- (-36.5,-36.5) -- (-36.5,-112.5)
  node[fgnum, fill=fgAccent, pos=0.68](b4){4};
\node[chip, below=2pt of b4, xshift=6.5mm, text=fgAccent!75!black]
  {NIPoK proof\\ cb\fgD nonce\\ consent grant};

\draw[fgflow] (tpp.south -| -10,0) -- (gw.north -| -10,0) node[fgnum, pos=0.25](b3){3};
\node[chip, below=1.5pt of b3] {PAR\fgD PKCE\\ mTLS};
\draw[fgflow] (tpp.south -| 6,0) -- (gw.north -| 6,0) node[fgnum, pos=0.50](b5){5};
\node[chip, below=1.5pt of b5] {code$\to$token\\ JARM\fgD iss};
\draw[fgflow] (tpp.south -| 21,0) -- (gw.north -| 21,0) node[fgnum, pos=0.25](b6){6};
\node[chip, below=1.5pt of b6, xshift=-2mm] {token\fgD cnf\\ RAR\fgD scope};
\draw[fgflow] (gw.north -| 33,0) -- (tpp.south -| 33,0) node[fgnum, pos=0.52](b7){7};
\node[chip, below=1.5pt of b7, xshift=-1.5mm] {data\\ (audited)};

\draw[fgflow] (as.north |- gw.south) -- (as.north);
\draw[fgflow, line width=1.2pt, draw=fgAccent] (rs.north |- gw.south) -- (rs.north);
\node[fill=fgBank!5, inner sep=1.5pt, font=\footnotesize\bfseries, text=fgAccent!75!black]
  at (0,0 |- tbL) {TRUST BOUNDARY\fgD STRICT mTLS};
\node[fglab, font=\scriptsize, fill=fgBank!5, inner sep=1pt] at (-19.5,-132.5)
  {\mbox{\texttt{/oauth2/*, /psu/*}}};
\node[chip, font=\scriptsize, draw=fgAccent, line width=0.6pt] at (17.5,-132.2)
  {\texttt{/service-aggregate}\\[-1pt]
   XFCC sanitize $\to$ \texttt{cnf.x5t\#S256}};
\draw[fgflow] (rs.south) -- (core.north -| rs.south)
  node[fglab, right=2pt, pos=0.45]{aggregate};

\end{tikzpicture}

}}%
  \ifdim\dimexpr\ht\archfigbox+\dp\archfigbox\relax>0.82\textheight
    \resizebox{!}{0.82\textheight}{\usebox{\archfigbox}}%
  \else
    \usebox{\archfigbox}%
  \fi
  \caption{End-to-end open banking architecture: three mutually
distrusting trust domains joined by authenticated
channels, with the Security Envelope applied at all three layers.}
  \label{fig:architecture}
  \vspace{-1.8em}
\end{figure}

With the NIPoK protocol and wallet in place
(\S\ref{subsec:nipok-protocol}), Figure~\ref{fig:architecture} situates
them in a concrete open banking deployment organized into three mutually
distrusting \emph{trust domains} (\textit{Client}, \textit{Third-Party},
and \textit{Bank/ASPSP}, the account servicing payment service
provider), interconnected by authenticated channels: mutual TLS
between the TPP and the bank and inside the mesh, and TLS on the front
channel, where NIPoK authenticates the PSU to the bank. The
design goal is defense in depth: no single control is trusted in isolation,
and each addresses a distinct adversary class.

\noindent\textbf{Trust domains and their principals}

\textbf{\textit{Client Domain.}} The PSU (the customer) is the
resource owner and the origin of every authorization decision; it operates a
\textit{customer-agent} embedding the sealed wallet $\mathcal{W}$ of
\S\ref{subsec:nipok-protocol}, which holds the customer's sole long-term
secret under the sealed custody specified there.

\textbf{\textit{Third-Party Domain.}} The \textit{TPP Service} is
an authorized external provider that, upon PSU consent, accesses bank-hosted
resources on the PSU's behalf. As an OAuth~2.0 client, it authenticates
with an X.509 certificate and manages its keys through a PKI/transit
service; in particular, it is cryptographically excluded from customer
authentication, which runs end-to-end between $\mathcal{W}$ and the bank.

\textbf{\textit{Bank/ASPSP Domain.}} The bank exposes a single
hardened entry point, an \textit{Istio IngressGateway} terminating TLS~1.3
and enforcing mutual TLS, channel binding, and sanitization of the forwarded
client-certificate header (X-Forwarded-Client-Cert, XFCC). Three mesh rules make the forwarded header
trustworthy inside the boundary: the gateway strips any inbound \texttt{XFCC}
header before appending its own, workloads accept \texttt{XFCC} only over
\textsc{strict} mTLS from the gateway identity, and no other workload is
authorized to originate it; the certificate-binding check at the RS is
therefore exactly as strong as this gateway attestation.

Behind a strict trust boundary, the
\textit{Authorization Server (AS)} verifies NIPoK proofs, enforces
server-nonce freshness and channel binding, applies lockout and rate limits,
and issues certificate-bound access tokens carrying the confirmation claim
$\mathit{cnf}.\texttt{x5t\#S256}$ (the SHA-256 thumbprint of the TPP's
client certificate); the \textit{Resource Server (RS)}
re-checks the presented certificate against the token's confirmation claim
and enforces consent via Rich Authorization Requests (RAR)~\cite{rfc9396}, Broken
Object-Level Authorization (BOLA) guards, and least-privilege scopes before
aggregating data from the \textit{Core Services}. The core data plane is
microsegmented (one datastore per service), so a compromise of any
single service cannot laterally reach unrelated customer data.

\noindent\textbf{The Security Envelope}

The SE introduces no new protocol: it composes standardized
controls in layers, so that the proof-of-knowledge core is complemented by
transport, session, and network-level protections.

\noindent\textit{(i) Front-channel.} PAR~\cite{rfc9126} moves the
authorization parameters off the redirect onto a direct authenticated
back-end call, removing the user-agent from the integrity-critical path;
PKCE~\cite{rfc7636} binds the authorization code to the initiating client,
defeating code interception; JARM~\cite{jarm} signs (and optionally
encrypts) the authorization response, preventing tampering and mix-up.

\noindent\textit{(ii) Back-channel.} Access tokens are sender-constrained by
mutual TLS with certificate-bound tokens~\cite{rfc8705},
so a stolen bearer token is useless without the matching private key. We
prefer this to application-level DPoP proof-of-possession because the
binding is already terminated by the mesh, so the application only
compares the forwarded certificate with the token, at under 0.1~ms per
journey (Table~\ref{tab:c7-ablation}).

\noindent\textit{(iii) Bank-internal.} All east--west traffic runs under
Istio in \textsc{strict} mTLS with least-privilege workload authorization;
together with the gateway's header sanitization and the RS's binding check
described above, this closes the gap between edge authentication and
internal authorization.

Supplementary Table~\SuppTabStride{} (\S\ref{subsec:stride}) maps the controls above to
the threats they address and to the supporting evidence; the
resistance to credential theft, proof replay, and man-in-the-middle relay
that the NIPoK core and these layers provide is analyzed formally in
\S\ref{sec:security}. The protections attributed above to PAR,
PKCE, JARM, and certificate-bound tokens are those provided by their
specifications; \S\ref{sec:security} verifies their composition with
NIPoK symbolically (queries A2--A6) rather than re-proving each control;
queries A2 and~A4 do not exercise the PKCE and certificate-binding checks
(\S\ref{subsec:tier1}).

\subsection{End-to-End Cryptographic Flow}\label{subsec:e2e-full-flow}

The end-to-end flow spans the three trust domains of
\S\ref{subsec:system-arch} in five phases: enrollment, pushed authorization
(PAR/PKCE), NIPoK customer identification, token issuance, and
sender-constrained data access. Its cryptographic core is Phase~3.

\noindent\textbf{Phase 1: Enrollment.} Out of band, the customer-agent
initializes the wallet (Algorithm~\ref{alg:wallet-seal-x}) and enrolls
$X=[x]B$ at the AS, which stores it after the encoding and
subgroup checks of \S\ref{subsec:prelim-dl}; the TPP registers its client identity and X.509 certificate.

\noindent\textbf{Phase 2: Pushed authorization and PKCE.} When the PSU
initiates a service, the TPP generates a PKCE code challenge and pushes the
authorization parameters (scope and, where applicable, a Rich Authorization
Request) to the AS over mutual TLS via PAR~\cite{rfc9126}; the AS returns an
opaque \texttt{request\_uri}, handed to the customer-agent by front-channel
redirect. Request integrity therefore never depends on the customer-agent.

\noindent\textbf{Phase 3: NIPoK customer identification.} The AS issues a
one-time nonce $N$; together with the channel binding $\mathit{cb}$ derived from the server's TLS certificate and the two
identities, this fixes $\mathsf{ctx}=(X,\mathrm{id}_P,N,\mathit{cb},\mathrm{id}_V)$.
The wallet returns $\pi$ for this context
(Algorithm~\ref{alg:wallet-proof-gen},
Figure~\ref{fig:nipok-phase2-sequence}), the agent submits $\pi$ with the
\texttt{request\_uri}, and the AS verifies it
(Algorithm~\ref{alg:server-verify-proof}), with the replay and relay
properties stated in \S\ref{subsec:nipok-protocol}. A different verifier behind the same
certificate is excluded by $\mathrm{id}_V$. The CryptoVerif and ProVerif models
put $\mathrm{id}_V$ in the context but have a single verifier, so the case is
tested (Table~\ref{tab:c7-lifecycle}) but not modeled.

\noindent\textbf{Phase 4: Authorization grant and certificate-bound
token.} Upon a valid proof the AS issues an authorization code under
JARM~\cite{jarm}, integrity-protecting the response itself. The TPP
exchanges the code, presenting the PKCE code verifier and its client
certificate over mutual TLS; the AS validates both and issues a certificate-bound access token~\cite{rfc8705}
(\S\ref{subsec:system-arch}).

\noindent\textbf{Phase 5: Sender-constrained data access.} The TPP
presents the token to the RS over mutual TLS; the gateway forwards the
sanitized certificate header (XFCC). The RS first validates the token's
signature under the AS's verification key (so that only tokens genuinely
issued by the AS are considered), admits the request only if the token's
$\mathit{cnf}$ claim matches the presented certificate, and then enforces RAR
consent, BOLA guards, and least-privilege scope before aggregating data from
the microsegmented Core Services. The response returns over the authenticated
back-channel, and the RS logs the access with the token
identifier and the certificate thumbprint. The tamper-evident hash chain
of \S\ref{subsec:lifecycle} covers authentication, consent, and lockout
events, not these access records.

\subsection{Enrollment, Recovery, and Revocation Boundary}\label{subsec:lifecycle}

The wallet of \S\ref{subsec:nipok-protocol} protects the witness at
rest and in use; the credential it corresponds to, the public point $X$
the bank stores, has a lifecycle of its own, and we delimit here what
the protocol enforces in-band against what it deliberately delegates to
the bank's existing out-of-band know-your-customer identity
authority. The
protocol supplies the enforcement primitives; identity decisions stay
human-governed.

A credential moves \textsf{Unenrolled} $\rightarrow$ \textsf{Active}
only through the registration endpoint, which is gated by the
onboarding authority, accepts $X$ only after the encoding and
subgroup checks of \S\ref{subsec:prelim-dl}, and holds a
uniqueness constraint on the (PSU, method) pair, so no in-band request alone can replace an
enrolled public point. Recovery from a lost or compromised wallet
cannot re-key cryptographically, since the customer holds no copy
of the witness outside the wallet; it is the enrollment of a fresh $X'$, authorized by the same
out-of-band identity re-verification that governs first enrollment and
treated by the protocol as an administrative transition. Revocation is
the transition \textsf{Active} $\rightarrow$ \textsf{Revoked}: an
operator clears the credential's \emph{enabled} flag, after which
verification against the old $X$ fails and no proof from the lost
wallet is accepted. Revocation is triggered by the identity decision,
not by a self-service protocol message, precisely so that possession
of a stolen wallet cannot revoke a legitimate credential.

A race between a lost-wallet claim and an attacker's claim is
therefore resolved by single-authority arbitration rather than by
cryptography: the uniqueness constraint admits at most one enabled
credential per (PSU, method), the onboarding gate funnels both claims
to the same authority, and the out-of-band re-verification is the
tie-breaker, so an attacker who fails it can neither revoke nor
supersede the victim's active credential. Authentication, consent, and
lockout transitions are appended to a tamper-evident audit log, a hash
chain $h_i = \mathrm{SHA}\mbox{-}256\big(h_{i-1} \,\|\,
\mathrm{canonical}(\mbox{$\mathit{rec}_i$})\big)$ with an Ed25519 signature per record, so
their sequence is
verifiable after the fact. Enrollment and revocation are not yet
chained, so the two transitions that an audit of a disputed credential
would reach for first are covered by the identity authority's own
records rather than by the log; adding them is a small extension and the
intended operating posture.

An attacker who passes the re-verification has its own key
enrolled for the victim (\S\ref{subsec:threat-model}). A deployment
therefore requires five controls, which Supplementary
Section~\SuppSecProtocolText{} specifies. (i)~Re-verification takes place at the level of
the initial identity proofing~\cite{nist80063b}, in a secure environment
or under SCA~\cite{rts2018}. (ii)~The registration token is single-use
and short-lived and is bound to the verified customer and to the new key.
(iii)~The previous credential is revoked before the new key becomes
active, and the tokens and consents granted since the reported loss are
reviewed. (iv)~Every enrollment and recovery is notified to the addresses
on record, by an independent mechanism and before the new key becomes
active. (v)~Recovery requests are limited per customer, each recovery
decision needs a second operator, and the audit log is extended as noted
above. Our
testbed implements the enforcement primitives of this subsection but none
of these controls: a shared onboarding token stands in for the identity
authority, and revocation and re-enrollment are operator actions.
Table~\ref{tab:c7-lifecycle} exercises these operator actions
ten times through the gateway, each with the expected result.
As for the passwordless properties, recovery leaves each
authentication as strong as before, since no reusable secret crosses the
wire and every proof stays bound to its nonce, channel, and identities,
but it bounds the security of the account by the easier of two paths,
forging a proof or passing recovery. Recovery by a knowledge question, or
by a one-time code over a channel the adversary may control, would
reintroduce a secret that can be guessed or phished, and recovery by
answers stored at the bank would again let a database breach lead to
impersonation. Under controls (i)--(v), recovery is a rare, announced, and
auditable decision taken by people: NIPoK-SE narrows the human control
point rather than removing it (\S\ref{sec:conclusion}).

\FloatBarrier

\section{Security Analysis}\label{sec:security}

We analyze NIPoK-SE at the three levels at which it can fail:
the algebraic hardness underpinning the proof system, the computational
composition of that proof with the surrounding OAuth~2.0 exchange, and the
symbolic logic of the end-to-end flow across trust domains. Table~\ref{tab:claims-scope} summarizes,
layer by layer, what this section establishes formally, what it assumes,
and what \S\ref{sec:impl_eval} only measures.

\begin{table*}[tbp]
  \centering
  \caption[Scope of the claims by layer]{Scope of the claims by
    layer: properties established formally, with the results that establish
    them; assumptions not proved; and quantities only measured on the
    testbed of \S\ref{sec:impl_eval}. $\mathcal{D}_{\Sigma}$ is the EasyCrypt
    development, $\mathcal{G}_{\mathrm{auth}}$ the CryptoVerif model, and
    $\mathcal{M}_{\mathrm{E2E}}$, $\mathcal{M}_{\mathrm{NIPoK}}$, and
    $\mathcal{M}_{\mathrm{cust}}$ the ProVerif models of
    \S\ref{subsec:framework}.}
  \label{tab:claims-scope}
  \begin{floatpart}
  \scriptsize
  \setlength{\tabcolsep}{2.2pt}
  \begin{tabularx}{\linewidth}{@{}>{\raggedright\arraybackslash}p{2.2cm}>{\raggedright\arraybackslash}X>{\raggedright\arraybackslash}X>{\raggedright\arraybackslash}X@{}}
    \toprule
    \textbf{Layer} & \textbf{Formally established} & \textbf{Assumed, not proved} & \textbf{Measured (\S\ref{sec:impl_eval})} \\
    \midrule
    NIPoK proof (Schnorr $\Sigma$-protocol with Fiat--Shamir) &
      Completeness, special soundness, and perfect SHVZK of the
      interactive protocol with a uniform nonce
      (Theorems~\ref{thm:completeness}--\ref{thm:shvzk}; machine-checked in
      $\mathcal{D}_{\Sigma}$, Theorem~\ref{thm:shvzk} up to one elementary step); EUF-CMA with bound~\eqref{eq:fs-bound}
      (Theorem~\ref{thm:fs-euf}; classical forking argument, not
      mechanized, Remark~\ref{rem:fs-status}); deterministic nonce, with a
      further loss (Remark~\ref{rem:det-nonce}; classical) &
      DL hardness in $\mathbb{G}$; $H$ as a random oracle;
      $X\in\mathbb{G}$ checked at enrollment &
      Proving \textbf{\FairNipokProve}~\textmu s from a resident witness and
      verification \textbf{\FairNipokVerify}~\textmu s (JMH, 95\% confidence
      intervals over 10~forks); a 64-byte proof in a \textbf{\PayloadNipok}-byte payload \\
    \addlinespace[2pt]
    Authentication step (proof bound to $N$, $\mathit{cb}$,
    $\mathrm{id}_P$, $\mathrm{id}_V$; one-time nonce store) &
      Injective agreement on $(X,N,\mathit{cb})$ with
      bound~\eqref{eq:cv-bound} (Theorem~\ref{thm:cv-bound}; CryptoVerif
      $\mathcal{G}_{\mathrm{auth}}$, context without $\mathrm{id}_P$);
      anti-replay and anti-relay (ProVerif query~A1 on
      $\mathcal{M}_{\mathrm{E2E}}$; $\mathcal{M}_{\mathrm{NIPoK}}$) &
      A linearizable single-instance nonce store; $\mathit{cb}$ names the
      server endpoint injectively; TLS~1.3 secure and the gateway key
      uncompromised; an unspent proof stays confidential in transit,
      since the deployed store, unlike the models, accepts a nonce from any
      session (\S\ref{subsec:nipok-protocol}); binding to the authorization
      request rests on the AS session state and PAR
      (\S\ref{subsec:threat-model}) &
      Nonce store \CsevNonceOneUs~\textmu s, channel binding
      \CsevCbUs~\textmu s (Table~\ref{tab:c7-ablation}); failure classes
      rejected at their stage (Table~\ref{tab:c7-lifecycle}) \\
    \addlinespace[2pt]
    Sealed wallet (custody of $x$) &
      Symbolic custody pair $\mathcal{M}_{\mathrm{cust}}$, which restates
      the custody assumption and says nothing about the implementation:
      $x$ stays secret when only the sealed blob is disclosed and is
      recovered once the off-heap key is disclosed too &
      An adversary limited to a heap snapshot, not a full-process dump on a
      rooted device; AEAD security of AES-256-GCM; transient unsealing and
      zeroization are implementation measures
      (Algorithm~\ref{alg:wallet-proof-gen}), not modeled &
      Unsealing \CsevUnsealUs~\textmu s; proving
      \CsevSealedOverheadUs~\textmu s slower than from a resident witness
      (Table~\ref{tab:c7-ablation}) \\
    \addlinespace[2pt]
    OAuth~2.0/FAPI Security Envelope (PAR, PKCE, JARM, certificate-bound
    tokens, RAR) &
      Symbolic composition on $\mathcal{M}_{\mathrm{E2E}}$: code--token
      correspondence (A2), JARM authenticity (A3), token integrity (A4),
      RAR consent binding (A5/A6, non-vacuous by
      Remark~\ref{rem:teeth}); the model contains the PKCE,
      certificate-binding, and token-signature checks, but no query
      exercises them &
      EUF-CMA of Ed25519 for JARM and token signatures; the protections
      of PKCE and of certificate-bound tokens as their specifications
      state them~\cite{rfc7636,rfc8705}, with collision
      resistance of SHA-256 for PKCE; JARM modeled for authenticity only,
      its JSON Web Encryption (JWE) confidentiality assumed; the RS's view
      of the client certificate rests on the gateway's XFCC attestation &
      End-to-end, all layers together: knee \textbf{\LtNipokKnee{}}
      offered journeys/s, about \LtNipokKneeServed{} served (\LtNipokServedLong{} in 60-s runs at 100\% of the knee), the ceiling of the testbed; 99th-percentile (p99) latency \textbf{59--102}~ms at 30--60\% of
      the knee (medians over six blocks); \textbf{\LtNipokCpuMs}~ms of authorization-server CPU per journey;
      its three signed objects \CsevEnvSignedMs~ms (Table~\ref{tab:c7-ablation}) \\
    \addlinespace[2pt]
    Deployment and operations &
      None; the STRIDE and OWASP assessments of \S\ref{subsec:stride} and
      Supplementary Section~\SuppSecOwasp{} are structured arguments, not
      proofs &
      Authentic enrollment and out-of-band re-enrollment
      (\S\ref{subsec:lifecycle}); no adversary able to compute discrete
      logarithms (no quantum adversary) &
      One workstation running three co-located clusters on 24 shared
      virtual CPUs (vCPUs); no wide-area delay except the injected
      round-trip-time (RTT) sweep; every mechanism measured in six replicate blocks \\
    \bottomrule
  \end{tabularx}
  \end{floatpart}
  \vspace{-1.5em}
\end{table*}

\subsection{Threat Model, Assets, and Security Goals}\label{subsec:threat-model}

\noindent\textbf{Adversaries.} We consider two adversaries. The symbolic
adversary $\mathcal{A}_{\mathrm{sym}}$ is the standard Dolev--Yao
attacker~\cite{dolev1983security}. It controls the public front-channel
entirely, may intercept, modify, drop, replay, and inject messages, and may
register its own key material, but it cannot break cryptographic
primitives, which are idealized. The computational adversary
$\mathcal{A}_{\mathrm{comp}}$ is any PPT
algorithm; against it, primitives are only as strong as their underlying
assumptions. Both adversaries know all public values ($X$, the certificate
hashes, and every public key). Neither is given the witness $x$, nor the
gateway's TLS private key; an adversary that possessed the latter would, in
effect, be the bank.

\noindent\textbf{Client endpoint.} Neither adversary controls
the PSU's device: the sealed wallet assumes a trusted client endpoint and
protects $x$ only against disclosure of the heap, which in the algorithms
yields the sealed blob alone ($\mathcal{M}_{\mathrm{cust}}$,
\S\ref{subsec:framework}); our Java realization only approximates this
(\S\ref{subsec:nipok-protocol}).
Malware with the privileges of the
wallet, a compromised operating system, or root access on the device can
read the off-heap key together with the blob, capture $x$ while it is
unsealed, or have the wallet answer challenges for the adversary. A
malicious browser can also misrepresent the request that the PSU
approves, although PAR prevents it from altering the request. Channel
binding does not help, as such an adversary uses the PSU's own TLS
sessions: it can authenticate as the PSU while it controls the endpoint
and, once it holds $x$, until the credential is revoked
(\S\ref{subsec:lifecycle}). The same adversary can attack the derivation
of the nonce: as for EdDSA~\cite{poddebniak2018fault}, a fault that makes the wallet answer one
context twice with different challenges pairs one nonce with two
challenges and discloses $x$. A hedged derivation, which mixes fresh
randomness into $H_{v}$, would limit this~\cite{aranha2020hedged} and is not implemented. Apart from the counterfactual model of
$\mathcal{M}_{\mathrm{cust}}$, no tier models this adversary; user
verification at wallet unlock and hardware-backed custody would narrow its
reach (\S\ref{sec:conclusion}).

\noindent\textbf{Enrollment and recovery.} Every result of this
section is stated for the enrolled key $X$, so registration is itself an
attack surface. An adversary that registers its own key for its own
account, as $\mathcal{A}_{\mathrm{sym}}$ may, is a legitimate principal.
One that passes or influences the identity verification behind another
customer's enrollment or recovery obtains an enrolled key for that
customer, whose proofs are genuine: no result of this section is violated,
and the point of compromise moves from the proof to registration. All
models fix the enrolled key in advance (\S\ref{subsec:framework});
\S\ref{subsec:lifecycle} gives the controls on which authentic
(re-)enrollment rests and the effect of recovery on the passwordless
properties.

\noindent\textbf{Assets.} In decreasing order of criticality: (i) the PSU's
long-term witness $x$; (ii) the ability to produce an accepting proof $\pi$ for
a live session; (iii) access tokens and authorization codes; (iv) the consent
grant and the customer data it authorizes.

\noindent\textbf{Security goals.} Table~\ref{tab:goals} states the properties we
require. Goal $\mathsf{G}_0$ concerns wire-level secrecy; $\mathsf{G}_1$--$\mathsf{G}_3$ concern the proof system itself,
$\mathsf{G}_4$ the authentication step, and $\mathsf{G}_5$--$\mathsf{G}_8$ the
surrounding envelope.

\begin{table}[tbp]
  \centering
  \caption{Security goals and the tier at which each is discharged.}
  \label{tab:goals}
  \small
  \setlength{\tabcolsep}{3pt}
  \begin{tabularx}{\columnwidth}{@{}llX@{}}
    \toprule
    \textbf{Goal} & \textbf{Tier} & \textbf{Statement} \\
    \midrule
    $\mathsf{G}_0$ & 1 & Witness secrecy (symbolic): $x$ never reaches the attacker in the end-to-end flow. \\
    $\mathsf{G}_1$ & 3 & Completeness: an honest prover is always accepted. \\
    $\mathsf{G}_2$ & 3 & Knowledge soundness: two accepting transcripts with distinct challenges on one commitment yield $x$ (special soundness, machine-checked); for the non-interactive proof, unforgeability under DL in the ROM (Theorem~\ref{thm:fs-euf}, not mechanized). \\
    $\mathsf{G}_3$ & 3 & Zero-knowledge: perfect SHVZK of the interactive protocol (machine-checked); proofs are simulatable without $x$ in the programmable ROM (Supplementary Game~\SuppGameSim, not mechanized), for the derived nonce with the loss of Remark~\ref{rem:det-nonce}. \\
    $\mathsf{G}_4$ & 1,2 & Injective agreement on $(X,N,\mathit{cb})$: anti-replay and anti-relay. \\
    $\mathsf{G}_5$ & 1 & Code--token correspondence: each token stems from exactly one issued code. \\
    $\mathsf{G}_6$ & 1 & JARM authenticity: a code accepted by the TPP was issued by the AS. \\
    $\mathsf{G}_7$ & 1 & Token integrity at the RS: a served token was issued by the AS. \\
    $\mathsf{G}_8$ & 1 & Consent (RAR) binding: data released only for consented resources. \\
    \bottomrule
  \end{tabularx}
  \vspace{-1.5em}
\end{table}

\noindent\textbf{Assumption stack.} Our guarantees rest on: the
DL assumption in the prime-order subgroup $\mathbb{G}$ of
edwards25519~\cite{bernstein2006curve25519}; the ROM for
the hash-to-scalar function $H$ instantiated with SHA-512; EUF-CMA security of
Ed25519~\cite{brendel2021provable,rfc8032} for the JARM and access-token
signatures; AEAD security of AES-256-GCM~\cite{sp800-38d,fips197} for the sealed
wallet; collision resistance of SHA-256 for the PKCE challenge~\cite{rfc7636};
and the security of the TLS~1.3 channel from which the binding value
$\mathit{cb}$ is derived~\cite{rfc5929}.

\noindent\textbf{What the proof does not bind.} The context
$\mathsf{ctx}=(X,\mathrm{id}_P,N,\mathit{cb},\mathrm{id}_V)$ carries no
field of the authorization request: neither the \texttt{request\_uri}, nor
the requested scope, nor the RAR details. A proof therefore attests that a
PSU holding $x$ answered a specific challenge on a specific channel, and
the binding of that act to \emph{this} authorization request is a
deployment property, carried by the authorization server's session state
and by the fact that PAR pushes the request parameters over the
mutually authenticated back channel rather than through the agent. No tier
below models it, and $\mathsf{G}_8$ constrains consent at the resource
server rather than at the proof. \S\ref{sec:conclusion} states the
extension that would close the gap.

\subsection{A Three-Tier Verification Framework}\label{subsec:framework}

No single tool establishes all of Table~\ref{tab:goals}. Symbolic provers
such as ProVerif~\cite{blanchet2022proverif} scale to an end-to-end flow
with unbounded sessions but idealize cryptography, so soundness of the
Fiat--Shamir transform is \emph{assumed}, not proved, and we know of
no computational-soundness result, in the tradition of Abadi and
Rogaway~\cite{abadi2002reconciling}, that transfers the conclusions of the
symbolic models of this section to the computational setting.
The computational tier addresses this gap for the proof and the
authentication step.

Accordingly we organize the analysis as three tiers, in which
Tier~3 supports the premise of Tier~2 and Tier~2 bounds what Tier~1
idealizes for the proof, with the un-mechanized links stated
in Remarks~\ref{rem:det-nonce} and~\ref{rem:fs-status} and the residual gaps summarized in
\S\ref{sec:conclusion}. \emph{Tier~3}
(EasyCrypt~\cite{barthe2011easycrypt}, machine-checked; development
$\mathcal{D}_{\Sigma}$) proves completeness, special soundness, and
perfect SHVZK of the $\Sigma$-protocol.
\emph{Tier~2} (CryptoVerif, game-based computational; model
$\mathcal{G}_{\mathrm{auth}}$) \emph{bounds} the advantage against the
composed authentication step. \emph{Tier~1} (ProVerif, symbolic
Dolev--Yao; models $\mathcal{M}_{\mathrm{E2E}}$,
$\mathcal{M}_{\mathrm{NIPoK}}$, and the custody pair
$\mathcal{M}_{\mathrm{cust}}$) \emph{covers the breadth} neither computational model attempts
(Tables~\ref{tab:goals} and~\ref{tab:proverif}). The complete
artifact (all mechanized models and the scripts that reproduce every
result below) is publicly archived~\cite{nipok-artifact}.

The tiers are linked as follows.
Theorems~{\ref{thm:completeness}--\ref{thm:shvzk}} hold without
computational assumptions and are machine-checked in $\mathcal{D}_{\Sigma}$,
Theorem~\ref{thm:shvzk} up to one elementary step, for the interactive
protocol with a uniformly sampled nonce.
Theorem~\ref{thm:fs-euf} turns special soundness and SHVZK into EUF-CMA
security of the Fiat--Shamir scheme under the DL assumption in the ROM, and
Remark~\ref{rem:det-nonce} carries it over, with a further loss, to the
deterministic nonce of Algorithm~\ref{alg:wallet-proof-gen}. These two classical steps are the
un-mechanized links noted above. $\mathcal{G}_{\mathrm{auth}}$ takes this
EUF-CMA property (the term $\mathsf{P_{sign}}$ of~\eqref{eq:cv-bound}) as
its only cryptographic premise and proves injective agreement for the
authentication step (Theorem~\ref{thm:cv-bound}). Tier~1 is not
quantitative: ProVerif treats the proof, the Ed25519 signatures, the hash
functions, and the authenticated encryption of the wallet as perfect. For
the proof, the lower tiers support this idealization (query~S1 has its
computational counterpart in the zero-knowledge goal $\mathsf{G}_3$, and
query~A1 in Theorem~\ref{thm:cv-bound}). Query~A3 rests on the idealized
JARM signature, whose computational assumption no tier proves; A2 and~A4
follow from the session structure and the private back channels of the
model, and A5 and~A6 from the consent checks at the resource server
(Remark~\ref{rem:teeth}).

Each step from the core protocol toward the composed OAuth flow
introduces abstractions, which Table~\ref{tab:proverif}(a) records component
by component. $\mathcal{D}_{\Sigma}$ works in an abstract cyclic group of
prime order with an interactive challenge, leaving out the edwards25519
encoding, the cofactor checks of Algorithm~\ref{alg:server-verify-proof},
and the hash. $\mathcal{G}_{\mathrm{auth}}$ replaces the proof by a
deterministic signature over $\mathsf{ctx}^{-}$ (\S\ref{subsec:tier2}).
The ProVerif models replace it by a symbolic term that verifies only
under the same witness and context, with a private channel per mTLS leg,
which assumes that TLS authenticates both ends and that the gateway
forwards the client certificate faithfully. In every model a nonce is
accepted only by the verifier session that issued it, whereas the deployed
store accepts it from any session of the AS
(\S\ref{subsec:nipok-protocol}); the models therefore do not cover an
adversary that obtains an unspent proof. The enrolled key is
preinstalled, and no model covers enrollment, re-enrollment, lockout, rate
limiting, token expiry, or refresh tokens.
$\mathcal{G}_{\mathrm{auth}}$, $\mathcal{M}_{\mathrm{NIPoK}}$, and
$\mathcal{M}_{\mathrm{E2E}}$ were run on the reduced context
$\mathsf{ctx}^{-}$ of \S\ref{subsec:tier2}, which omits $\mathrm{id}_P$;
none was run on the deployed context. Each model has a single prover,
for which $\mathrm{id}_P$ would be the same public constant in every
proof, so adding it to an injectively encoded context changes no query
result. What $\mathrm{id}_P$ adds is the separation of accounts under a
shared key, which no model covers.

\subsection{Tier 3: The NIPoK \texorpdfstring{$\Sigma$}{Sigma}-Protocol}\label{subsec:tier3}

We first fix the object of study.

\begin{definition}[NIPoK relation]\label{def:rel}
  The relation proved by NIPoK is the discrete-logarithm relation
  \[
    \mathcal{R}_{\mathrm{DL}}
      \;=\; \bigl\{ (X,x) \in \mathbb{G}\times\mathbb{Z}_{\ell}^{*}
              \;:\; X = [x]B \bigr\},
  \]
  in which the statement is the enrolled public point $X$ and the witness is the
  PSU's secret scalar $x$. (The machine-checked development states
  $\mathcal{R}_{\mathrm{DL}}$ over all of $\mathbb{Z}_{\ell}$; the two
  formulations coincide for enrolled statements, since Phase~A of
  Algorithm~\ref{alg:server-verify-proof} rejects the identity
  $X=\mathcal{O}$ and hence excludes $x=0$.)
\end{definition}

The interactive $\Sigma$-protocol underlying NIPoK is
$(\mathsf{Commit},\mathsf{Challenge},\mathsf{Respond})$ with $\mathsf{Commit}$
drawing $v \uniformly \mathbb{Z}_{\ell}$ and sending $V=[v]B$, $\mathsf{Challenge}$
returning $e \in \mathbb{Z}_{\ell}$, and $\mathsf{Respond}$ returning
$s = v - e\,x \bmod \ell$; the verifier accepts iff
\begin{equation}\label{eq:verify}
  V \;=\; [s]B + [e]X .
\end{equation}
The Fiat--Shamir transform~\cite{fiat1986prove} makes it non-interactive by
setting $e = H(B \,\|\, V \,\|\, \mathsf{ctx})$, binding the proof to
the session context $\mathsf{ctx}$ of Table~\ref{tab:cryto-notation}.

\begin{theorem}[Completeness]\label{thm:completeness}
  For every $(X,x)\in\mathcal{R}_{\mathrm{DL}}$ and every context, an honest
  prover is accepted with probability $1$.
\end{theorem}

\begin{theorem}[Special soundness]\label{thm:soundness}
  There is a deterministic polynomial-time extractor $\mathsf{Ext}$ which, on
  input $X\in\mathbb{G}$ and two accepting transcripts $(V,e_1,s_1)$ and
  $(V,e_2,s_2)$ that share the commitment $V$ and satisfy
  $e_1 \not\equiv e_2 \pmod{\ell}$, outputs the witness
  \begin{equation}\label{eq:extractor}
    x \;=\; (s_1-s_2)\,(e_2-e_1)^{-1} \bmod \ell ,
  \end{equation}
  which satisfies $X=[x]B$.
\end{theorem}

\begin{theorem}[Perfect special honest-verifier zero-knowledge]\label{thm:shvzk}
  Define the simulator $\mathsf{Sim}$ that, on input $(X,e)$, draws
  $s \uniformly \mathbb{Z}_{\ell}$, sets $V \gets [s]B + [e]X$, and returns
  $(V,e,s)$. For every $(X,x)\in\mathcal{R}_{\mathrm{DL}}$ and every
  $e\in\mathbb{Z}_{\ell}$, the output of $\mathsf{Sim}(X,e)$ is distributed
  identically to a real transcript with challenge $e$.
\end{theorem}

The proofs of
Theorems~{\ref{thm:completeness}--\ref{thm:shvzk}} are the standard ones
for Schnorr's protocol and are given in Supplementary
Section~\SuppSecProofs, where Game~\SuppGameShvzk{} restates
Theorem~\ref{thm:shvzk} as an experiment in which a distinguisher has to
tell real transcripts from simulated ones.

Theorems~\ref{thm:completeness} and~\ref{thm:soundness} are
\emph{machine-checked}, and Theorem~\ref{thm:shvzk} up to one elementary step:
each has a corresponding lemma in the EasyCrypt development
$\mathcal{D}_{\Sigma}$, which compiles with no unproven obligations
and adds one axiom, the primality of the group order, to those of the library theories it clones,
instantiating EasyCrypt's standard $\Sigma$-protocol theory over a cyclic
group of prime order with the extractor and simulator implemented
as above up to a sign convention (Supplementary
Section~\SuppSecProofs); the statement-to-lemma mapping is recorded with the artifact.
The development is not original to this work. It adapts the
Schnorr proof-of-knowledge example distributed with
EasyCrypt~\cite{barthe2011easycrypt}, \texttt{examples/SchnorrPK.ec}: the
scheme, the three lemmas, and their proof scripts are those of that
example, up to the lemma names, one tactic line, and comments that relate
them to the notation of this paper. The zero-knowledge lemma is mechanized
in an averaged form of Supplementary Game~\SuppGameShvzk, from which
Theorem~\ref{thm:shvzk} follows by an elementary step that is not
mechanized (Supplementary Section~\SuppSecProofs).

By Theorems~\ref{thm:soundness} and~\ref{thm:shvzk}, NIPoK is a secure
$\Sigma$-protocol for $\mathcal{R}_{\mathrm{DL}}$. These are the two
properties of the protocol that the classical Fiat--Shamir argument uses,
together with the uniformity of the commitment $V$ and the hardness of
$\mathcal{R}_{\mathrm{DL}}$ (Definition~\ref{def:dl}).

\begin{theorem}[Fiat--Shamir yields EUF-CMA from DL~\cite{pointcheval2000security,bellare2006forking}]\label{thm:fs-euf}
  Let $H$ be modeled as a random oracle. The non-interactive scheme
  obtained by the Fiat--Shamir transform from the $\Sigma$-protocol of this
  subsection, with a uniformly sampled nonce, the challenge
  $e = H(B \,\|\, V \,\|\, \mathsf{ctx})$, and the context as the message,
  is existentially unforgeable under chosen-message attack under the DL
  assumption in $\mathbb{G}$. Concretely,
  for any adversary $\mathcal{A}$ making at most $q_H$ random-oracle
  queries, the one that fixes the challenge of its forgery
  included, and at most $q_S$ signing queries, there is an algorithm
  $\mathcal{B}$, running in about twice the time of
  $\mathcal{A}$, such that
  \begin{equation}\label{eq:fs-bound}
    \mathsf{Adv}^{\text{\normalfont EUF-CMA}}_{\mathcal{A}}
      \;\le\; \frac{q_H + q_S(q_S+q_H)}{\ell} \;+\; \sqrt{\,q_H \cdot \mathsf{Adv}^{\mathrm{DL}}_{\mathcal{B}}\,}.
  \end{equation}
  SHVZK supplies the signing simulation (so the oracle can be answered without
  $x$), while special soundness combined with rewinding of the random oracle
  (the forking lemma) extracts $x$ and hence solves DL.
\end{theorem}

The proof is the classical forking argument. Supplementary
Section~\SuppSecProofs{} records it as a sequence of three games, each hop
discharged by a theorem stated above. Supplementary Game~\SuppGameReal{} is
the forgery experiment. In Supplementary Game~\SuppGameSim{} every signing
query is answered by the simulator of Theorem~\ref{thm:shvzk} with a programmed
oracle, at a statistical loss of $q_S(q_S+q_H)/\ell$. In Supplementary
Game~\SuppGameFork{} the adversary is rewound and, by the forking
lemma~\cite{bellare2006forking}, yields two accepting transcripts with
distinct challenges on one commitment, from which the extractor of Theorem~\ref{thm:soundness} returns
$x$.

One gap between the mechanized statements and the deployed algorithm has to
be named, because Theorem~\ref{thm:shvzk} and the mechanized
lemmas sample $v$ uniformly whereas
Algorithm~\ref{alg:wallet-proof-gen} derives it.

\begin{remark}[Deterministic-nonce instantiation]\label{rem:det-nonce}
  Algorithm~\ref{alg:wallet-proof-gen} replaces
  $v \uniformly \mathbb{Z}_{\ell}$ by
  $v = H_{v}(\kappa_v \,\|\, \mathsf{ctx})$ with
  $\kappa_v = H_{\kappa}(x)$, both domain-separated from the challenge
  hash. Theorems~\ref{thm:completeness} and~\ref{thm:soundness} are
  unaffected, since neither depends on how $v$ is chosen.
  Theorem~\ref{thm:fs-euf} carries over in the random oracle model with a
  further loss. For every adversary $\mathcal{A}$ against the scheme with
  derived nonces there are an adversary $\mathcal{A}'$ against the
  uniform-nonce scheme, with the same bounds $q_H$ and $q_S$ and about the
  running time of $\mathcal{A}$, and a discrete-logarithm algorithm
  $\mathcal{B}'$ such that
  \begin{align*}
    &\mbox{$\displaystyle
    \mathsf{Adv}^{\text{\normalfont EUF-CMA}}_{\mathcal{A}}
      \;\le\; \mathsf{Adv}^{\text{\normalfont EUF-CMA}}_{\mathcal{A}'}
      \;+\; \mathsf{Adv}^{\mathrm{DL}}_{\mathcal{B}'}$} \\
    &\qquad\mbox{$\displaystyle {}+\; \frac{q_H + q_S(q_S+q_H)}{\ell},$}
  \end{align*}
  where $q_H$ counts the queries to $H$, $H_{\kappa}$, and $H_{v}$
  together. The algorithm $\mathcal{B}'$ runs $\mathcal{A}$ once and
  performs in addition at most one scalar multiplication for each query to
  $H_{\kappa}$ and two for each signing query. The argument, whose game
  hops are given in Supplementary Section~\SuppSecProofs, is as follows. As long as $\mathcal{A}$ queries
  neither $H_{\kappa}$ on $x$ nor $H_{v}$ on an input whose first field is
  $\kappa_v$, the nonces are the values of a random function of the
  context, the encoding of \S\ref{subsec:prelim-notation} being injective. The view of $\mathcal{A}$ is then that of the uniform-nonce
  scheme in which a repeated context returns the same proof, and
  $\mathcal{A}'$ produces this view by answering $H_{\kappa}$ and $H_{v}$
  itself with uniform values and storing the answers of its own signing
  oracle. Counting queries does not exclude the first event,
  because $X$ determines $x$. Its probability is bounded by a reduction:
  $\mathcal{B}'$ answers the signing queries without $x$ as in
  Supplementary Game~\SuppGameSim, storing the proof it returns for each context, at
  a loss of $q_S(q_S+q_H)/\ell$, and tests each
  query $x'$ to $H_{\kappa}$ by $[x']B = X$. Until one of the two events occurs,
  $\kappa_v$ is uniform and independent of the view, so the second event
  has probability at most $q_H/\ell$. Theorem~\ref{thm:shvzk} does not
  carry over in its perfect form: a proof with a derived nonce is a
  function of $x$, $\mathsf{ctx}$, and the oracle, which a distinguisher
  holding $x$ recomputes. What carries over is a computational statement.
  The simulator of Supplementary Game~\SuppGameSim, made to return the stored proof
  when a context is repeated, answers without $x$. An adversary that is
  given $X$ but not $x$, with access to the oracles and to proofs on
  contexts of its choice, distinguishes it from
  Algorithm~\ref{alg:wallet-proof-gen} with advantage at most
  $\mathsf{Adv}^{\mathrm{DL}}_{\mathcal{B}'} + (q_H + q_S(q_S+q_H))/\ell$.
  Without the stored proofs, two queries on one context would separate the
  two. Determinism is
  what the model of Tier~2 assumes of the proof (\S\ref{subsec:tier2}); uniformity is what
  Tier~3 assumes, and the substitution above is what connects them. This
  bridging step is classical and, like the forking argument of
  Remark~\ref{rem:fs-status}, is stated here rather than mechanized: the
  EasyCrypt development $\mathcal{D}_{\Sigma}$ checks the uniform-nonce
  scheme.
\end{remark}

\begin{remark}[Status of Theorem~\ref{thm:fs-euf}]\label{rem:fs-status}
  We are explicit about what is and is not machine-checked. Special
  soundness and SHVZK, the two properties of the protocol that the proof of
  Theorem~\ref{thm:fs-euf} uses, are machine-checked in
  $\mathcal{D}_{\Sigma}$
  (Theorems~\ref{thm:soundness} and~\ref{thm:shvzk}). The forking argument itself
  is a classical result which we cite and sketch (the sequence $G^{\mathrm{euf}}_{\mathrm{real}} \to G^{\mathrm{euf}}_{\mathrm{sim}} \to G^{\mathrm{euf}}_{\mathrm{fork}}$, Supplementary Games~\SuppGameReal--\SuppGameFork) rather than re-prove in full, and we have not mechanized it.
  The square-root term of~\eqref{eq:fs-bound} makes the reduction
  non-tight (Supplementary Section~\SuppSecProofs), and numerically the loss is large. Suppose that discrete logarithms
  in $\mathbb{G}$ admit only generic algorithms, whose advantage after $t$
  group operations is of order $t^{2}/\ell$ at most. For $\mathcal{B}$
  performing $2^{80}$ group operations and $q_H = 2^{60}$,
  \eqref{eq:fs-bound} then bounds the forgery probability by about
  $2^{-16}$ only, and for $2^{100}$ operations and $q_H = 2^{80}$ it is
  vacuous. As for Schnorr and EdDSA signatures in general, the cost of
  about $2^{126}$ operations quoted in \S\ref{subsec:prelim-dl} is that of
  the best known attack; that no forgery is cheaper than a discrete
  logarithm is not a consequence of~\eqref{eq:fs-bound}.
  Theorem~\ref{thm:fs-euf}, Remark~\ref{rem:det-nonce} and
  Theorem~\ref{thm:cv-bound} are stated for one enrolled key. For $n$
  independently generated keys, a reduction that embeds its challenge at
  a key chosen uniformly at random, and answers for the other keys itself,
  multiplies each bound by at most $n$, with the queries counted over all
  keys, $q_S$ added to $q_H$, and the running time increased by that
  simulation. A key registered under two identifiers, which the prototype
  admits (\S\ref{subsec:nipok-protocol}), is outside this count: its
  accounts are separated by $\mathrm{id}_P$ alone, which no model includes.
\end{remark}

\subsection{Tier 2: Composition and Concrete Bound}\label{subsec:tier2}

The proof system being sound in isolation does not make the authentication step
sound in context. Tier~2 therefore analyzes the composed step in the
computational model with CryptoVerif~\cite{blanchet2008cryptoverif}. Our CryptoVerif model
$\mathcal{G}_{\mathrm{auth}}$ abstracts NIPoK as an EUF-CMA-secure (UF-CMA in
CryptoVerif's terms) deterministic
signature over the injective encoding of the reduced context
$\mathsf{ctx}^{-}=(X,N,\mathit{cb},\mathrm{id}_V)$, i.e.\ the abstraction whose
premise Tier~3 supports through Theorem~\ref{thm:fs-euf}. The model
uses no structure of the proof beyond this property. The same bound
therefore applies to the Ed25519 baseline of \S\ref{sec:impl_eval},
whose EUF-CMA security is a published result~\cite{brendel2021provable},
and the symbolic proof term of Tier~1 is equally generic. The deployed
challenge of \S\ref{subsec:nipok-protocol} folds in one field more,
$\mathrm{id}_P$, on which no model was run
(\S\ref{subsec:framework}). The
deterministic-signature abstraction matches the deployed prover
and is not only a modeling convenience: the wallet derives its nonce from the witness and the full
context (\S\ref{sec:proposed-framework}), so one context admits exactly
one honestly generated proof, and nonce reuse, the algebraic failure mode of randomized
Schnorr, is excluded in a fault-free execution, up to a collision
of $H_{v}$. The derived nonce is a hash of the context under a key that is
itself a hash of the witness. In the ROM, an adversary that is given $X$
but not $x$ separates the resulting proofs, on distinct contexts, from those
of a uniform nonce only by computing $x$ or by guessing that key, so
Theorem~\ref{thm:fs-euf}, stated for uniform $v$, applies with the
loss given in Remark~\ref{rem:det-nonce}. The
security argument rests on two modeling decisions, which
Game~\ref{game:inj-auth} makes explicit. The PSU signs the binding value
it observes, whereas the bank verifies against $\mathsf{certS}$, the hash
of its own genuine gateway certificate, and against the enrolled key $X$,
never against a value supplied by the peer.
Under a relay, the value the PSU signs is the attacker's certificate hash and
therefore differs from $\mathsf{certS}$; to make the bank accept, the adversary
must produce a signature on a context it never obtained, i.e.\ forge. We make
the experiment explicit.

\begin{game}[Injective-agreement experiment $\mathsf{Exp}^{\mathrm{inj\text{-}auth}}$]\label{game:inj-auth}
  The challenger enrolls one key pair $(x,X)$ and exposes two oracles to an
  adversary $\mathcal{A}$, which controls all scheduling and message
  delivery. The \emph{prover}
  oracle, callable at most $q_P$ times, receives a pair $(N',\mathit{cb}')$ of
  the adversary's choice and returns the proof on
  $\mathsf{ctx}^{-}$ with $(N,\mathit{cb})=(N',\mathit{cb}')$; that is, the PSU signs the
  binding value it \emph{observes}. The \emph{verifier} oracle, callable at
  most $q_V$ times, draws \mbox{$N \uniformly \mathcal{N}$}, releases $N$, and
  accepts only a valid proof over the genuine binding $\mathsf{certS}$ and
  the key $X$. $\mathcal{A}$ \emph{wins} if some verifier session
  accepts a context $(X,N,\mathit{cb})$ that no prover session signed, or if
  two verifier sessions accept the output of the same prover session; its
  advantage is
  $\mathsf{Adv}^{\mathrm{inj\text{-}auth}}(\mathcal{A}) =
   \Pr\bigl[\mathsf{Exp}^{\mathrm{inj\text{-}auth}}(\mathcal{A})=1\bigr]$.
\end{game}

\noindent CryptoVerif mechanizes $\mathsf{Exp}^{\mathrm{inj\text{-}auth}}$ (Game~\ref{game:inj-auth}) as
$\mathcal{G}_{\mathrm{auth}}$ (its parameters \texttt{N}, \texttt{N2}
instantiate $q_P$, $q_V$) and discharges it automatically once the EUF-CMA
assumption is applied to the proof-signing key; the two-line proof script is
included with the artifact.

\begin{theorem}[Injective agreement with explicit bound]\label{thm:cv-bound}
  In $\mathsf{Exp}^{\mathrm{inj\text{-}auth}}$ (Game~\ref{game:inj-auth}),
  with nonces drawn uniformly from a space $\mathcal{N}$, every accepting
  verifier session corresponds injectively to a distinct prover session on the
  same context $(X,N,\mathit{cb})$, except with the probability
  bounded as follows: every adversary $\mathcal{A}$ running in
  time $t$ wins with advantage
  \begin{equation}\label{eq:cv-bound}
    \mathsf{Adv}^{\mathrm{inj\text{-}auth}}(\mathcal{A})
      \;\le\; \mathsf{P_{sign}}(t,q_P) \;+\; \frac{q_V^{\,2}}{2\,|\mathcal{N}|},
  \end{equation}
  where $\mathsf{P_{sign}}(t,q_P)$ is the EUF-CMA advantage against the PSU key
  for an adversary making at most $q_P$ signing queries and running in
  time $t$ plus the time needed to simulate the $q_P$ prover and
  $q_V$ verifier sessions (the term \texttt{time\_1} of the CryptoVerif
  output archived with the artifact).
\end{theorem}

The two terms are exactly the two ways the property can fail: forging a proof, or
a birthday collision among the $q_V$ server nonces. The second term is
statistical and, for the $32$-byte nonces of \S\ref{subsec:nipok-protocol}
($|\mathcal{N}|=2^{256}$), negligible for any realistic $q_V$. Composing
\eqref{eq:cv-bound} with \eqref{eq:fs-bound} (that is, instantiating
$\mathsf{P_{sign}}$ by the Fiat--Shamir bound with $q_S=q_P$, with $q_H$
counting the random-oracle queries of $\mathcal{A}$ and the $q_V$ challenge
computations of the simulated verifier sessions, and adding the loss of
Remark~\ref{rem:det-nonce}) reduces the security of the
authentication step, in the modeled context, to the discrete-logarithm problem in $\mathbb{G}$, which is
the closure of the chain. The reduction is not tight;
Remark~\ref{rem:fs-status} evaluates what it guarantees numerically.

\subsection{Tier 1: End-to-End Symbolic Verification}\label{subsec:tier1}

Tier~1 verifies the flow that Tiers~2 and~3 do not attempt: the composition of
NIPoK with PAR/PKCE, JARM, certificate-bound tokens, and RAR consent
enforcement, over unboundedly many concurrent sessions. The model
$\mathcal{M}_{\mathrm{E2E}}$ encodes Phases 2 to 5 of
\S\ref{subsec:e2e-full-flow}, with the key enrolled in Phase 1 preinstalled. The fidelity of the model depends
on the following points. First, the PSU is instantiated in \emph{two} concurrent roles,
$\mathsf{PSU}(\mathsf{certS})$ (connected directly to the bank) and
$\mathsf{PSU}(\mathsf{certM})$ (whose TLS session terminates at the attacker),
so that a genuine relay scenario is represented rather than assumed away; the
attacker knows both certificate hashes but holds no gateway private key and
therefore can never induce $\mathsf{PSU}(\mathsf{certM})$ to produce a proof bound to $\mathsf{certS}$. Second, each mTLS
leg (the PAR push, the token request and response, and the two resource
requests) is modeled on its own private channel; collapsing them onto one
channel causes ProVerif to unify messages of different legs and the saturation
procedure fails to terminate. Table~\ref{tab:proverif}(b) gives, for each query, its
security interpretation, its assumptions, and the model or theorem that
establishes it. All seven queries on $\mathcal{M}_{\mathrm{E2E}}$ are
proved; ProVerif~2.05 needs $0.014$\,s for this model
(median of three runs, on the machine described in the artifact).

\begin{table*}[tbp]
  \centering
  \caption[Formal models and queries]{Formal models and queries: (a)~components of NIPoK-SE in each model
    (--:~not modeled); (b)~the queries. Every query holds; as intended, the
    counterfactual variant of S2 recovers $x$ once the off-heap key is
    disclosed. Outcomes from running the archived
    models~\cite{nipok-artifact}.}
  \label{tab:proverif}
  \begin{floatpart}
  \scriptsize
  \setlength{\tabcolsep}{2.2pt}
  \noindent\textbf{(a) Components represented in each model}\par\smallskip
  \begin{tabularx}{\linewidth}{@{}>{\raggedright\arraybackslash}p{1.95cm}>{\raggedright\arraybackslash\hsize=0.74\hsize}X>{\raggedright\arraybackslash\hsize=0.96\hsize}X>{\raggedright\arraybackslash\hsize=0.9\hsize}X>{\raggedright\arraybackslash\hsize=1.5\hsize}X>{\raggedright\arraybackslash\hsize=0.9\hsize}X@{}}
    \toprule
    \textbf{Component} & $\mathcal{D}_{\Sigma}$ \textbf{(EasyCrypt)} & $\mathcal{G}_{\mathrm{auth}}$ \textbf{(CryptoVerif)} & $\mathcal{M}_{\mathrm{NIPoK}}$ \textbf{(ProVerif)} & $\mathcal{M}_{\mathrm{E2E}}$ \textbf{(ProVerif)} & $\mathcal{M}_{\mathrm{cust}}$ \textbf{(ProVerif)} \\
    \midrule
    Wallet (custody of $x$) & -- & Key never output & $x$ secret, never sent & As $\mathcal{M}_{\mathrm{NIPoK}}$ & Sealed blob on a readable heap; off-heap key secret, or disclosed (counterfactual) \\
    \addlinespace[1pt]
    Server nonce and store & -- (uniform prover nonce only) & Fresh nonce per verifier session & Fresh nonce per bank session & Fresh nonce per AS session, one proof accepted; shared store not modeled & -- \\
    \addlinespace[1pt]
    TLS channel binding & -- & Prover signs an adversary-chosen $\mathit{cb}$; verifier uses $\mathsf{certS}$ & PSU binds $\mathsf{certS}$ or the attacker's $\mathsf{certM}$ & As $\mathcal{M}_{\mathrm{NIPoK}}$ & -- \\
    \addlinespace[1pt]
    Identity binding & Statement $X$ & $X$ and $\mathrm{id}_V$; $\mathrm{id}_P$ omitted & $X$ and $\mathrm{id}_V$; $\mathrm{id}_P$ omitted & Enrolled $X$ and $\mathrm{id}_V$; $\mathrm{id}_P$ omitted; TPP identity in the signed response & -- \\
    \addlinespace[1pt]
    Authorization server & Algebraic verification & Nonce and verification & Nonce and verification & Nonce, verification, code in a signed response, PKCE check, certificate-bound token; no enrollment, lockout, or revocation & -- \\
    \addlinespace[1pt]
    Resource server & -- & -- & -- & Token signature, certificate binding, and consent (RAR) checks at resource and account level & -- \\
    \addlinespace[1pt]
    Token handling & -- & -- & -- & Access token signed over identifier, certificate thumbprint, and consented resource, on a private channel; no expiry or refresh & -- \\
    \addlinespace[1pt]
    Channels & -- & Adversary-scheduled & Public & Public front channel; one private channel per mTLS leg & Heap readable by the attacker \\
    \bottomrule
  \end{tabularx}
  \par\smallskip
  \noindent\textbf{(b) Queries}\par\smallskip
  \begin{tabularx}{\linewidth}{@{}>{\raggedright\arraybackslash}p{0.45cm}>{\raggedright\arraybackslash}p{3.85cm}>{\raggedright\arraybackslash}X>{\raggedright\arraybackslash}X>{\raggedright\arraybackslash}p{2.65cm}@{}}
    \toprule
    \textbf{Id} & \textbf{Query (abbreviated)} & \textbf{Security interpretation} & \textbf{Assumptions} & \textbf{Model; theorem; goal} \\
    \midrule
    S1 & \texttt{not attacker($x_{\mathrm{PSU}}$)} & The witness never reaches the attacker in the end-to-end flow (the symbolic complement of $\mathsf{G}_3$, not a proof of it) & Ideal proof, revealing nothing about $x$ & $\mathcal{M}_{\mathrm{E2E}}$, likewise $\mathcal{M}_{\mathrm{NIPoK}}$; $\mathsf{G}_0$ \\
    \addlinespace[1pt]
    A1 & \texttt{inj-event(BankAccepts(\allowbreak pk($x$),$n$,$\mathit{cb}$))} $\Rightarrow$ \texttt{inj-event(PsuProves(\allowbreak pk($x$),$n$,$\mathit{cb}$))} & Each acceptance matches a distinct proof by the PSU for the same nonce and endpoint: no replay, no relay & Ideal proof; one acceptance per nonce (linearizable store), in the session that issued it; $\mathit{cb}$ names the server endpoint injectively; TLS~1.3 secure and the gateway key uncompromised & $\mathcal{M}_{\mathrm{E2E}}$, likewise $\mathcal{M}_{\mathrm{NIPoK}}$; computationally Theorem~\ref{thm:cv-bound} ($\mathcal{G}_{\mathrm{auth}}$); $\mathsf{G}_4$ \\
    \addlinespace[1pt]
    A2 & \texttt{inj-event(TokenIssued(\allowbreak $t$,$\mathit{code}$))} $\Rightarrow$ \texttt{inj-event(CodeIssued(\allowbreak $\mathit{code}$,$\mathit{ch}$))} & Each token stems from exactly one issued code. The query holds by the structure of the AS process, where both events occur in one session with a fresh code; it does not exercise the PKCE check that the model contains & Private PAR and token channels & $\mathcal{M}_{\mathrm{E2E}}$; $\mathsf{G}_5$ \\
    \addlinespace[1pt]
    A3 & \texttt{TppGotCode(\allowbreak $\mathit{code}$)} $\Rightarrow$ \texttt{CodeIssued(\allowbreak $\mathit{code}$,$\mathit{ch}$)} & A code accepted by the TPP was issued by the AS for this TPP (JARM authenticity; with one AS and one TPP identity, mix-up is not exercised) & Ideal Ed25519 signature; JWE layer not modeled & $\mathcal{M}_{\mathrm{E2E}}$; $\mathsf{G}_6$ \\
    \addlinespace[1pt]
    A4 & \texttt{RsGrants(\allowbreak $t$,$c$)} $\Rightarrow$ \texttt{TokenIssued(\allowbreak $t$,$\mathit{code}$)} & The RS serves only tokens issued by the AS (token integrity, as origin). The query does not express the certificate-binding check that the model contains, and tokens travel on private channels only, so no stolen token occurs in the model & Private token and resource channels; the token signature is checked in the model but exercised by no query & $\mathcal{M}_{\mathrm{E2E}}$; $\mathsf{G}_7$ \\
    \addlinespace[1pt]
    A5 & \texttt{RsGrantsResource(\allowbreak $r$)} $\Rightarrow$ \texttt{ConsentCovers(\allowbreak $r$)} & Data are released only for a consented resource (BOLA at customer level) & As A4; the consent check of the RS; the TPP may request any resource & $\mathcal{M}_{\mathrm{E2E}}$; $\mathsf{G}_8$; Remark~\ref{rem:teeth} \\
    \addlinespace[1pt]
    A6 & \texttt{RsGrantsAccountResource(\allowbreak $o$)} $\Rightarrow$ \texttt{ConsentCovers(\allowbreak $o$)} & Account data are released only if the account owner is consented (BOLA at account level) & As A5; the account owner is resolved by the account service & $\mathcal{M}_{\mathrm{E2E}}$; $\mathsf{G}_8$; Remark~\ref{rem:teeth} \\
    \addlinespace[1pt]
    S2 & \texttt{not attacker($x$)} with the sealed blob on the heap; \texttt{attacker($x$)} once the off-heap key is also disclosed & A heap snapshot yields only ciphertext, whereas a full-process dump recovers the witness & Ideal authenticated encryption; off-heap key not readable (first case only) & $\mathcal{M}_{\mathrm{cust}}$ (model pair); Table~\ref{tab:claims-scope} \\
    \bottomrule
  \end{tabularx}
  \end{floatpart}
  \vspace{-1.5em}
\end{table*}

Query~A1 is the formal counterpart of the channel-binding design: because the
challenge absorbs $N$, $\mathit{cb}$, the prover's key, and the verifier identity, a proof produced in one
session cannot be replayed into another, nor relayed through another endpoint, in a model where each nonce belongs
to the session that issued it (\S\ref{subsec:framework}).
The companion model $\mathcal{M}_{\mathrm{NIPoK}}$ isolates this property for
NIPoK alone and likewise proves secrecy of $x$ together with injective
agreement on $\mathit{cb}$. A note in the file describes the
counterfactual, which is not archived as a runnable model: with
$\mathit{cb}$ omitted from the context on both sides, a proof made in a
session that terminates at the attacker is accepted by the bank. The
injectivity of A1 rests on one operational assumption the symbolic model
grants for free: the nonce store is linearizable, so the
compare-and-delete of Algorithm~\ref{alg:server-verify-proof} admits one
winner per nonce. The deployment satisfies this with a single instance;
replicating the authorization server would require a store that preserves
it, at a cost \S\ref{sec:impl_eval} does not measure. A1 and A2 are injective correspondences; A3 and A4 are plain
implications by design. A JARM response presented twice is stopped
at the AS, where the code is single-use (A2), and an access token may be
used several times within its lifetime. The sender-constraining of
tokens, like the PKCE check, is present in the model but exercised by no
query. A2 and~A4 follow from the structure of the AS and RS processes and
from the private channels on which tokens travel; they depend neither on
these two checks nor on the token signature. The corresponding
protections are those of the specifications~\cite{rfc7636,rfc8705}.

\begin{remark}[Non-vacuity of the consent queries]\label{rem:teeth}
  Queries~A5 and~A6 are not vacuous. In $\mathcal{M}_{\mathrm{E2E}}$ the TPP is
  deliberately allowed to request an \emph{arbitrary} resource and an arbitrary
  account, modeling a malicious or compromised TPP. Deleting the single
  enforcement line at the resource server (the equality check that the
  requested resource match the consent-bound one, and its account-level
  analogue) makes A5, respectively A6, \emph{false}, and ProVerif
  returns the corresponding BOLA attack trace.
\end{remark}

\subsection{System-Level Threat Assessment: STRIDE and the OWASP API Security Top 10}\label{subsec:stride}

Formal verification establishes only those properties that we thought to
state in advance; we therefore complement it with a structured threat
assessment, which checks the design against threat categories that
the queries do not state. It is an argument, not a proof
(Table~\ref{tab:claims-scope}), and is given in Supplementary
Section~\SuppSecOwasp. Supplementary Table~\SuppTabStride{} applies
STRIDE~\cite{kohnfelder1999stride,microsoft-stride} to the trust boundaries
of Figure~\ref{fig:architecture}, and Supplementary
Table~\SuppTabOwasp{} maps the design to the OWASP API Security
Top 10 (2023)~\cite{owasp2023api}, whose two leading risks frame this
paper's motivation (\S\ref{sec:intro}).

Four statements of the STRIDE assessment limit claims made
elsewhere. The results on spoofing assume an authentic enrollment and an
uncompromised client endpoint (\S\ref{subsec:threat-model}).
Non-repudiation is argued from unforgeability only, and our implementation
logs the outcome of an authentication, not the proof. Lockout per user is
not a control against denial of service, since a third party can keep a
customer locked out by submitting invalid proofs; a deployment should
throttle by source. The certificate binding of tokens is that of RFC~8705,
whose check the model contains but no query exercises.

\section{System Implementation and Evaluation}\label{sec:impl_eval}

\subsection{System Implementation}\label{subsec:system-impl}

To evaluate NIPoK-SE on a cloud-native deployment stack (Kubernetes
with an Istio service mesh) rather than as an isolated primitive, we
realize the ecosystem of \S\ref{subsec:system-arch} as three isolated
Kubernetes~v1.32.0 clusters (minikube~v1.38.1), one per trust domain,
consolidated on a single Windows Subsystem for Linux~2 (WSL2) host running Ubuntu~24.04 (Supplementary Figure~\SuppFigTopology). The
clusters sit on separate Docker bridge networks (addresses in
Supplementary Section~\SuppSecTopology). Each cluster
runs under its own memory cap; CPU is shared, and only selected containers
carry CPU limits (\S\ref{subsec:environment-setup}). Cross-domain traffic
crosses the host bridges with no emulated wide-area delay in the
capacity measurements, so those latencies are lower bounds for a
deployment distributed across sites; the injected-RTT sweep of
\S\ref{subsec:performance-evaluation} quantifies the sensitivity.

Each domain carries its custody obligations into deployment. The
\textit{customer-agent} embeds the sealed wallet of
\S\ref{subsec:nipok-protocol}, with the witness ciphertext on-heap and the
key-encryption key off-heap.
It is a headless service that stands in for both the customer's
device and the browser: it drives each journey over TLS, proves without
user interaction, and uses the sealed custody mode in every end-to-end
NIPoK run. Its witness is generated outside the wallet by the enrollment
script and provisioned as a Kubernetes Secret, a testbed shortcut; a
deployment would generate it inside the wallet.
The testbed shows no consent screen either: the authorization
server approves every resource that the PSU owns, so the tests exercise
how a consent is enforced at the resource server, not how the customer
grants it.

The bank cluster terminates TLS~1.3 at an Istio ingress gateway, which sanitizes forwarded
XFCC headers at the mesh edge; its leaf certificate anchors the
channel-binding value
$\mathit{cb}=\mathrm{SHA}\mbox{-}256(\mathrm{DER}(\text{leaf certificate}))$
consumed by Algorithm~\ref{alg:server-verify-proof}. The prover derives
$\mathit{cb}$ from the TLS handshake, and the verifier is provisioned with
it at deployment. Supplementary Section~\SuppSecTopology{} gives the configuration
of the services behind the gateway. A shared
cryptographic module (\textit{psu-auth-spi}) is consumed by both protocol
endpoints, the prover embedded in the customer-agent and the verifier
hosted by the authorization server, so the cryptographic code measured in
\S\ref{subsec:experimental-evaluation} is exactly the code deployed here.

\begin{textpart}
The table $T_P=\mathsf{Comb}(P)$ of the fixed-base comb of
\S\ref{subsec:nipok-protocol} takes \CombTableSize{} in the five-limb field
representation of our Java Virtual Machine (JVM) implementation and is
built once per point. A multiplication then needs \CombDoublings{}
doublings, against ${\sim}256$ for a variable-base chain (construction in
Supplementary Section~\SuppSecComb). Point multiplication dominates
proof generation: on our platform this single fixed-base multiplication
accounts for the bulk of the \FairNipokProve~\textmu s proof
(\S\ref{subsec:performance-evaluation}), and a faster proof narrows the
residency window of the transiently unsealed witness. Constant-time
execution would prevent timing side channels on the
secret nonce $v$, whose full disclosure reveals $x$ and whose partial
per-proof leakage, accumulated across proofs, suffices for lattice
(hidden-number-problem) recovery of
$x$~\cite{boneh1996hnp,howgrave2001lattice}. Constant-time behavior is,
however, an implementation property that we rely on rather than
establish: the comb tables come from the curve25519-elisabeth
library~\cite{grigg-elisabeth}, whose constant-time table selection the
JVM is not guaranteed to preserve, and we have not evaluated timing
leakage.
\end{textpart}

\subsection{Experimental Evaluation}\label{subsec:experimental-evaluation}

\begin{textpart}
\textit{Scope and limitations.} The evaluation characterizes one testbed,
not a production deployment. (i)~\textit{Single workstation:} the three
Kubernetes clusters share one laptop (\S\ref{subsec:environment-setup}),
so capacities are those of one host, the common knee of the six
public-key mechanisms is its ceiling (\S\ref{subsec:performance-evaluation}),
and horizontal scaling is not measured. (ii)~\textit{Shared scheduling:}
clusters, load generator and host operating system compete for the same
cores without CPU pinning. (iii)~\textit{Warm caches:} every simulated
PSU resolves to one customer record and each load test follows a
warm-up; \S\ref{subsec:c7-ablation} measures a cache miss and the first
login after a restart. (iv)~\textit{Limited transaction scope:} a
journey is one read-only account-information flow with a single data
request, no payment is initiated, and consent is granted automatically
(\S\ref{subsec:system-impl}). Wide-area delay is only emulated
(Figure~\ref{fig:lt-rtt}), and the single authorization-server replica
keeps its nonce store, lockout counters and authorization records in
memory, so replication is untested. The results compare mechanisms and
measure the cost of each security layer on this testbed; they do not establish
production-scale behavior.
\end{textpart}

\subsubsection{Environment Setup}\label{subsec:environment-setup}

All measurements were taken on a single workstation (Intel Core
i9-14900HX; 24 vCPUs and 25\,GiB of random-access memory exposed to WSL2) hosting the
three-cluster deployment of \S\ref{subsec:system-impl}; Supplementary
Section~\SuppSecTopology{} gives the full inventory of hardware, software
versions and container limits. The three
clusters share the host's 24 vCPUs under the kernel scheduler; no cgroup
CPU pinning is applied, so the reported capacities are those of this
scheduling environment rather than of hard partitions. Limits
are set per container instead. The authorization-server container has
4~CPUs and 3\,GiB of memory as both request and limit, with the Java
heap fixed at 1{,}280\,MiB. In the
constant-concurrency runs of the six public-key mechanisms
(\S\ref{subsec:performance-evaluation}), the authorization server used
0.70--1.02 of its 4~CPUs, the bank, customer and TPP namespaces about
10.5, 1.6 and 0.7~cores, and the virtual machine 14.7--15.2 of its
24~vCPUs. The capacity knee of these mechanisms is therefore a ceiling of the
shared testbed rather than of the authorization server. We did not
identify the limiting resource: the virtual machine is not saturated, and
most of the added latency at the ceiling arises outside the bank mesh
(Supplementary Section~\SuppSecLoadDetail). One limitation
follows from the platform:
WSL2 exposes no hardware performance counters, so we report no
cycle-level statistics; because proof verification is single-threaded
and CPU-bound, per-operation CPU cost is instead derived from latency
and is labeled as a derived metric wherever it appears.

Two harnesses drive the evaluation, and their runs are never
mixed. The cryptographic microbenchmarks run under JMH
on Temurin~24+36 (HotSpot C2), the Java runtime of the deployed
services, because relative costs across libraries depend on the
just-in-time compiler. Each benchmark runs 10~forks of $8+10$ one-second
warm-up and measurement iterations on 8~pinned vCPUs with the clusters
stopped, and we report means with 95\% confidence intervals over forks.
The system-level measurements drive the complete authorization journey
through the customer-agent with k6~v0.55.2, in six blocks
described below. For the wide-area sweep alone, the Linux network emulator netem adds the
full RTT in one direction to packets leaving the service ports of each
node (bank 30443, TPP 30081, customer-agent 30090), so every round trip
to a service incurs one RTT. The delay is verified per level and removed
for all other runs.
Every k6 profile
is stationary: the harness ramps to a target arrival rate and holds it
for the duration of the step. The capacities and tail latencies
reported below therefore characterize steady-state operation, and say
nothing about the transient response to bursty or spiked arrivals,
which a production Open Banking deployment does experience.
\S\ref{subsec:c7-ablation} measures one such transient, a
burst from 8 to 64~journeys/s.
NIPoK is compared against six PSU-authentication baselines, each
chosen to answer a distinct question (configuration in Supplementary
Section~\SuppSecTopology). \textbf{Password} login against a peppered
Argon2id digest~\cite{rfc9106} is the incumbent; it is measured without
the second factor that SCA adds. \textbf{mTLS-PSU}~\cite{rfc8705} and
\textbf{Private-Key-JWT}~\cite{rfc7523}, both with Ed25519 keys, are the
standards-track public-key mechanisms that an Open Banking deployment
would otherwise adopt. \textbf{Pure-EdDSA} is a detached Ed25519
signature~\cite{rfc8032} over the server-issued challenge, which the
models of \S\ref{sec:security} do not distinguish from NIPoK.
\textbf{Schnorr-IZK}, the interactive zero-knowledge (IZK) identification
protocol~\cite{schnorr1991efficient}, differs from NIPoK only in
interactivity. \textbf{ML-DSA-65}, a module-lattice signature per Federal
Information Processing Standard (FIPS)~204~\cite{fips204} in the built-in
implementation of the Java Development Kit (JDK)~24, bounds the cost of a
post-quantum migration. All six run behind the same provider interface
and through the identical authorization journey.

The password baseline carries the headline ratios. Passwords are
peppered and processed by Argon2id (Bouncy Castle~1.79) with $m = 64$\,MiB,
$t = 3$, $p = 1$ and a per-user random salt (configuration in full in
Supplementary Section~\SuppSecTopology). Its memory and time costs are those of the second
configuration recommended by RFC~9106~\cite{rfc9106}, which specifies
$p = 4$.

Two properties of this choice bear on the ratios below. They are invariant in $p$, which fixes the number of
lanes rather than the quantity of work: work is governed by
$m \cdot t$, so a $p = 4$ deployment performs the same computation
and merely spreads it across four threads. And the configuration sits
at the recommended rather than the minimum end of guidance, some
$5\times$ heavier in $m \cdot t$ than the OWASP floor of 19\,MiB at
$t = 2$, which we measure as well. The measured
\FairPasswordVerifyMs-ms cost is therefore that of recommended
parameters in this implementation, not of unusually heavy ones; a native
library lowers it (below). The second
configuration, labeled Password (OWASP parameters), runs on the same
authorization-server pod with the stored digest re-created at
$m = 19$\,MiB, $t = 2$, immediately after Password in each block. In a
JMH parameter sweep, verification with Bouncy Castle takes 14.3\,ms at
this floor and 89.4\,ms at the testbed parameters. The 99.4\,ms of
Table~\ref{tab:lt-efficiency} for the testbed parameters comes from the
main step of the same campaign; the sweep is 10\% lower on that
operation. The native libsodium library is $1.6$--$1.8\times$
faster than Bouncy Castle at both settings, and a $p = 4$ variant of
the testbed setting is not faster with Bouncy Castle.

\begin{textpart}
The load tests ran in six replicate blocks on the same workstation and
clusters within 34~hours, each measuring every mechanism once with the
procedure of \S\ref{subsec:performance-evaluation}. The order within a block follows
a Williams design~\cite{williams1949experimental} (Supplementary
Section~\SuppSecBlocks). mTLS-PSU always
runs last and Password (OWASP parameters) always follows Password, so
their contrasts with the other mechanisms include any effect
of that position. Repeated runs within a block are combined into one value, so
the block is the unit of replication. A block was accepted, as a whole,
only if no testbed fault occurred during a measured run and if, for every
mechanism, three machine conditions stayed within limits: the Windows
load outside the WSL2 virtual machine, the processor clock frequency, and
the server-side time per request of two reference services in the bank
mesh (limits in Supplementary Section~\SuppSecBlocks). These conditions
involve only the host and services that every mechanism calls in the same
way, never a compared metric. Two of the three limits were set from
blocks~1 and 3--5, the four accepted blocks that ran first, which
therefore pass them by construction. Eleven runs gave the six accepted blocks (Supplementary
Section~\SuppSecBlocks): two replaced runs ended in a testbed fault and
three did not meet the machine conditions, and none was replaced because
of a compared metric. The same section reports a first start of the
campaign, in which the memory limit of the customer agent proved
too small, and which was abandoned. All analyses use the
six accepted blocks; the five replaced runs enter no table or figure, and
their data are not archived.
\end{textpart}

\begin{textpart}
\textit{Statistical analysis.} The unit of replication is the block for
the load tests and the fork for JMH; requests within a run are not
treated as independent observations. Table~\ref{tab:lt-efficiency}
gives means and standard deviations (SD) over the six blocks, and the
load-test figures give medians with min--max bars over blocks, or over
the three repetitions of the wide-area sweep. Each baseline is compared
with NIPoK through the ratio of geometric means with its 95\%
confidence interval (CI) from Welch's $t$ on log values, and through
two-sided $p$-values from the same test ($p_t$) and from the exact
Wilcoxon rank-sum (Mann--Whitney) test ($p_U$), both adjusted with
Holm's method~\cite{holm1979simple} across the seven baseline
configurations of each metric. Two mechanisms
are called equivalent on a metric only when two one-sided tests
(TOST)~\cite{lakens2017equivalence} confine the ratio to $\pm5\%$
(throughput, JMH) or $\pm10\%$ (CPU per journey). These margins are our choice. Supplementary
Section~\SuppSecLoadDetail{} gives their form on the log scale, the smallest
attainable $p_U$ and the treatment of the pairing by block. Where a JMH result is given as a range over sessions, the text names
the sessions.
\end{textpart}

\subsubsection{Performance Evaluation}\label{subsec:performance-evaluation}

The microbenchmarks and the load test of
\S\ref{subsec:environment-setup} support one conclusion for this testbed:
the proof-of-knowledge formulation adds no measurable verification overhead
relative to a plain Ed25519 signature, and it does not lower the end-to-end
capacity knee.

\begin{table*}
\centering
\caption[End-to-end efficiency]{End-to-end efficiency (constant-concurrency run, 16 virtual
users; mean $\pm$ SD over the six blocks, so the 95\% confidence
interval of each mean is $\pm1.05$~SD). Columns: j/s, journeys per second; j/CPU\,s, journeys per
CPU-second; CPU/j, CPU time per journey. CPU per journey is read from the cgroup CPU counter of the
authorization-server container,
not derived from the j/s and Cores columns, which are window averages:
$(\text{j/s})\times(\text{CPU/j})$ departs from Cores by 0.1--1.6\% in
every block. Each mechanism sits at a
different fraction of its own knee (62--98\%), and Table~\ref{tab:lt-stats}
gives confidence intervals and tests. Verify/Prove are JMH
per-operation costs (Prove from a resident witness, without
unsealing); Share $=$ Verify\,/\,CPU per journey;
$^{*}$~mTLS-PSU verifies at the ingress; $^{\ddagger}$~from the JMH Argon2id
parameter sweep of \S\ref{subsec:environment-setup}.}
\label{tab:lt-efficiency}
\footnotesize
\setlength{\tabcolsep}{5pt}
\begin{floatpart}
\centering
\begin{tabular}{@{}lrrrrrrr@{}}
\toprule
Mechanism & j/s & Cores & j/CPU\,s$^{\dagger}$ & CPU/j (\textmu s) & Verify (\textmu s) & Share (\%) & Prove (\textmu s) \\
\midrule
Password & 11.9 $\pm$ 0.5 & 3.97 $\pm$ 0.00 & 3.0 $\pm$ 0.1 & 336{,}835 $\pm$ 12{,}513 & 99{,}397 & 29.51 & - \\
Password (OWASP parameters) & 66.9 $\pm$ 1.1 & 3.60 $\pm$ 0.08 & 18.5 $\pm$ 0.6 & 53{,}956 $\pm$ 1{,}650 & 14{,}255$^{\ddagger}$ & 26.42 & - \\
mTLS-PSU & 84.8 $\pm$ 1.8 & 0.70 $\pm$ 0.01 & 119.8 $\pm$ 1.9$^{*}$ & 8{,}348 $\pm$ 135 & 90.1 & 1.080 & 72.5 \\
Private-Key-JWT & 83.0 $\pm$ 0.8 & 0.95 $\pm$ 0.02 & 87.2 $\pm$ 2.7 & 11{,}484 $\pm$ 359 & 89.8 & 0.782 & 73.6 \\
Pure-EdDSA & 83.3 $\pm$ 0.7 & 0.94 $\pm$ 0.02 & 88.3 $\pm$ 1.6 & 11{,}329 $\pm$ 209 & 68.9 & 0.608 & 73.9 \\
Schnorr-IZK & 82.0 $\pm$ 0.5 & 1.02 $\pm$ 0.04 & 80.4 $\pm$ 3.3 & 12{,}456 $\pm$ 505 & 67.0 & 0.538 & 36.6 \\
ML-DSA-65 & 83.0 $\pm$ 1.4 & 0.94 $\pm$ 0.02 & 87.7 $\pm$ 1.3 & 11{,}405 $\pm$ 168 & 99.4 & 0.872 & 411.0 \\
\textbf{NIPoK} & \textbf{82.6} $\pm$ 0.7 & 0.93 $\pm$ 0.03 & \textbf{88.6} $\pm$ 2.4 & \textbf{11{,}295} $\pm$ 315 & 67.2 & 0.595 & 38.0 \\
\bottomrule
\end{tabular}

\end{floatpart}

{\footnotesize\raggedright\textsuperscript{$\dagger$}\,Efficiency is measured as
journeys per CPU-second of the authorization-server container alone,
without its pause container and Istio sidecar. CPU per
journey is the reciprocal ($10^{6}/\text{journeys per CPU-second}$, in
\textmu s, per block). Ratios between mechanisms that the
text gives with an interval are ratios of geometric means over blocks
(Table~\ref{tab:lt-stats}).\par}
\vspace{-1.5em}
\end{table*}

\paragraph{Microbenchmark Performance (JMH) vs. Baseline Mechanisms.}
The Verify and Prove columns of Table~\ref{tab:lt-efficiency} and
Supplementary Figures~\SuppFigMicroCost--\SuppFigRadar{} report the
cross-mechanism study. For fairness, verification of NIPoK, Schnorr-IZK, and Pure-EdDSA
uses the same
fixed-base-comb path (Supplementary Section~\SuppSecComb), so the optimization favors no single
scheme among them; Private-Key-JWT and mTLS-PSU verify their
Ed25519 signature with the same library but without the precomputed
key. The prove path is not
equalized in the same way: NIPoK and Schnorr-IZK prove through our comb, while the
signature baselines sign through their library implementations. Every
client-side cost reported here, in
the supplementary figures and in the Prove
column of Table~\ref{tab:lt-efficiency}, therefore compares
implementations rather than protocols, and no protocol-level conclusion is
drawn from it.

NIPoK's
three protocol operations together take \textbf{141}~\textmu s:
key generation \FairNipokKeygen, proving \textbf{\FairNipokProve},
and verification \textbf{\FairNipokVerify}~\textmu s. We make the following observations.
First, the proof-of-knowledge formulation adds no runtime cost over
the signature formulation: NIPoK verification is equivalent to a plain
Ed25519 check (\FairNipokVerify{} vs \FairEdDsaVerify~\textmu s;
ratio \textbf{0.976} [0.958, 0.994], within $\pm5\%$ by TOST), $1.34\times$
cheaper than Private-Key-JWT (\FairJwtVerify) or mTLS-PSU
(\FairMtlsVerify; both verify one Ed25519 signature
without the precomputed key, so this gap is the comb of
Supplementary Table~\SuppTabComb, not the protocol), and $1.48\times$ cheaper than ML-DSA-65
(\FairMlDsaVerify~\textmu s). Second, on the
verify path, where the two schemes differ only in the challenge hash,
NIPoK and Schnorr-IZK are equivalent within $\pm5\%$ (ratio
1.002 [0.987, 1.018], TOST), so the Fiat--Shamir transform adds no
measurable verification cost in exchange for dropping one round trip
and all server-side session state. On the prove side NIPoK needs
\FairNipokProve~\textmu s against \FairSchnorrProve~\textmu s for the
client computation of Schnorr-IZK, about 4\% more. This difference is
not a clean ablation, because NIPoK derives its nonce deterministically
while Schnorr-IZK still draws from a CSPRNG.

Supplementary Section~\SuppSecMicro{} compares the payloads
(Supplementary Figure~\SuppFigPareto): NIPoK sends \PayloadNipok~B per
authentication, as do Schnorr-IZK and Pure-EdDSA, and
ML-DSA-65 sends \PayloadMlDsa~B, ${\approx}\mathbf{\PayloadMlDsaRatio}\times$ more. The same
section discusses the cost of proving on the client.

The fixed-base comb is included in the verification times of these
three schemes above; an isolated A/B
run measures its contribution at \textbf{\VerifyLatGainPct}\% against a
conventional Straus verifier (Supplementary Section~\SuppSecComb,
Table~\SuppTabComb). Supplementary Figure~\SuppFigRadar{} profiles the seven
mechanisms over nine criteria.

\paragraph{System-Level Performance (Load Test) vs. Baseline Mechanisms.}
The load test drives the complete authorization journey through the
deployed clusters of \S\ref{subsec:system-impl}, where the k6 harness of
\S\ref{subsec:environment-setup} issues, from the host, one
\texttt{POST /agent/run} per journey to the customer-agent, and each mechanism is measured in each of the six blocks of
\S\ref{subsec:environment-setup} after
a 90-s warm-up at 16 journeys/s (Supplementary Section~\SuppSecLoadDetail).

A ladder of offered rates (4--256
journeys/s, 30~s per step) locates the knee: the last rate holding
achieved throughput at or above 90\% of offered, failures at most 5\%
and data correctness at least 95\%, confirmed once and refined by four
binary steps, which resolve it to 4~journeys/s between 64 and 128
and to 1~journey/s for Password. (Supplementary Section~\SuppSecLoadDetail{} gives the rest of the procedure). Latency
is then measured in two 60-s runs at each of 30, 60 and 100\% of the
mechanism's own knee (rounded via the 60\% rate: a knee of 96 gives 29,
58 and 97~journeys/s). Efficiency is measured in three separate 60-s runs
at constant concurrency (16 virtual users), for which the CPU time of the
authorization-server container is read from its cgroup counter before
and after the run; the Istio sidecar is excluded.

\begin{figure}[pos=!t]
\centering
\begin{floatpart}
\includegraphics[width=\linewidth]{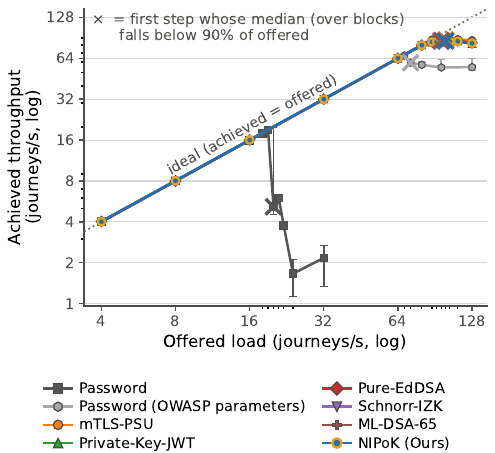}
\end{floatpart}
\caption{Achieved versus offered load (log axes) for the eight configurations (medians over six blocks, bars from
minimum to maximum); the diagonal is full
service. A cross marks the first step whose median falls below 90\% of offered.
The curves of the six public-key mechanisms overlap.}
\label{fig:lt-saturation}
\vspace{-1.7em}
\end{figure}

Figure~\ref{fig:lt-saturation} plots achieved against offered
throughput as medians over the six blocks (over fewer blocks at steps that only some
refinements reached); because the knee is resolved only to 4~journeys/s
(1 for Password),
the full curve is more informative than a single capacity number. NIPoK
tracks the ideal diagonal up to 64 journeys/s (achieved 63.9, or 99.8\%
of offered), as do the other five public-key mechanisms (63.9 each), so the
proof-of-knowledge formulation has no visible cost at system level. Its median knee is
\textbf{\LtNipokKnee{}} offered journeys/s (92--96 over the blocks), against
\LtPwdKnee{} for the password incumbent and \LtPwdOwaspKnee{} for Password
(OWASP parameters). The knee is an offered rate, and the mechanisms do not
serve the same share of it: at that step NIPoK serves
\LtNipokKneeServedExact~journeys/s (84.2--88.2 over the blocks), about 90\%
of the offered load, whereas Password serves \LtPwdKneeServed{} of
\LtPwdKnee{} and Password (OWASP parameters) \LtPwdOwaspKneeServed{} of
\LtPwdOwaspKnee. The ratio of these medians puts NIPoK at \textbf{4.6} times the served
throughput of the password incumbent and at \textbf{1.3}
times that of Password (OWASP parameters), against 5.1 and 1.4 on the
offered rates. As ratios of geometric means over the blocks, each block
at its own knee, the served ratios are 4.5 [4.4, 4.6] and 1.29 [1.26,
1.31]. In the 60-s runs at 100\% of the knee, reported below, NIPoK serves
\LtNipokServedLongExact~journeys/s, Password 18.0 and Password (OWASP
parameters) 67.9, and the same ratio of medians gives 4.6 and 1.2. The
range quoted in the abstract and in \S\ref{sec:conclusion}, \LtServedRatioLo{} to
\LtServedRatioHi, covers both run lengths. The other five public-key mechanisms reach 92--96 (88--96
over the blocks); all six knees are the ceiling of the shared testbed
(\S\ref{subsec:environment-setup}), not a property of the mechanisms
(Supplementary Section~\SuppSecLoadDetail). Password does not degrade gracefully but
collapses just past its knee: it achieves 18.9~journeys/s at an
offered 19 (five blocks), a median of 5.2 at 20 and 1.7 at 24, whereas
Password (OWASP parameters) levels off at 55--59~journeys/s beyond its
knee.

The ratio to the password incumbent is a like-for-like statement at the identical
4-CPU container allocation of \S\ref{subsec:environment-setup}, not an
allocation-free claim about Argon2id. Read against that allocation,
Table~\ref{tab:lt-efficiency} shows Password drawing 3.97 of its four
cores (99\%) and Password (OWASP parameters) 3.60 (90\%), while NIPoK draws 0.93 (23\%). The password baseline
reaches its knee pressed against the container limit, whereas NIPoK
and the other five public-key mechanisms use 18--26\% of the same
allocation and stop at the testbed ceiling, so at this allocation the
ratio is a lower bound. A larger allocation would raise the password knee
and narrow the ratio; the comparison holds the allocation fixed
and says nothing about other allocations.

\begin{figure}[pos=!t]
\centering
\begin{floatpart}
\includegraphics[width=\linewidth]{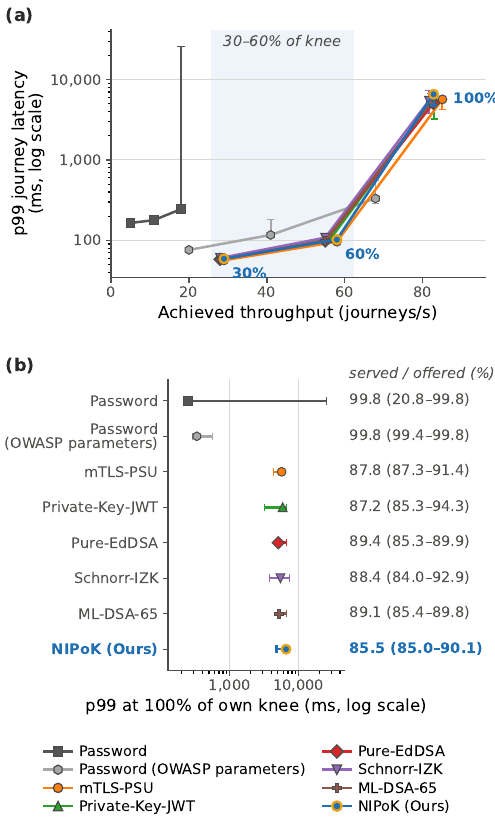}
\end{floatpart}
\caption{(a)~p99 journey latency at 30/60/100\% of each mechanism's own
knee (log scale), against achieved throughput: medians over six blocks, bars from
minimum to maximum, shading for 30--60\% of the knee of the public-key
mechanisms. (b)~p99 at 100\% of
the knee and share of the offered load served (median, range).}
\label{fig:lt-latency}
\vspace{-1.5em}
\end{figure}

Figure~\ref{fig:lt-latency} reports p99 journey latency at 30, 60, and
100\% of each mechanism's own knee, so all mechanisms are observed at
equal relative utilization. In the 30--60\% band, which we treat as
the operating range of a service provisioned below its knee, NIPoK holds
median p99 at \textbf{59--102}~ms, as do Pure-EdDSA (58--98~ms) and ML-DSA-65 (58--99~ms). At
60\% of the knee no public-key baseline differs from NIPoK after
adjustment (Table~\ref{tab:lt-stats}). Within a
120-ms budget, a value that we chose for illustration, it sustains \LtHealthyRate{} journeys/s (60\% of its knee).
Password exceeds 120~ms already at 30\% of its knee (165~ms at
5~journeys/s), and Password (OWASP parameters) stays within it up to
41~journeys/s (median 117~ms; 181~ms in one block). At the full knee the six public-key mechanisms
reach p99 of 5.1--6.6~s (medians; 3.2--7.3~s over the blocks) while
serving 85.5--89.4\% of the offered load (medians; 84--94\% over the blocks), and their p99 rises with the
offered rate, which follows each block's knee (88--97~journeys/s), so
we read the
100\% points as the onset of saturation rather than as a ranking. Both
Password configurations still serve 99.8\% of the offered load there
(medians), although Password served only 21\% of its offered
20~journeys/s in block~6, hence its long range in
Figure~\ref{fig:lt-latency}(b).

Table~\ref{tab:lt-efficiency} normalizes throughput by the CPU
actually consumed at 16 virtual users. NIPoK delivers \textbf{\LtNipokEff} journeys per
CPU-second, on a par with Private-Key-JWT (87.2), Pure-EdDSA (88.3) and
ML-DSA-65 (87.7), and about \textbf{\LtCpuRatioVuHi}$\times$ the efficiency of password login at this load
(\textbf{\LtCpuRatioVuLo}$\times$ that of Password (OWASP parameters)). Only mTLS-PSU
scores higher (119.8), because its verification terminates at the ingress
proxy (Table~\ref{tab:lt-efficiency}, note). Schnorr-IZK verifies as fast
as NIPoK in isolation, yet costs 1.16~ms, or \textbf{10\%} [5, 15], more server CPU
per journey ($p_t = 0.004$, $p_U = 0.015$; Table~\ref{tab:lt-stats}),
consistent with its extra request and session state. Its throughput is
within 5\% of NIPoK's and its p99 does not differ significantly.

The factor of about 30 against password login is a ratio of \emph{mean} authorization-server
CPU per journey (336.8~ms for Argon2id against 11.3~ms for NIPoK,
\textbf{29.8}$\times$ [28.6, 31.1],
Table~\ref{tab:lt-efficiency}). The metric counts
only the authorization-server container and explicitly excludes the mesh
sidecar, so the platform, ingress and service-mesh overheads that are
common to all seven mechanisms lie outside the denominator by
construction. The factor belongs to the 16-user load point, where
Password holds 3.97 of its four CPUs and needs 2.3 to 2.9 times the CPU
per journey that it needs at 8~journeys/s. At that common offered load,
below every knee, Password needs 115--145~ms and NIPoK 9.6--13.8~ms of
server CPU per journey over the six blocks (30-s ladder steps, in which
the public-key mechanisms have not yet reached a steady state) and, as medians
of three 60-s runs, the wide-area session and the stage runs of
\S\ref{subsec:c7-ablation}. The factor is then
\LtCpuRatioEightLo{} to \LtCpuRatioEightHi. For Password (OWASP
parameters), measured at this load in the blocks only, the factor is
\LtCpuRatioEightOwasp{} [1.8, 2.0], against \LtCpuRatioVuLo{} with 16
virtual users.

\begin{table*}
\centering
\caption{NIPoK against each baseline over six blocks (JMH: over forks): ratio
NIPoK/baseline of geometric means with 95\% CI (below 1: lower for NIPoK);
$p_t$ and $p_U$ as in \S\ref{subsec:environment-setup}, Holm-adjusted per
column (with six blocks, $p_U \ge 0.015$); bold: both $p$-values at most
0.05; VU, virtual users.}
\label{tab:lt-stats}
\footnotesize
\setlength{\tabcolsep}{4pt}
\begin{floatpart}
\resizebox{\linewidth}{!}{%
\begin{tabular}{@{}lllll@{}}
\toprule
Baseline & Throughput, 16 VU & Auth-server CPU per journey & p99 at 60\% of own knee & JMH verify \\
\midrule
Password & \begin{tabular}[t]{@{}l@{}}\textbf{6.955 [6.685, 7.236]}\\ $p_t < 0.001$, $p_U = 0.015$\end{tabular} & \begin{tabular}[t]{@{}l@{}}\textbf{0.0335 [0.0321, 0.0350]}\\ $p_t < 0.001$, $p_U = 0.015$\end{tabular} & \begin{tabular}[t]{@{}l@{}}\textbf{0.578 [0.551, 0.606]}\\ $p_t < 0.001$, $p_U = 0.015$\end{tabular} & \begin{tabular}[t]{@{}l@{}}\textbf{0.000677 [0.000649, 0.000706]}\\ $p_t < 0.001$, $p_U < 0.001$\end{tabular} \\
Password (OWASP parameters) & \begin{tabular}[t]{@{}l@{}}\textbf{1.235 [1.214, 1.256]}\\ $p_t < 0.001$, $p_U = 0.015$\end{tabular} & \begin{tabular}[t]{@{}l@{}}\textbf{0.209 [0.202, 0.217]}\\ $p_t < 0.001$, $p_U = 0.015$\end{tabular} & \begin{tabular}[t]{@{}l@{}}0.818 [0.674, 0.993]\\ $p_t = 0.266$, $p_U = 0.026$\end{tabular} & \begin{tabular}[t]{@{}l@{}}\textbf{0.00471 [0.00465, 0.00477]}\\ $p_t < 0.001$, $p_U < 0.001$\end{tabular} \\
mTLS-PSU & \begin{tabular}[t]{@{}l@{}}0.974 [0.952, 0.996]\\ $p_t = 0.149$, $p_U = 0.325$\end{tabular} & \begin{tabular}[t]{@{}l@{}}\textbf{1.353 [1.313, 1.394]}\\ $p_t < 0.001$, $p_U = 0.015$\end{tabular} & \begin{tabular}[t]{@{}l@{}}1.052 [1.002, 1.106]\\ $p_t = 0.266$, $p_U = 0.206$\end{tabular} & \begin{tabular}[t]{@{}l@{}}\textbf{0.745 [0.734, 0.757]}\\ $p_t < 0.001$, $p_U < 0.001$\end{tabular} \\
Private-Key-JWT & \begin{tabular}[t]{@{}l@{}}0.995 [0.983, 1.007]\\ $p_t = 0.719$, $p_U = 1.000$\end{tabular} & \begin{tabular}[t]{@{}l@{}}0.984 [0.947, 1.022]\\ $p_t = 1.000$, $p_U = 0.539$\end{tabular} & \begin{tabular}[t]{@{}l@{}}0.971 [0.899, 1.048]\\ $p_t = 0.804$, $p_U = 0.929$\end{tabular} & \begin{tabular}[t]{@{}l@{}}\textbf{0.748 [0.738, 0.758]}\\ $p_t < 0.001$, $p_U < 0.001$\end{tabular} \\
Pure-EdDSA & \begin{tabular}[t]{@{}l@{}}0.992 [0.981, 1.002]\\ $p_t = 0.354$, $p_U = 0.528$\end{tabular} & \begin{tabular}[t]{@{}l@{}}0.997 [0.967, 1.028]\\ $p_t = 1.000$, $p_U = 0.619$\end{tabular} & \begin{tabular}[t]{@{}l@{}}1.043 [0.985, 1.105]\\ $p_t = 0.528$, $p_U = 0.528$\end{tabular} & \begin{tabular}[t]{@{}l@{}}0.976 [0.958, 0.994]\\ $p_t = 0.024$, $p_U = 0.058$\end{tabular} \\
Schnorr-IZK & \begin{tabular}[t]{@{}l@{}}1.008 [0.999, 1.017]\\ $p_t = 0.354$, $p_U = 0.528$\end{tabular} & \begin{tabular}[t]{@{}l@{}}\textbf{0.907 [0.867, 0.949]}\\ $p_t = 0.004$, $p_U = 0.015$\end{tabular} & \begin{tabular}[t]{@{}l@{}}0.949 [0.868, 1.037]\\ $p_t = 0.631$, $p_U = 0.929$\end{tabular} & \begin{tabular}[t]{@{}l@{}}1.002 [0.987, 1.018]\\ $p_t = 0.778$, $p_U = 0.739$\end{tabular} \\
ML-DSA-65 & \begin{tabular}[t]{@{}l@{}}0.996 [0.978, 1.014]\\ $p_t = 0.719$, $p_U = 1.000$\end{tabular} & \begin{tabular}[t]{@{}l@{}}0.990 [0.961, 1.020]\\ $p_t = 1.000$, $p_U = 0.619$\end{tabular} & \begin{tabular}[t]{@{}l@{}}1.013 [0.946, 1.085]\\ $p_t = 0.804$, $p_U = 0.929$\end{tabular} & \begin{tabular}[t]{@{}l@{}}\textbf{0.676 [0.667, 0.684]}\\ $p_t < 0.001$, $p_U < 0.001$\end{tabular} \\
\bottomrule
\end{tabular}

}
\end{floatpart}
\vspace{-1.5em}
\end{table*}

The last three columns of Table~\ref{tab:lt-efficiency} connect the
microbenchmark to these system numbers: across the six public-key
mechanisms the per-journey cryptographic cost (verify plus client-side
prove) spans 103.6--510.4~\textmu s, a $4.9\times$ spread, yet all six
throughputs fall within 82.0--84.8 journeys/s, because verification
never exceeds 1.08\% of the CPU a journey consumes
(\LtNipokVerifySharePct\% for NIPoK). That denominator is the whole
per-journey server CPU, not a cryptographic
quantity; \S\ref{subsec:c7-ablation} measures the cost of its
security operations. The relation is a threshold, not
a proportion, and only Argon2id crosses it: at the testbed parameters one
verification (99{,}397~\textmu s) is $8.8\times$ NIPoK's entire per-journey
CPU and $8.0$--$11.9\times$ that of the six public-key mechanisms, and
throughput falls by $6.95\times$; at the OWASP floor (14{,}255~\textmu s,
$1.26\times$ NIPoK's per-journey CPU) it falls by $1.23\times$. End-to-end NIPoK
sustains \LtNipokThrpt{} journeys/s, equivalent within $\pm5\%$ to each
of the other five public-key mechanisms (TOST, $p \le 0.026$; ratios in
Table~\ref{tab:lt-stats}); NIPoK is 2.6\% below mTLS-PSU (ratio 0.974
[0.952, 0.996]), the only one of these comparisons that would not pass a
3\% margin, at \textbf{\LtNipokCpuMs}~ms of
authorization-server CPU per journey.

\begin{textpart}
Table~\ref{tab:lt-stats} also shows NIPoK's CPU per journey equivalent
within $\pm10\%$ to that of Private-Key-JWT, Pure-EdDSA and ML-DSA-65
(TOST, $p < 0.001$), lower than that of Schnorr-IZK and of both Password
configurations, and higher than that of mTLS-PSU. For the other seven configurations, Password (OWASP
parameters) included, no journey failed in any measured run of the six
blocks (2{,}279{,}013 journeys); Password lost 2.1\% of its journeys, all
in runs offered at or beyond its knee, and none at 16 virtual users. In three blocks, Kubernetes restarted the authorization-server container
once between two Password runs, never during a measured run
(Supplementary Section~\SuppSecBlocks).
\end{textpart}

\paragraph{Sensitivity to wide-area latency.}
The runs above are co-located, so a dedicated sweep isolates the
cost of distance: netem injects wide-area delay at 0, 20, 50, and
100~ms RTT on the service ports of every node
(\S\ref{subsec:environment-setup}), verified at each level, and
k6 offers a fixed 8 journeys/s under an open arrival model to all
seven mechanisms, three times per point within one session.
Supplementary Section~\SuppSecLoadDetail{} gives the reason for the fixed rate.

\begin{figure}[pos=!t]
\centering
\begin{floatpart}
\includegraphics[width=\linewidth]{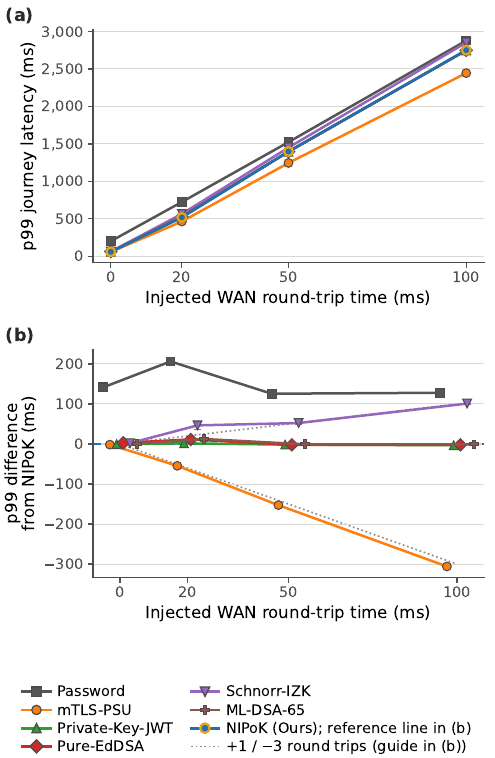}
\end{floatpart}
\caption[p99 journey latency under injected wide-area RTT]{(a)~p99 journey latency under injected wide-area-network (WAN) RTT at a fixed
offered load of 8 journeys/s (medians of three repetitions, bars from minimum to
maximum). (b)~Difference from NIPoK (median of the nine pairwise differences
between repetitions); dotted guides: one
extra and three fewer round trips.}
\label{fig:lt-rtt}
\vspace{-1.5em}
\end{figure}

Figure~\ref{fig:lt-rtt} reports the outcome. All seven curves rise
near-linearly. For NIPoK, Private-Key-JWT, Pure-EdDSA and ML-DSA-65 the
p99 grows by 27.1--27.2~ms per millisecond of RTT (NIPoK \textbf{27.20} [26.62,
27.78]); this is the cost of the
architecture, paid by every mechanism alike. Schnorr-IZK climbs faster
than NIPoK by 0.90 [0.24, 1.55]~ms per millisecond, and its p99 exceeds
NIPoK's by 47, 52 and 101~ms at 20, 50 and 100~ms of RTT, about one RTT
at the two longer delays: the extra round trip of the interactive
protocol, which the Fiat--Shamir transform removes. mTLS-PSU, which
authenticates the customer-agent in the TLS handshake, climbs more
slowly by 3.07 [2.34, 3.80]~ms per millisecond, about three round trips
fewer, and Password runs parallel to NIPoK (slope difference $-0.44$
[$-1.00$, $0.11$]) at 126--206~ms above it. NIPoK
itself tracks Pure-EdDSA to within $-11$ to $+2$~ms across the sweep
(slopes differ by $-0.08$ [$-0.80$, $0.65$]~ms per millisecond),
so the proof adds no network round trip over the
plain Ed25519 signature baseline.

\paragraph{What these measurements do not establish.}
All six blocks ran on one laptop testbed, so the intervals cover
run-to-run variation on that testbed, not variation across platforms;
the wide-area sweep is one session with three
repetitions per point. The
password baseline runs Argon2id at $p=1$ on a JVM library, which a
native library outpaces by 1.6--1.8$\times$ in our parameter sweep
(\S\ref{subsec:environment-setup}), so a native deployment would shorten the
165--178~ms p99 that Password shows at 30--60\% of its knee and move the 120-ms
crossover toward the baseline. With 16 concurrent logins, the
Argon2id states of the password baseline ($16\times64$~MiB) take up to
1{,}024 of the 1{,}280~MiB of Java heap, and we did not measure garbage
collection. Memory pressure is therefore an untested possible
contributor to Password's CPU per journey at 16 virtual users.

\subsubsection[Cost Breakdown and Operational Tests]{\protect{}Cost Breakdown and Operational Tests}\label{subsec:c7-ablation}

\begin{figure}[pos=!t]
\centering
\begin{floatpart}
\includegraphics[width=\linewidth]{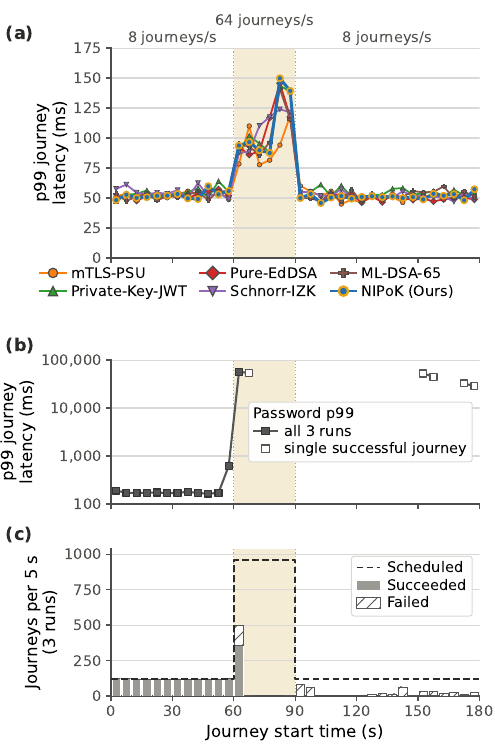}
\end{floatpart}
\caption[Journey latency during a traffic burst]{Burst from 8 to 64~journeys/s (shaded) and back: p99
latency of the successful journeys started in each 5-s interval, median
of three runs, for (a)~six public-key mechanisms and (b)~Password (open
markers: one successful journey); (c)~Password journeys per interval,
summed over the runs.}
\label{fig:c7-burst}
\vspace{-1.5em}
\end{figure}

\begin{textpart}
This subsection measures the cost of the security operations of a NIPoK journey
(Table~\ref{tab:c7-ablation}) and tests what a
steady load leaves out: registration, key rotation and recovery, a
restart of the authorization server, failures and concurrent logins
(Table~\ref{tab:c7-lifecycle}), and a traffic burst
(Figure~\ref{fig:c7-burst}). Supplementary
Section~\SuppSecCostTests{} gives the full account of these tests, with
their procedure and the stages of a journey (Supplementary
Figure~\SuppFigHops).

\paragraph{Cost of each security operation.} We measure each layer on its
own rather than remove it, which is a weaker test than an ablation by
removal, since a journey without, say, its channel
binding or audit record would no longer run the protocol of
\S\ref{sec:proposed-framework}. Table~\ref{tab:c7-ablation} gives JMH
means (settings of \S\ref{subsec:environment-setup}, but 5~forks) for the
deployed cryptographic module and the envelope libraries of the
authorization server, configured as on the testbed. This JMH session is
later than that of Table~\ref{tab:lt-efficiency}. Its times for
verification and for proving from a resident witness are 3--4\% lower
(\CsevVerifyPrepUs{} against \FairNipokVerify~\textmu s and 36.50 against
\FairNipokProve~\textmu s), and the intervals over forks do not cover this
difference between sessions (Supplementary Section~\SuppSecCostTests).
\end{textpart}

\begin{table}
\centering
\caption[Cost of each security operation]{Cost of each security operation in a NIPoK journey
(\textmu s): JMH mean $\pm$ 95\% CI over five forks, except the TLS rows
(Envoy CPU per handshake). AS, authorization server; RS, resource
server; ECDSA, Elliptic Curve Digital Signature Algorithm; RSA,
Rivest--Shamir--Adleman. $n$: executions per journey (-: not in the
journey); the last group gives the $n$-weighted sums per side, computed
before rounding.}
\label{tab:c7-ablation}
\footnotesize
\setlength{\tabcolsep}{3pt}
\begin{floatpart}
\centering
\begin{tabular}{@{}lccr@{}}
\toprule
Operation & Side & $n$ & \textmu s \\
\midrule
\multicolumn{4}{@{}l}{\textit{Proof verification}} \\
\quad Verify, precomputed key & AS & 1 & $\mathbf{65.07} \pm 0.37$ \\
\quad Verify, plain key & AS & - & $93.09 \pm 0.91$ \\
\quad Precompute key (cache miss) & AS & - & $1{,}509.8 \pm 5.9$ \\
\quad \texttt{authenticate()}$^{\dagger}$ & AS & 1 & $66.65 \pm 0.30$ \\
\addlinespace[2pt]
\multicolumn{4}{@{}l}{\textit{Wallet decryption}} \\
\quad Unseal (AES-256-GCM) & Agent & 1 & $1.06 \pm 0.02$ \\
\quad Prove, sealed wallet$^{\ddagger}$ & Agent & 1 & $\mathbf{37.79} \pm 0.16$ \\
\quad Prove, resident witness & Agent & - & $36.50 \pm 0.11$ \\
\quad Sealed minus resident & Agent & - & $1.29 \pm 0.17$ \\
\addlinespace[2pt]
\multicolumn{4}{@{}l}{\textit{Nonce storage}} \\
\quad Issue and consume, 1 thread & AS & 1 & $0.304 \pm 0.003$ \\
\quad Issue and consume, 8 threads & AS & - & $3.83 \pm 0.12$ \\
\addlinespace[2pt]
\multicolumn{4}{@{}l}{\textit{TLS and channel binding}} \\
\quad Channel binding (SHA-256)$^{\ddagger}$ & Agent & 1 & $0.285 \pm 0.002$ \\
\quad TLS handshake, ECDSA P-256 & Gateway & 1.02 & $561.9$ \\
\quad TLS handshake, Ed25519 & Gateway & - & $552.8$ \\
\quad TLS handshake, RSA-3072 & Gateway & - & $1{,}903.3$ \\
\addlinespace[2pt]
\multicolumn{4}{@{}l}{\textit{Token processing}} \\
\quad Build and sign, SunEC$^{\dagger}$ & AS & 1 & $\mathbf{393.2} \pm 6.4$ \\
\qquad of which the signature & & & $379.7 \pm 7.1$ \\
\quad Build and sign, Conscrypt & AS & - & $16.38 \pm 0.07$ \\
\quad Thumbprint for \texttt{cnf}$^{\dagger}$ & AS & 1 & $0.258 \pm 0.003$ \\
\quad Verify token (SunEC)$^{\S}$ & RS & 1 & $375.0 \pm 5.0$ \\
\quad Check \texttt{cnf} binding$^{\S}$ & RS & 1 & $12.59 \pm 0.14$ \\
\addlinespace[2pt]
\multicolumn{4}{@{}l}{\textit{Broader security envelope}} \\
\quad JARM: sign and encrypt$^{\dagger}$ & AS & 1 & $\mathbf{292.1} \pm 1.6$ \\
\quad JARM: decrypt and verify & TPP & 1 & $220.9 \pm 1.3$ \\
\quad XFCC chain, thumbprint$^{\dagger}$ & AS & 2 & $37.71 \pm 0.30$ \\
\quad Audit record$^{\dagger}$ & AS & 1 & $\mathbf{371.0} \pm 2.0$ \\
\qquad of which the signature & & & $366.7 \pm 1.3$ \\
\addlinespace[2pt]
\multicolumn{4}{@{}l}{\textit{Registration}} \\
\quad Validate a public key & AS & - & $119.3 \pm 0.2$ \\
\addlinespace[2pt]
\multicolumn{4}{@{}l}{\textit{Sum per NIPoK journey}} \\
\quad AS, rows $\dagger$ &  &  & $\mathbf{1{,}198.6}$ \\
\quad Gateway, TLS &  &  & $574.8$ \\
\quad RS, rows \S &  &  & $387.6$ \\
\quad Agent, rows $\ddagger$ &  &  & $38.1$ \\
\bottomrule
\end{tabular}

\end{floatpart}
\vspace{-1.5em}
\end{table}

\begin{textpart}
Proof verification is a small part of these costs: the authorization
server verifies a proof in \textbf{\CsevVerifyPrepUs}~\textmu s with the
precomputed key (\CsevVerifyColdUs~\textmu s without it). On the client,
unsealing takes \CsevUnsealUs~\textmu s and the channel binding
\CsevCbUs~\textmu s; on the server, a nonce is issued and consumed in
\CsevNonceOneUs~\textmu s, and a full TLS handshake costs the gateway
\CsevTlsEcdsaUs~\textmu s with the ECDSA P-256 certificate of the testbed.
The envelope costs more. Its three signed objects, the access token
(\CsevTokenSunecUs~\textmu s), the audit record (\CsevAuditUs~\textmu s)
and the JARM response (\CsevJarmUs~\textmu s), take \textbf{\CsevEnvSignedMs}~ms
of the \CsevSumAsMs~ms that the authorization server spends on the
marked operations of a journey (\textbf{\CsevEnvSignedPct}\%). Most of this is
signing with SunEC, the elliptic-curve provider of the JDK
(\CsevTokenSignSunecUs~\textmu s for the token,
\CsevAuditSignUs~\textmu s for the audit record), whereas
Conscrypt, a provider built on BoringSSL, builds and signs the token in
\CsevTokenConscryptUs~\textmu s. The envelope's cost therefore
depends more on the signature provider than on the
protocol. These \CsevSumAsMs~ms amount to \CsevShareAsPct\% of the \CsevCpuAsMs~ms of CPU
that the authorization server used per NIPoK journey at 8~journeys/s
(median of three runs; 9.6--14.3\% over them). In those runs the PSU
authentication stage takes
\CsevAuthReqMinMs--\CsevAuthReqMaxMs~ms for the five public-key mechanisms
that have one and \CsevAuthReqPwdMs~ms, \CsevPwdAuthSharePct\% of the
journey, for Password, so proof verification is about
\textbf{\CsevVerifyShareAuthPct}\% of NIPoK's authentication stage
(Supplementary Figure~\SuppFigHops).
\end{textpart}

\begin{table*}
\centering
\caption[Lifecycle, failure and concurrency tests]{Lifecycle, failure and concurrency tests through the gateway:
requests (or rounds) with the expected result, out of those sent, and
client-side median (95th percentile) time in ms, as ranges for grouped
tests; Hypertext Transfer Protocol (HTTP) status codes in parentheses (302: the uniqueness constraint
refuses the record, a case the prototype does not map to a 4xx status).}
\label{tab:c7-lifecycle}
\footnotesize
\setlength{\tabcolsep}{4pt}
\begin{floatpart}
\centering
\begin{tabular}{@{}llrr@{}}
\toprule
Test & Result & Count & Time, ms \\
\midrule
\multicolumn{4}{@{}l}{\textit{Registration (20 per mechanism)}} \\
\quad Register a public key: NIPoK & accepted (201) & 20/20 & \textbf{9.56 (11.22)} \\
\quad Register a public key: the other five mechanisms & accepted (201) & 100/100 & 7.88--9.21 (9.52--10.60) \\
\quad Register a password: Password & accepted (201) & 20/20 & 112.4 (132.6) \\
\quad Register without an onboarding token; with a wrong token & rejected (403) & 1/1; 1/1 & 8.87; 1.52 \\
\quad Register an invalid public key (test vectors KV02 to KV06) & rejected (400) & 5/5 & 7.83 (10.12) \\
\addlinespace[2pt]
\multicolumn{4}{@{}l}{\textit{Key rotation and credential recovery (10 rounds; the operator revokes, then deletes, the old record)}} \\
\quad Register again while the key is active & rejected (409) & 10/10 & 4.86 (9.25) \\
\quad After revocation: answer a challenge issued before it & rejected & 10/10 & 4.89 (5.13) \\
\quad After revocation: log in with the revoked key & rejected & 10/10 & 3.38 (4.17) \\
\quad Register a new key while the revoked record remains & rejected (302) & 10/10 & 7.14 (23.90) \\
\quad Register the new key after the record is deleted & accepted (201) & 10/10 & 7.41 (14.88) \\
\quad Log in with the new key & accepted & 20/20 & 8.03 (9.12) \\
\quad Log in with the old key & rejected & 10/10 & 6.90 (7.75) \\
\addlinespace[2pt]
\multicolumn{4}{@{}l}{\textit{Restart of the authorization server (pod deleted 3 times)}} \\
\quad First valid login, 21.2, 21.5, 21.4 s after the deletion & accepted at the first attempt & 3/3 & \textbf{60.42 (61.85)} \\
\quad Nonces issued before the restart: unused; already used & rejected & 3/3; 3/3 & 13.18; 4.99 \\
\addlinespace[2pt]
\multicolumn{4}{@{}l}{\textit{Failure handling, NIPoK (stage of the authorization server that rejected the request)}} \\
\quad Forged response s (one bit flipped) & rejected at verification & 26/26 & 9.34 (11.30) \\
\quad Non-canonical s (s plus the group order) & rejected at decoding & 20/20 & 2.87 (3.40) \\
\quad Payload of 95 bytes instead of 96 & rejected at decoding & 20/20 & 2.62 (3.28) \\
\quad Payload not in base64url & rejected at decoding & 20/20 & 2.60 (3.15) \\
\quad Replayed nonce & rejected at the nonce store & 20/20 & 2.85 (3.89) \\
\quad Nonce never issued & rejected at the nonce store & 20/20 & 2.42 (3.10) \\
\quad Expired nonce (TTL 60 s) & rejected at the nonce store & 8/8 & 5.63 (6.18) \\
\quad Proof bound to another TLS channel (wrong cb) & rejected at verification & 20/20 & 8.32 (9.48) \\
\quad Proof for another verifier & rejected at verification & 20/20 & 7.76 (8.26) \\
\quad Another user's valid proof & rejected at verification & 20/20 & 7.57 (8.46) \\
\quad Valid login during lockout (after 5 failures; 60 s) & rejected; unlocked after 60.19 s & 12/12 & 7.37 (13.77) \\
\addlinespace[2pt]
\multicolumn{4}{@{}l}{\textit{Concurrent authentication}} \\
\quad One proof submitted from 4 sessions at once & exactly one accepted & \textbf{20/20 rounds} & 7.06 (8.45) \\
\quad 32 users on 16 threads: first login of each & accepted & 32/32 & 43.41 (82.15) \\
\quad Reference: valid login, one at a time & accepted & 57/57 & \textbf{8.88 (11.63)} \\
\bottomrule
\end{tabular}

\end{floatpart}
\vspace{-1.5em}
\end{table*}

\begin{textpart}
\paragraph{Registration, key lifecycle, failures, and concurrency.} A
probe client sends each request of Table~\ref{tab:c7-lifecycle} through
the gateway and checks the response;
every test gave the expected result. Registering a public key takes
\CsevRegMinMs--\CsevRegMaxMs~ms (median) for the six public-key mechanisms
and \CsevRegPwdMs~ms for Password, which computes an Argon2id digest.
The prototype has no rotation endpoint, so a key is rotated by the
operator procedure of \S\ref{subsec:lifecycle} (revocation, then
deletion of the old record), after which only the new key logs in. The
same steps re-enroll a PSU who has lost
the key, which is recovery of the credential. Recovery of the service is
tested by three restarts of the authorization server: the first valid login succeeds at
the first attempt \CsevFirstLoginMinS--\CsevFirstLoginMaxS~s after the
pod is deleted, and
challenges issued before the restart are refused whether or not they had
been used, as \S\ref{subsec:nipok-protocol} expects.
Each of the ten failure classes is rejected at the stage meant to catch
it (decoding, the nonce store, or verification). One proof submitted from four sessions at once is
accepted exactly once in each of 20~rounds, the single winner that
compare-and-delete admits, and 32 PSUs logging in from 16 threads all
succeed, with a median of \CsevConcFirstMs~ms against \CsevLoginRefMs~ms
one at a time.
\end{textpart}

\begin{textpart}
\paragraph{Bursty traffic.} The profiles of
\S\ref{subsec:environment-setup} are stationary, so
Figure~\ref{fig:c7-burst} adds a burst under the open arrival model of
the wide-area sweep: 8~journeys/s for 60~s, 64 for 30~s and 8 again for
90~s, three times per mechanism. The burst rate is
\CsevBurstKneeMinPct--\CsevBurstKneeMaxPct\% of the knees of the six
public-key mechanisms and
\CsevBurstPwdKneeX{} times the knee of Password. These six completed every
scheduled journey without an error: their p99 rose from
\CsevBurstPreMinMs--\CsevBurstPreMaxMs~ms to
\CsevBurstMinMs--\CsevBurstMaxMs~ms during the burst and returned to
\CsevBurstPostMinMs--\CsevBurstPostMaxMs~ms after it. NIPoK's median during the burst is the highest
(\CsevBurstNipokMs~ms), but its three runs lie within the
spread of the other five, so the burst does
not rank them. Password fell behind: k6 could not start most of the journeys scheduled in the
burst, its burst latency in Figure~\ref{fig:c7-burst}(b) is a lower bound,
since the figure covers only successful journeys, and it had not
recovered 90~s later. For this test, the
memory limit of the transaction service was raised from
\CsevTxMemOrigMiB~MiB to 1~GiB.
\end{textpart}

\par\penalty-100
\begingroup\dimen2=\pagegoal \advance\dimen2 by -\pagetotal
\ifdim\dimen2<6\baselineskip \break\fi\endgroup
\subsubsection[Conformance Tests and Interoperability]{\protect{}Conformance Tests and Interoperability}\label{subsec:c8-conformance}

\begin{table*}
\centering
\caption[Conformance test vectors]{Conformance test vectors by case: number of vectors
(identifiers: TV, valid; IV, invalid; KV, key; SC, stateful scenario), the stage of the verifier that rejects them, and the tests
of Table~\ref{tab:c7-lifecycle} that exercise the same case through the
gateway. Every vector gives this result in the \CeiImplWord{}
implementations of \S\ref{subsec:c8-conformance}.}
\label{tab:c8-conformance}
\footnotesize
\setlength{\tabcolsep}{4pt}
\begin{floatpart}
\centering
\begin{tabular}{@{}>{\raggedright\arraybackslash}p{0.17\textwidth}>{\raggedright\arraybackslash}p{0.22\textwidth}>{\raggedright\arraybackslash}p{0.23\textwidth}>{\raggedright\arraybackslash}p{0.33\textwidth}@{}}
\toprule
Case & Vectors & Rejected at & Same case through the gateway \\
\midrule
Proof generation and verification & 4 valid proofs (TV1--TV4) & accepted & valid login \\
Invalid proofs & 9 (IV01--IV05, IV14--IV17) & decoding ($s \ge \ell$): 4; verification: 5 & forged $s$; non-canonical $s$ \\
Malformed contexts & 8 (IV12, IV13, IV18--IV23) & decoding: 6; verification: 2 & 95-byte payload; payload not in base64url \\
Replayed nonces & 1 (IV10); 7 stateful scenarios (SC1--SC7) & verification: 1; nonce store: SC1--SC7 & replayed nonce; nonce never issued; expired nonce; one proof from 4 sessions; restart \\
Mismatched identities & 4 (IV06, IV11, IV26, IV27) & verification: 4 & another user's proof \\
Altered channel bindings & 4 (IV08, IV09, IV24, IV25) & verification: 4 & proof for another channel \\
Cross-endpoint forwarding & 5 (IV07, IV28--IV31) & verification: 5 & proof for another verifier \\
Public-key registration & 10 keys, 1 valid (KV01--KV10) & registration (400): 9 & invalid keys; second key (409); no or wrong onboarding token (403) \\
\bottomrule
\end{tabular}

\end{floatpart}
\vspace{-1.5em}
\end{table*}

\begin{textpart}
This subsection gives test vectors (Table~\ref{tab:c8-conformance}),
key provisioning and registration, the parameters that banks and agents
share,
and the relation to open-banking profiles. Supplementary
Section~\SuppSecConformance{} gives the full account, with the protocol
parameters (Supplementary Table~\SuppTabParameters).

\paragraph{Test vectors.} We publish \textbf{\CeiVecTotal{}} test vectors for the
encoding, challenge and verification rules of \S\ref{subsec:prelim-notation}
and Algorithms~\ref{alg:wallet-proof-gen}--\ref{alg:server-verify-proof},
grouped in Table~\ref{tab:c8-conformance} by the cases a deployment has
to handle: \CeiVecValid{} valid proofs with every intermediate value, \CeiVecInvalid{}
invalid proofs and \CeiVecKeys{} public keys for registration. Each
invalid vector and each rejected key names the stage that must reject
it. Every vector gives the expected result in
\CeiImplWord{} implementations: the Java module of the prototype with
each of its two curve backends, a Python
implementation written from the specification using only its standard
library, and a check on libsodium through PyNaCl. Replay, expiry,
concurrent submission and restart depend on the verifier's state, so
they are scenarios tested through the gateway
(Table~\ref{tab:c7-lifecycle}).
Two decoding rules, the canonical response and the canonical key of
order~$\ell$ (\S\ref{subsec:prelim-dl}), make the result independent of
the curve library.

\paragraph{Provisioning and registration.} The customer-agent of the
testbed receives its witness as described in \S\ref{subsec:system-impl},
and the enrollment script registers $X$ with \texttt{POST /psu/register}
behind the shared onboarding token; the endpoint stores $X$ only after
the checks of \S\ref{subsec:prelim-dl} (status codes in Table~\ref{tab:c7-lifecycle}). A deployment would add the controls of
\S\ref{subsec:lifecycle} and could require a NIPoK proof over a
registration nonce, so that the bank knows the agent holds $x$ before
$X$ becomes active; the prototype does not.

\paragraph{Shared parameters.} Banks need only agree on the version of the
protocol, which fixes the suite and the wire format; the nonce, its
lifetime and the lockout stay inside each authorization server. Each bank
sets $\mathrm{id}_V$, for which a deployment should use the issuer
identifier of its authorization server~\cite{rfc8414}. A deployment should
also keep channel binding on, and the agent should hold one key per bank
(Supplementary Figure~\SuppFigTwoBanks). If two banks turned channel binding off and
kept the default $\mathrm{id}_V$, a proof relayed between them would pass
for a PSU with the same key and username at both. A TPP needs no NIPoK
parameter.

\paragraph{Open-banking profiles.} NIPoK replaces only the login step
inside the authorization server, and the FAPI profiles leave the
authentication method to that
server~\cite{fapi1-advanced,fapi2-securityprofile}. National
profiles built on
FAPI~1.0 Advanced, such as the UK Open Banking
Standard~\cite{obl-security-profile} and Open Finance
Brasil~\cite{ofb-security-profile}, also leave the method to the bank,
so the messages they specify between the TPP and the bank do not change.
These statements rest on the text of the profiles: we have not run the
prototype against a profile conformance suite. The prototype also signs
tokens and JARM responses with EdDSA over Ed25519,
which FAPI~2.0 permits but FAPI~1.0
Advanced and Open
Finance Brasil do not; a deployment
under those profiles would change this algorithm, which is independent
of the login step.
\end{textpart}

\section{Conclusion and Future Work}\label{sec:conclusion}

This paper presented NIPoK-SE, a framework that instantiates the
resource-owner authentication step of OAuth~2.0 with a non-interactive
Schnorr proof of knowledge inside a Security Envelope of standardized
controls. No reusable customer credential crosses the wire or is stored at the bank: by design, the witness stays in
a sealed software wallet, every proof is bound to a one-time
nonce, the TLS server endpoint, and both party identities, and the bank
stores only a public key, so a credential-database leak yields no
impersonation capability under the discrete-logarithm assumption in
the random oracle model.
Assurance rests on three tiers, linked by two steps that are argued
and not mechanized: the
$\Sigma$-protocol core machine-checked in EasyCrypt, the composed
authentication step bounded in CryptoVerif, and all seven ProVerif
queries on the end-to-end flow proved, complemented by STRIDE and
OWASP API Security Top~10 assessments.
The formal models omit the prover identifier, whose binding is
tested (Table~\ref{tab:c7-lifecycle}) but not modeled, and accept a nonce
only in the session that issued it, whereas the deployed store accepts it
from any session (\S\ref{subsec:nipok-protocol}).
The CryptoVerif and ProVerif models treat the proof as an
unforgeable deterministic signature and
therefore apply equally to an Ed25519 signature over the same context:
the contribution is the construction as a whole, not the choice between
the two.

On our testbed, the proof-of-knowledge formulation adds no
measurable verification overhead relative to a plain Ed25519 signature
over the same context and does not lower the capacity knee.
Over six replicate blocks, NIPoK's throughput at 16 concurrent
users is within 5\% of that of each other public-key mechanism (TOST),
their common knee being the ceiling of the shared testbed. At that knee
NIPoK serves \textbf{\LtServedRatioLo{} to \LtServedRatioHi{}} times what
password login serves at its own, depending on the Argon2id parameters
and measured with a Java Argon2id library, which a native library would
outpace by 1.6--1.8$\times$ (\S\ref{subsec:environment-setup}), and its median p99 stays below \textbf{120}~ms across the
30--60\% operating band. In this testbed, verification cost
reduced capacity only for Argon2id, where one verification costs 1.3 to
8.8 times the server CPU of a whole NIPoK journey.
Measured layer by layer (\S\ref{subsec:c7-ablation}), most of
the security work of the authorization server goes to the three signed
objects of the envelope (\textbf{\CsevEnvSignedMs}{} of \CsevSumAsMs~ms per
journey with the SunEC provider of the testbed), not to the proof. All lifecycle, failure and concurrency tests
gave the expected result, and only Password, tested at the memory and time costs of RFC~9106, fell
behind in a burst to
64~journeys/s.
The \textbf{\CeiVecTotal{}} published test vectors give the same result in
\CeiImplWord{} implementations, two of them independent of the prototype.
The FAPI~1.0 Advanced and FAPI~2.0 profiles leave user authentication to
the authorization server, so the protocol changes none of the messages
they specify (\S\ref{subsec:c8-conformance}). This follows from the text
of the profiles and is not tested here with a conformance suite; the
Ed25519 signatures of the prototype are permitted by FAPI~2.0 but not by
FAPI~1.0 Advanced.

The limits are equally explicit. The symbolic tier idealizes
cryptography, and JARM is
modeled for authenticity only, its confidentiality resting on the
IND-CCA security (indistinguishability under chosen-ciphertext
attack) of the JWE layer, whose key agreement is Elliptic Curve
Diffie--Hellman Ephemeral Static (ECDH-ES) over X25519.

NIPoK supplies one possession factor, so a
PSD2-compliant SCA deployment adds a second at wallet unlock and must
protect the key against replication (Art.~7 of the Regulatory Technical
Standards (RTS) of PSD2~\cite{rts2018}), which our software wallet,
without hardware backing, does not provide. The
envelope evaluated here covers resource-owner authentication and
account-information consent: the proof binds the PSU, the channel, the
nonce and both identities, consent is enforced through RAR at the
resource server, and the testbed exposes no payment-initiation scope,
so the transaction-level dynamic linking that PSD2
Art.~97~\cite{psd2-2015} and Art.~5 of the RTS~\cite{rts2018} require
for payments is
outside what this paper claims. The challenge already hashes a
context, so adding a hash of the pushed authorization request and,
for payments,
$H(\text{amount} \,\|\, \text{payee} \,\|\, \text{currency})$ to
$\mathsf{ctx}$, under new tags (\S\ref{subsec:nipok-protocol}), would
reuse the deployed mechanism. We expect the arguments of
\S\ref{sec:security} to apply with one further correspondence query, but
we have neither built nor verified this extension.

Custody is
delimited rather than absolute: in the design, a heap disclosure yields only
ciphertext, a full-process dump on a rooted device recovers the
witness, and an adversary that controls the client endpoint can
use the wallet in the PSU's place (\S\ref{subsec:threat-model}). The
testbed has no customer device, since the wallet runs in the headless
customer-agent, and its witness is generated outside the wallet
(\S\ref{subsec:system-impl}); the Java realization only approximates the
heap guarantee (\S\ref{subsec:nipok-protocol}).
Enrollment is assumed authentic, and so is the re-enrollment
that recovers a lost wallet; \S\ref{subsec:lifecycle} delimits the
mechanics and specifies
the operational controls on which re-enrollment depends. That assumption is
carried by people, not by cryptography. NIPoK-SE keeps this
human control point and narrows what it decides: the registration of one
public key, where a password reset issues a secret that is then usable at
every login. Sizing that procedure, and measuring how often it fires,
is work for a deployment study rather than for this paper.

Three further limits are stated in Table~\ref{tab:claims-scope} and
\S\ref{subsec:experimental-evaluation}: the resource server relies on the
gateway for the client certificate, every guarantee is void against a
quantum adversary, and all capacities are those of one shared host,
measured without wide-area delay, whose effect on latency a separate
sweep emulates.

These limits order the future work: hardware-backed custody (a trusted execution environment (TEE) or
hardware security module (HSM) realization of the wallet) to close the full-process-dump gap;
a wallet application for customer devices, with user verification
at unlock and device attestation, to evaluate the endpoint assumptions of
\S\ref{subsec:threat-model};
mechanizing the Fiat--Shamir reduction and the deterministic-nonce
instantiation to close the two un-mechanized links in the verification
chain (Remarks~\ref{rem:det-nonce} and~\ref{rem:fs-status}); and a post-quantum instantiation,
whose cost the ML-DSA-65 baseline already measures
(\FairMlDsaVerify~\textmu s and \PayloadMlDsa~B). That baseline reached
the same capacity knee as NIPoK in our testbed, suggesting that such an
instantiation need not reduce end-to-end capacity on a testbed whose
ceiling is not set by the authentication step. A multi-host deployment with an interactive consent
interface would carry the framework from a measured testbed to a
production pilot, testing whether the emulated-RTT sensitivity of
\S\ref{sec:impl_eval} carries over to real inter-site links.

\section*{Acknowledgments}
We acknowledge the support of time and facilities from Ho Chi Minh City University of Technology (HCMUT), VNU-HCM, for this study.

The first version of the manuscript was completed during the authors' visit to the Vietnam Institute for Advanced Study in Mathematics (VIASM) under an Intensive Research Collaboration Program (IRCP) grant in 2025. We would like to thank VIASM for its hospitality and financial support.

\section*{CRediT authorship contribution statement}
The authors confirm contribution to the paper as follows:
Conceptualization, Dong Bui-Huu and Khuong Nguyen-An; methodology, Dong Bui-Huu, Thang Trinh-Cao and Khuong Nguyen-An; software, Dong Bui-Huu and Thang Trinh-Cao; validation, Vinh Pham-An, Tan Le-Nhat and Khuong Nguyen-An; formal analysis, Dong Bui-Huu, Thang Trinh-Cao and Khuong Nguyen-An; investigation, Dong Bui-Huu, Thang Trinh-Cao, Vinh Pham-An, Tan Le-Nhat and Khuong Nguyen-An; resources, Dong Bui-Huu and Khuong Nguyen-An; writing (original draft), Dong Bui-Huu, Thang Trinh-Cao, Vinh Pham-An, Tan Le-Nhat and Khuong Nguyen-An; writing (review and editing), Dong Bui-Huu, Thang Trinh-Cao, Vinh Pham-An, Tan Le-Nhat and Khuong Nguyen-An; visualization, Dong Bui-Huu and Thang Trinh-Cao; supervision, Khuong Nguyen-An; project administration, Dong Bui-Huu and Khuong Nguyen-An; and funding acquisition, Khuong Nguyen-An. All authors reviewed the results and approved the final version of the manuscript.

\medskip
\noindent\textbf{Declaration of Competing Interest.} The authors declare that they have no known competing financial
interests or personal relationships that could have appeared to influence the work reported in this paper.

\medskip
\noindent\textbf{Declaration of generative AI and AI-assisted technologies
in the writing process.} During the preparation of this work the authors
used a large-language-model assistant (Anthropic Claude) in order to
improve the language and readability of the manuscript. After using this
tool, the authors reviewed and edited the content as needed and take full
responsibility for the content of the published article.

\medskip
{\raggedright\noindent\textbf{Data availability.} All artifacts are
openly archived on Zenodo under the MIT license in a software record
and a dataset record. The software record, version~3.1
(\mbox{\href{https://doi.org/10.5281/zenodo.24525751}{doi:10.5281/zenodo.24525751}})~\cite{nipok-artifact},
contains the ProVerif, CryptoVerif, and EasyCrypt developments of
\S\ref{sec:security} with the scripts that reproduce every
verification result, the implementation of NIPoK and of every
baseline, the Kubernetes manifests of the three-cluster testbed, the
JMH and k6 harnesses, the derived results and the scripts that
regenerate every plot and table of \S\ref{sec:impl_eval}, the test
vectors of \S\ref{subsec:c8-conformance} with the independent Python
implementation and the tests that run them, and an inventory of
the hardware and software versions with the limits of reproduction.
The dataset record
(\mbox{\href{https://doi.org/10.5281/zenodo.24370110}{doi:10.5281/zenodo.24370110}})
contains the raw data of every run that enters \S\ref{sec:impl_eval},
including the injected-RTT sweep. The paper map of the software record
numbers the tables and figures as in this article. The development repository is
\mbox{\href{https://github.com/buihuudong19/nipok-se-artifact}{github.com/buihuudong19/nipok-se-artifact}}.\par}

\medskip
\noindent\textbf{Supplementary material.} The supplementary
material that accompanies this article follows the order of the text. For
Sections~\ref{sec:related} to~\ref{sec:security} it contains the paragraph on
identity models and the discussion of
proof-of-possession mechanisms (Section~\SuppSecPop), the full text of three
passages of \S\ref{sec:proposed-framework} (\SuppSecProtocolText), the construction of the
fixed-base comb with its comparison against a Straus verifier
(\SuppSecComb), the definition of a $\Sigma$-protocol with the proofs of
Theorems~{\ref{thm:completeness}--\ref{thm:shvzk}}, the game sequence
behind Theorem~\ref{thm:fs-euf} and the games behind
Remark~\ref{rem:det-nonce} (\SuppSecProofs), and the STRIDE and OWASP API
Security Top~10 assessments (\SuppSecOwasp). For the evaluation it gives the
topology, inventory and
configuration of the testbed (\SuppSecTopology), the acceptance of the
measurement blocks (\SuppSecBlocks), further detail of the statistical
analysis and of the load tests (\SuppSecLoadDetail), and three microbenchmark
figures (\SuppSecMicro). It also gives the full accounts of the cost and operational
tests, with the stages of a journey (\SuppSecCostTests), and of the
conformance tests, with the protocol parameters and a deployment with two
banks (\SuppSecConformance).

\bibliographystyle{cas-model2-names}

\end{document}


\hypersetup{hypertexnames=false}

\newcommand{\Adversary}{\mathcal{A}}
\newcommand{\Simulator}{\mathsf{Sim}}
\newcommand{\Reduction}{\mathcal{R}}
\newcommand{\Customer}{\mathsf{Customer}}
\newcommand{\Bank}{\mathsf{Bank}}
\newcommand{\TPP}{\mathsf{TPP}}
\newcommand{\Prover}{\texttt{Prover}}
\newcommand{\Verifier}{\texttt{Verifier}}

\newcommand{\IDScheme}{\mathcal{ID}}
\newcommand{\NIDScheme}{\mathcal{NID}}
\newcommand{\Sig}{\mathcal{S}}

\newcommand{\pp}{\mathsf{pp}}
\newcommand{\pk}[1]{\mathsf{pk}_{#1}}
\newcommand{\sk}[1]{\mathsf{sk}_{#1}}
\newcommand{\Proof}{\pi}
\newcommand{\signature}{\sigma}
\newcommand{\accesstoken}{\mathsf{AT}}
\newcommand{\authcode}{\mathsf{AC}}
\newcommand{\com}{\mathsf{com}}
\newcommand{\ch}{\mathsf{ch}}
\newcommand{\resp}{\mathsf{resp}}

\newcommand{\algprover}{\mathsf{Prover}}
\newcommand{\algverifier}{\mathsf{Verifier}}
\newcommand{\algkeygen}{\mathsf{KeyGen}}
\newcommand{\algsign}{\mathsf{Sign}}
\newcommand{\algverify}{\mathsf{Verify}}

\newcommand{\cmdRegister}{\mathsf{Register}}
\newcommand{\cmdRegistered}{\mathsf{Registered}}
\newcommand{\cmdAuthRequest}{\mathsf{AuthRequest}}
\newcommand{\cmdProve}{\mathsf{Prove}}
\newcommand{\cmdProofVerified}{\mathsf{ProofVerified}}
\newcommand{\cmdAuthenticated}{\mathsf{CustomerAuthenticated}}
\newcommand{\cmdIssueAC}{\mathsf{IssueAC}}
\newcommand{\cmdACIssued}{\mathsf{ACIssued}}
\newcommand{\cmdACForward}{\mathsf{ACForward}}
\newcommand{\cmdACReceived}{\mathsf{ACReceived}}
\newcommand{\cmdSign}{\mathsf{Sign}}
\newcommand{\cmdACSign}{\mathsf{ACSign}}
\newcommand{\cmdSigned}{\mathsf{Signed}}
\newcommand{\cmdACSigned}{\mathsf{ACSigned}}
\newcommand{\cmdIssueAT}{\mathsf{IssueAT}}
\newcommand{\cmdATIssued}{\mathsf{ATIssued}}
\newcommand{\cmdATSign}{\mathsf{ACSign}}
\newcommand{\cmdATSigned}{\mathsf{ACSigned}}

\newcommand{\uniformly}{\xleftarrow{\$}}
\newcommand{\negl}{\mathsf{negl}}

\newcommand{\condprob}[2]{\Pr\left[\begin{array}{l}#1\end{array}\;\middle\vert\;\begin{array}{l}#2\end{array} \right]}

\newcommand{\tabitem}{~~\llap{\textbullet}~~}

\newcommand{\SuppSecPop}{S1}%
\newcommand{\SuppSecProtocolText}{S2}%
\newcommand{\SuppSecComb}{S3}%
\newcommand{\SuppSecProofs}{S4}%
\newcommand{\SuppSecOwasp}{S5}%
\newcommand{\SuppSecTopology}{S6}%
\newcommand{\SuppSecBlocks}{S7}%
\newcommand{\SuppSecLoadDetail}{S8}%
\newcommand{\SuppSecMicro}{S9}%
\newcommand{\SuppSecCostTests}{S10}%
\newcommand{\SuppSecConformance}{S11}%
\newcommand{\SuppTabComb}{S1}%
\newcommand{\SuppTabStride}{S2}%
\newcommand{\SuppTabOwasp}{S3}%
\newcommand{\SuppTabParameters}{S4}%
\newcommand{\SuppFigTopology}{S1}%
\newcommand{\SuppFigMicroCost}{S2}%
\newcommand{\SuppFigPareto}{S3}%
\newcommand{\SuppFigRadar}{S4}%
\newcommand{\SuppFigHops}{S5}%
\newcommand{\SuppFigTwoBanks}{S6}%
\newcommand{\SuppGameShvzk}{S1}%
\newcommand{\SuppGameReal}{S2}%
\newcommand{\SuppGameSim}{S3}%
\newcommand{\SuppGameFork}{S4}%
\newcommand{\ProofSize}{64\,bytes}                 %
\newcommand{\CombLookups}{64}                       %
\newcommand{\CombDoublings}{4}                      %
\newcommand{\CombTableSize}{${\approx}30$\,KB}      %

\newcommand{\VerifyLatStraus}{97.77}    %

\newcommand{\VerifyLatFBC}{68.17}       %

\newcommand{\VerifyLatGainPct}{30.3}    %

\newcommand{\VerifyThrptGainPct}{46.5}  %

\newcommand{\FbcMemOverheadPct}{11.8}   %

\newcommand{\FbcGcCountOverheadPct}{52.7} %
\newcommand{\FbcGcTimeOverheadPct}{44.0} %

\newcommand{\FairNipokKeygen}{36.2}     %
\newcommand{\FairNipokProve}{38.0}      %
\newcommand{\FairNipokVerify}{67.2}     %

\newcommand{\FairEdDsaSign}{73.9}       %
\newcommand{\FairEdDsaVerify}{68.9}     %
\newcommand{\FairSchnorrProve}{36.6}    %

\newcommand{\FairMtlsSign}{72.5}        %
\newcommand{\FairMtlsVerify}{90.1}      %

\newcommand{\FairJwtVerify}{89.8}       %
\newcommand{\FairMlDsaSign}{411.0}      %
\newcommand{\FairMlDsaVerify}{99.4}     %
\newcommand{\FairPasswordVerifyMs}{99}  %

\newcommand{\PasswordVsNipokX}{1{,}480} %
\newcommand{\PayloadNipok}{96}                     %

\newcommand{\PayloadMlDsa}{3{,}341}
\newcommand{\PayloadMlDsaRatio}{35}              %

\newcommand{\LtNipokKnee}{96}           %
\newcommand{\LtNipokThrpt}{82.6}        %
\newcommand{\LtNipokCpuMs}{11.3}        %
\newcommand{\LtNipokEff}{88.6}          %
\newcommand{\LtNipokVerifySharePct}{0.59} %
\newcommand{\LtHealthyRate}{58.0}       %

\newcommand{\LtNipokKneeServed}{87}       %
\newcommand{\LtNipokKneeServedExact}{86.6} %
\newcommand{\LtPwdKnee}{19}               %
\newcommand{\LtPwdKneeServed}{18.9}       %
\newcommand{\LtPwdOwaspKnee}{68}          %
\newcommand{\LtPwdOwaspKneeServed}{67.0}  %
\newcommand{\LtServedRatioLo}{1.2}        %
\newcommand{\LtServedRatioHi}{4.6}        %
\newcommand{\LtNipokServedLong}{83}       %
\newcommand{\LtNipokServedLongExact}{82.8} %
\newcommand{\LtCpuRatioVuLo}{4.8}         %
\newcommand{\LtCpuRatioVuHi}{30}          %
\newcommand{\LtCpuRatioEightOwasp}{1.9}   %
\newcommand{\LtCpuRatioEightLo}{9}        %
\newcommand{\LtCpuRatioEightHi}{15}       %

\newcommand{\CsevVerifyPrepUs}{65.07}     %
\newcommand{\CsevVerifyColdUs}{93.09}     %
\newcommand{\CsevCacheMissMs}{1.51}       %
\newcommand{\CsevAuthTotalUs}{66.65}      %
\newcommand{\CsevUnsealUs}{1.06}          %
\newcommand{\CsevSealedOverheadUs}{1.29}  %
\newcommand{\CsevNonceOneUs}{0.304}       %
\newcommand{\CsevNonceEightUs}{3.83}      %
\newcommand{\CsevCbUs}{0.285}             %
\newcommand{\CsevTlsEcdsaUs}{561.9}       %
\newcommand{\CsevTlsRsaRatio}{3.4}        %
\newcommand{\CsevTokenSunecUs}{393.2}     %
\newcommand{\CsevTokenSignSunecUs}{379.7} %
\newcommand{\CsevTokenConscryptUs}{16.38} %
\newcommand{\CsevAuditUs}{371.0}          %
\newcommand{\CsevAuditSignUs}{366.7}      %
\newcommand{\CsevJarmUs}{292.1}           %
\newcommand{\CsevRsVerifyUs}{375.0}       %
\newcommand{\CsevSumAsMs}{1.20}           %
\newcommand{\CsevSumRsUs}{387.6}          %
\newcommand{\CsevEnvSignedMs}{1.06}       %
\newcommand{\CsevEnvSignedPct}{88}        %
\newcommand{\CsevCpuAsMs}{9.58}           %
\newcommand{\CsevCpuGwMs}{4.00}           %
\newcommand{\CsevCpuAgentMs}{13.45}       %
\newcommand{\CsevShareAsPct}{12.5}        %
\newcommand{\CsevShareGwPct}{14.4}        %
\newcommand{\CsevShareAgentPct}{0.3}      %
\newcommand{\CsevShareAsTabEightPct}{10.6} %
\newcommand{\CsevTlsConnPerJourney}{1.02} %
\newcommand{\CsevSignTimerUs}{438.0}      %
\newcommand{\CsevJcaVerifyPrepUs}{64.2}   %
\newcommand{\CsevJcaVerifyColdUs}{91.8}   %
\newcommand{\CsevJcaGainPct}{30.0}        %
\newcommand{\CsevSessionDiff}{4--6}        %
\newcommand{\CsevJourneyNipokMs}{47.9}    %
\newcommand{\CsevGatewayNipokMs}{27.3}    %
\newcommand{\CsevOutsideNipokMs}{20.6}    %
\newcommand{\CsevAuthReqMinMs}{4.0}       %
\newcommand{\CsevAuthReqMaxMs}{4.2}       %
\newcommand{\CsevAuthReqPwdMs}{100.7}     %
\newcommand{\CsevPwdAuthSharePct}{65}     %
\newcommand{\CsevDataReqMinMs}{15.5}      %
\newcommand{\CsevDataReqMaxMs}{17.5}      %
\newcommand{\CsevVerifyShareAuthPct}{1.6} %
\newcommand{\CsevRsShareDataPct}{2.3}    %
\newcommand{\CsevBlocksMaxBelowPct}{0.7}  %
\newcommand{\CsevRegMinMs}{7.9}           %
\newcommand{\CsevRegMaxMs}{9.6}           %
\newcommand{\CsevRegPwdMs}{112.4}         %
\newcommand{\CsevFirstLoginMinS}{21.2}    %
\newcommand{\CsevFirstLoginMaxS}{21.5}
\newcommand{\CsevFirstLoginMs}{60.4}      %
\newcommand{\CsevLoginRefMs}{8.9}         %
\newcommand{\CsevRejectEarlyMinMs}{2.4}   %
\newcommand{\CsevRejectEarlyMaxMs}{5.6}
\newcommand{\CsevRejectVerifyMinMs}{7.6}  %
\newcommand{\CsevRejectVerifyMaxMs}{9.3}
\newcommand{\CsevUnlockS}{60.2}           %
\newcommand{\CsevConcFirstMs}{43.4}       %
\newcommand{\CsevBurstPreMinMs}{54}       %
\newcommand{\CsevBurstPreMaxMs}{57}
\newcommand{\CsevBurstMinMs}{99}          %
\newcommand{\CsevBurstMaxMs}{147}
\newcommand{\CsevBurstNipokMs}{147}
\newcommand{\CsevBurstPostMinMs}{54}      %
\newcommand{\CsevBurstPostMaxMs}{58}
\newcommand{\CsevBurstRunNipokMinMs}{100} %
\newcommand{\CsevBurstRunNipokMaxMs}{177}
\newcommand{\CsevBurstRunOthersMinMs}{85} %
\newcommand{\CsevBurstRunOthersMaxMs}{653}
\newcommand{\CsevBurstKneeMinPct}{67}     %
\newcommand{\CsevBurstKneeMaxPct}{70}     %
\newcommand{\CsevBurstPwdKneeX}{3.4}      %
\newcommand{\CsevPwdDropMin}{1{,}441}     %
\newcommand{\CsevPwdDropMax}{1{,}453}
\newcommand{\CsevPwdDoneMin}{156}         %
\newcommand{\CsevPwdDoneMax}{174}
\newcommand{\CsevPwdFailPct}{30}          %
\newcommand{\CsevPwdOpenMin}{304}         %
\newcommand{\CsevPwdOpenMax}{311}
\newcommand{\CsevTxMemOrigMiB}{400}       %

\newcommand{\CeiVecTotal}{45}
\newcommand{\CeiVecValid}{4}
\newcommand{\CeiVecInvalid}{31}
\newcommand{\CeiVecKeys}{10}
\newcommand{\CeiImplWord}{four}

\renewcommand{\thesection}{S\arabic{section}}
\renewcommand{\thetable}{S\arabic{table}}
\renewcommand{\thefigure}{S\arabic{figure}}
\renewcommand{\thegame}{S\arabic{game}}
\renewcommand{\thedefinition}{S\arabic{definition}}
\renewcommand{\bibnumfmt}[1]{[S#1]}
\renewcommand{\citenumfont}[1]{S#1}

\newcommand{\MainEqVerify}{2}%
\newcommand{\MainEqExtractor}{3}%
\newcommand{\MainThmCompleteness}{1}%
\newcommand{\MainThmSoundness}{2}%
\newcommand{\MainThmShvzk}{3}%
\newcommand{\MainThmFsEuf}{4}%
\newcommand{\MainThmCvBound}{5}%
\newcommand{\MainDefRel}{3}%
\newcommand{\MainRemDetNonce}{1}%
\newcommand{\MainRemFsStatus}{2}%
\newcommand{\MainRemTeeth}{3}%
\newcommand{\MainAlgSeal}{1}%
\newcommand{\MainAlgProve}{2}%
\newcommand{\MainAlgVerify}{3}%
\newcommand{\MainFigArch}{2}%
\newcommand{\MainSecDl}{3.3}%
\newcommand{\MainSecProtocol}{4.1}%
\newcommand{\MainSecArch}{4.2}%
\newcommand{\MainSecLifecycle}{4.4}%
\newcommand{\MainSecThreat}{5.1}%
\newcommand{\MainSecTierThree}{5.3}%
\newcommand{\MainSecStride}{5.6}%
\newcommand{\MainSecImpl}{6.1}%
\newcommand{\MainSecEnv}{6.2.1}%
\newcommand{\MainSecPerf}{6.2.2}%
\newcommand{\MainSecConformance}{6.2.4}%
\newcommand{\MainSecEval}{6}%
\newcommand{\MainTabClaims}{3}%
\newcommand{\MainTabStats}{7}%
\newcommand{\MainTabAblation}{8}%
\newcommand{\MainTabLifecycle}{9}%
\newcommand{\MainFigSaturation}{3}%
\newcommand{\MainFigLatency}{4}%
\newcommand{\MainFigRtt}{5}%
\newcommand{\MainFigBurst}{6}%
\newcommand{\MainTabEfficiency}{6}%
\newcommand{\MainTabConformance}{10}%
\newcommand{\MainSecRelated}{2}%
\newcommand{\MainTabRelated}{1}%
\newcommand{\MainSecNotation}{3.2}%
\newcommand{\MainSecFramework}{4}%
\newcommand{\MainSecCost}{6.2.3}%
\newcommand{\MainSecConclusion}{7}%
\newcommand{\MainSecSigma}{3.4}%
\newcommand{\MainEqFsBound}{4}%
\newcommand{\MainSecTierOne}{5.5}%
\newcommand{\MainSecSig}{3.6}%
\newcommand{\MainSecSecurity}{5}%

\let\WriteBookmarks\relax
\renewcommand{\topfraction}{0.9}
\renewcommand{\bottomfraction}{0.6}
\renewcommand{\textfraction}{0.07}
\renewcommand{\floatpagefraction}{0.75}
\renewcommand{\dbltopfraction}{0.9}
\renewcommand{\dblfloatpagefraction}{0.9}
\setcounter{totalnumber}{4}
\setcounter{dbltopnumber}{2}
\makeatletter
\def\fps@figure{t}
\makeatother
\shorttitle{Supplementary material: A Privacy-Preserving Framework Using NIPoK for End-to-End Secure Authentication in Open Banking}
\shortauthors{Dong Bui-Huu et~al.}

\title [mode = title]{
\textbf{\texorpdfstring{Supplementary material: A Privacy-Preserving Framework using Non-Interactive Proofs of Knowledge for End-to-End Secure Authentication in Open Banking}{Supplementary material: A Privacy-Preserving Framework using Non-Interactive Proofs of Knowledge for End-to-End Secure Authentication in Open Banking}}}

\author[1,2,3]{Dong Bui-Huu}
[orcid=0009-0007-6617-8505]
\ead{dong.buihuu@hcmut.edu.vn}
\ead{dongbh@hub.edu.vn}

\author[1,2]{Thang Trinh-Cao}
[orcid=0009-0009-4617-6056]
\ead{tcthang.sdh242@hcmut.edu.vn}

\affiliation[1]{organization={Faculty of Computer Science and Engineering, Ho Chi Minh City University of Technology (HCMUT)},
  addressline={268 Ly Thuong Kiet Street},
  state={Dien Hong Ward},
  city={Ho Chi Minh City},
  country={Vietnam}
}

\author[1,2]{Vinh Pham-An}
[orcid=0009-0001-0320-5306]
\ead{vinhpham@hcmut.edu.vn}

\author[4]{Tan Le-Nhat}
[orcid=0000-0001-6019-8635]
\ead{tan.le@fulbright.edu.vn}

\affiliation[2]{organization={Vietnam National University Ho Chi Minh City},
  addressline={Linh Xuan
  Ward},
  city={Ho Chi Minh City},
country={Vietnam}}

\author[1,2]{Khuong Nguyen-An}
[orcid=0000-0002-9910-6387]
\cormark[1]
\cortext[cor1]{Corresponding author}
\ead{nakhuong@hcmut.edu.vn}

\affiliation[3]{organization={Faculty of Management Information Systems, Ho Chi Minh University of Banking},
  addressline={36 Ton That Dam Street},
  state={Sai Gon Ward},
  city={Ho Chi Minh City},
  country={Vietnam}
}
\affiliation[4]{organization={Undergraduate Faculty, Fulbright University Vietnam},
  addressline={105 Ton Dat Tien Street},
  state={Tan My Ward},
  city={Ho Chi Minh City},
country={Vietnam}}

\begin{abstract}
  This file accompanies the article of the same title. It holds material
  moved out of the main text. Its sections follow the order of the main text.
  Section~\ref{supp:pop} completes the related work with identity models and
  proof-of-possession mechanisms, and Section~\ref{supp:fulltext} gives in
  full three passages of the framework section. Section~\ref{supp:comb} gives
  the fixed-base comb and its comparison with a Straus verifier.
  Section~\ref{supp:proofs} gives the definition of a $\Sigma$-protocol, the
  proofs of Theorems~\MainThmCompleteness--\MainThmShvzk{} with two notes on
  their mechanization, the game sequence behind Theorem~\MainThmFsEuf, and
  the games behind Remark~\MainRemDetNonce. Section~\ref{supp:owasp} gives
  the STRIDE and OWASP API Security Top~10 assessments.
  For the evaluation, Section~\ref{supp:topology} gives the topology, the
  inventory and the configuration of the testbed, \ref{supp:blocks} the
  acceptance of the measurement blocks, and \ref{supp:load} further detail
  of the statistical analysis and of the load tests.
  Section~\ref{supp:micro} holds three microbenchmark figures.
  Sections~\ref{supp:cost} and~\ref{supp:conformance} give the full accounts
  of the cost and operational tests, with the stages of a journey, and of
  the conformance tests, with the protocol parameters and a deployment with
  two banks. Sections, tables, figures, definitions, games and references
  of this file carry the prefix~S; numbers without the prefix refer to the
  main text, whose notation and abbreviations are used throughout.
\end{abstract}

\maketitle
\hypersetup{pdfauthor={Dong Bui-Huu, Thang Trinh-Cao, Vinh Pham-An, Tan Le-Nhat, Khuong Nguyen-An},
  pdfsubject={Journal of Network and Computer Applications, accepted for publication 23 December 2026},
  pdfkeywords={NIPoK-SE framework; End-to-End Authentication; Zero-Knowledge Proofs (ZKPs); OAuth 2.0 Authorization; Open Banking APIs Security; Privacy-Preserving Authentication}}

\section[Related work: identity models and proof-of-possession mechanisms]{\protect{}Related work: identity models and proof-of-possession mechanisms}\label{supp:pop}

This section supports \S\MainSecRelated. It holds the paragraph on
identity models, which the main text no longer carries, and completes the
paragraph on the proof-of-possession mechanisms of OAuth: these mechanisms
authenticate the OAuth client, and Table~\MainTabRelated{} states their limits
for the customer by mechanism.

\noindent
\textbf{\textit{Identity models.}}
Siloed identity management, with each institution issuing and storing its
own credentials~\cite{cameron2005laws}, drove the password reuse and
phishing exposure that Strong Customer Authentication was designed to
contain~\cite{psd2-2015}; federated login on OAuth~2.0~\cite{rfc6749}
removes the per-institution credential but concentrates trust in one
identity provider, a single point of failure and a vantage point for
cross-service tracking that has kept social login out of core banking.
Behavioral work is complementary: Wang et al.~\cite{wang2020nudge}
manage disclosure decisions in OB through nudge theory, improving
consent quality but not the strength of authentication itself.

\noindent\textbf{\textit{Proof-of-possession mechanisms.}}
FAPI~2.0
requires the authorization server to authenticate clients with
mTLS~\cite{rfc8705} or private-key JWT assertions~\cite{rfc7523} and to
bind access tokens to the client's key with mTLS or DPoP~\cite{rfc9449},
but leaves end-user authentication
unspecified~\cite{fapi2-securityprofile}; its formal analysis covers each
of these options~\cite{hosseyni2025fapi2}. When the same
mechanisms are repurposed for the customer, as in the private-key-JWT and
mTLS baselines of \S\MainSecEval{}, their limits become apparent.
A JWT assertion carries an audience, an expiry time, and an optional
identifier against reuse, but no server challenge or channel
binding~\cite{rfc7523}, so a relaying intermediary can use a captured
assertion until it expires or is first used. A DPoP proof is bound to its
request and, optionally, to a server nonce, but not to the TLS
channel~\cite{rfc9449}. Customer certificates resist relay, since the
client signs the TLS handshake, but they extend a PKI to every customer
device, and behind a TLS-terminating gateway, as in our deployment, the
authorization server relies on the gateway to forward the verified
certificate.

\section[Protocol and architecture: full text of three passages]{\protect{}Protocol and architecture: full text of three passages}\label{supp:fulltext}

This section supports \S\MainSecFramework. It gives in full two
paragraphs that the main text states in shorter form, on the lifecycle and
failure cases of the challenge (\S\MainSecProtocol) and on the controls for
enrollment and recovery (\S\MainSecLifecycle), and one sentence on the
architecture (\S\MainSecArch).

\textit{Lifecycle and failure cases of the challenge.} The challenge, valid for 60~s in our implementation, must also
survive the lifecycle and failures of a deployment. Revocation applies to
the next submission, even one answering an earlier challenge, because the
AS loads only enabled credentials after consuming $N$; rotating the PSU's
key is revocation followed by re-enrollment (\S\MainSecLifecycle{}),
and no nonce material outlives the old key, since $\kappa_v$ derives from
$x$. Rotating the gateway certificate changes $\mathit{cb}$: the
verifier's single expected value must be re-provisioned at the switch,
after which proofs bound to the old certificate fail. Concurrent
submissions of one $N$ meet at the compare-and-delete, which admits one
winner (\S\MainSecTierOne{}), and concurrent proofs cannot share a nonce,
since the derivation keeps no counter or random state. An AS crash empties
the in-memory store: outstanding challenges fail closed, and one consumed
just before the crash stays spent. Unlike a randomized prover, a wallet
restored from a snapshot cannot repeat a nonce under a new challenge, and
the store is not persisted, so no consumed entry can return (a persistent
store would have to keep consumed entries out of any restore). Finally,
the store is not tied to the browser session that fetched the login page,
so a fresh challenge can be answered from another browser session of the
same AS. Exploiting this requires an unspent proof, hence a TLS compromise
or control of the client endpoint (\S\MainSecThreat{}); binding
$N$ to its issuing session, which our implementation does not do, would
remove the case. The argument also relies on the agent taking
$\mathit{cb}$ from the TLS connection that delivered $N$, as ours does. A
wallet that accepted a challenge shown by another page and used a stored
value of $\mathit{cb}$ would answer a challenge that an adversary obtained
in its own session. The models, in which the PSU binds the endpoint it is
connected to, do not cover such a wallet.

\textit{Architecture.} The controls of the bank domain are those of
the gateway, the authorization server, the resource server and the
microsegmented core services (\S\MainSecArch). Read
together, these controls follow three tenets of NIST
SP~800-207~\cite{nist800207} inside the bank: every request is
authenticated and authorized per workload rather than by network
location, access is granted per resource and per session, and no
implicit trust follows from being inside the cluster.

\textit{Controls for enrollment and recovery.} An attacker who passes the re-verification has its own key
enrolled for the victim (\S\MainSecThreat{}). A deployment
therefore requires the following controls. (i)~Re-verification takes place
at the level of the initial identity proofing, as NIST SP~800-63B-4
requires for recovery by repeated identity proofing~\cite{nist80063b}. It
is carried out in a secure environment under the bank's responsibility or,
remotely, under SCA, as the PSD2 regulatory technical standards require
when credentials are associated with a customer~\cite{rts2018}. (ii)~The
registration token is single-use and short-lived, is issued only after
that decision, and is bound to the verified customer and to the new key.
(iii)~The previous credential and its related records are
revoked~\cite{rts2018} before the new key becomes active, and the tokens and consents
granted since the reported loss are reviewed. (iv)~Every enrollment and
recovery is notified to the addresses on record, by a mechanism
independent of the request~\cite{nist80063b} and before the new key
becomes active, so that the customer can contest a request it did not
make. (v)~Recovery requests are limited per customer, each recovery
decision needs a second operator, and the audit log is extended to
enrollment and revocation (\S\MainSecLifecycle). Our
testbed implements the enforcement primitives of \S\MainSecLifecycle{} but none
of these controls: a shared onboarding token stands in for the identity
authority, and revocation and re-enrollment are operator actions.

\section{Fixed-base comb and comparison with a Straus verifier}\label{supp:comb}

This section supports \S\MainSecProtocol, \S\MainSecImpl{} and
\S\MainSecPerf: it gives the construction of the comb and the A/B
comparison that they cite. The commitment $V=[v]B$ and the verifier's recomputation are fixed-base
multiplications, which we accelerate with a fixed-base comb
(\textsf{CombMul})~\cite{limlee1994comb,pippenger1980powers}
(\S\MainSecImpl). The table
$T_P=\mathsf{Comb}(P)=\big(T_P^{(0)},\dots,T_P^{(31)}\big)$, with
$T_P^{(i)}[j]=[\,j\cdot 16^{2i}\,]P$ for $j\in\{1,\dots,8\}$ in
affine-Niels form, takes \CombTableSize{} in the five-limb field
representation of our Java Virtual Machine (JVM) implementation and is
built once per point. $\mathsf{CombMul}(T_P,a)$ splits the scalar into 64
signed radix-16 digits, accumulates the odd-indexed digits from the table,
shifts them into place with four doublings, and accumulates the
even-indexed digits: \CombLookups{} constant-time table lookups, 64 point
additions, and \CombDoublings{} doublings per multiplication, against
${\sim}256$ doublings for a variable-base chain.

Table~\ref{tab:fbc-ab} compares the two verifier arms of
Algorithm~\MainAlgVerify{} in one A/B run of
10~forks per arm under the isolation regime of \S\MainSecEnv{}, where the baseline
evaluates $R=[s]B+[e]X$ with the library's variable-time Straus
double-scalar multiplication, the fixed-base-comb (FBC) arm with the two precomputed
fixed-base combs of Phase~A. FBC lowers mean verification latency by
\textbf{\VerifyLatGainPct}\% (\VerifyLatFBC{} vs \VerifyLatStraus~\textmu s,
95\% confidence interval 29.1--31.4\%; 29.7--30.4\% in the four sessions
on the JVM of the testbed (Temurin~24+36) whose reports are archived
with the artifact~\cite{nipok-artifact}, this run included) and raises
throughput by \VerifyThrptGainPct\% in the throughput-mode step of the
same run, against the 43.4\% that the mean latencies imply (the \VerifyLatFBC~\textmu s
measured here and the \FairNipokVerify~\textmu s of the
cross-mechanism study come from two separate sessions and are not
directly comparable; only the within-run A/B contrast is); the gain
holds across the latency distribution
(Table~\ref{tab:fbc-ab}), with FBC faster at every reported
percentile (by 32.3, 31.6 and 27.4\% at p50, p90 and p99). The operation count given above implies a reduction of this kind but not
of this size, since the comb removes doublings and adds lookups
and additions.

The cost is memory pressure rather
than CPU time: the higher throughput lifts allocation and garbage-collection (GC) activity
(Table~\ref{tab:fbc-ab}), with \FbcMemOverheadPct\% more bytes allocated
per operation, \FbcGcCountOverheadPct\% more collections and
\FbcGcTimeOverheadPct\% more collection time. The one-time comb table
(\CombTableSize{} per credential) gives this saving on every
verification, the amortization that motivates Phase~A. Extreme percentiles are
acutely sensitive to background load, so Table~\ref{tab:fbc-ab}
stops at p99, and only isolated-condition results are reported.

\begin{table}[!t]
\centering
\caption{NIPoK verification, Straus versus fixed-base comb (FBC): one
isolated A/B run (JMH, 10~forks per arm; $\pm$, 95\% confidence
interval over forks; \texttt{sample}-mode percentiles);
$^{\dagger}$~derived metrics.}
\label{tab:fbc-ab}
\footnotesize
\setlength{\tabcolsep}{3.5pt}
\begin{floatpart}
\resizebox{\columnwidth}{!}{\begin{tabular}{@{}lrrr@{}}
\toprule
Metric & Straus & FBC & $\Delta$ \\
\midrule
Mean latency (\textmu s/op) & $97.77 \pm 1.06$ & $\mathbf{68.17 \pm 0.96}$ & $-30.3\%$ \\
Throughput (ops/s) & 10{,}048 & \textbf{14{,}721} & $+46.5\%$ \\
Capacity/core$^{\dagger}$ (ops/s) & 10{,}228 & 14{,}669 & $+43.4\%$ \\
p50 / p90 (\textmu s) & 94.8 / 105.5 & 64.3 / 72.2 & $-32.3$/$-31.6\%$ \\
p99 (\textmu s) & 158.0 & 114.7 & $-27.4\%$ \\
Allocation (B/op) & 401{,}016 & 448{,}328 & $+11.8\%$ \\
Allocation rate (MB/s) & 3{,}911 & 6{,}273 & $+60.4\%$ \\
GC count / time (ms) & 912 / 878 & 1{,}393 / 1{,}264 & $+52.7$/$+44.0\%$ \\
CPU\% at 1k ops/s$^{\dagger}$ & 9.78 & 6.82 & $-30.3\%$ \\
\bottomrule
\end{tabular}
}
\end{floatpart}
\end{table}

\section[Sigma-protocols, proofs of Theorems 1 to 3, games of Theorem 4]{\protect{}Definition of a $\Sigma$-protocol, proofs of Theorems~\MainThmCompleteness--\protect\MainThmShvzk{} and games of Theorem~\MainThmFsEuf}\label{supp:proofs}

This section supports \S\MainSecSigma{} and \S\MainSecTierThree. It
recalls the definition of a $\Sigma$-protocol, gives the proofs of
Theorems~\MainThmCompleteness--\MainThmShvzk, which are stated for the
interactive protocol with the verification equation (\MainEqVerify),
and records the game sequence behind Theorem~\MainThmFsEuf{} and the games
behind Remark~\MainRemDetNonce. In
Definition~\ref{def:sigma}, as in \S\MainSecSigma, $\mathcal{R}$ is a binary
relation between statements $\mathsf{st}$ and witnesses $w$.

\begin{definition}[$\Sigma$-protocol]\label{def:sigma}
A $\Sigma$-protocol for $\mathcal{R}$ is a three-move protocol (the prover sends a
commitment $\com$; the verifier replies with a challenge $\ch \uniformly \mathbb{Z}_{\ell}$;
the prover answers with a response $\resp$) satisfying:
\begin{itemize}
  \item \textbf{Completeness.} If $(\mathsf{st},w) \in \mathcal{R}$ and both
        parties are honest, the verifier accepts with probability $1$.
  \item \textbf{Special soundness.} There is a deterministic polynomial-time
        extractor $\mathsf{Ext}$ that, from any two accepting transcripts
        $(\com, \ch_1, \resp_1)$, $(\com, \ch_2, \resp_2)$ with the same
        commitment and $\ch_1 \neq \ch_2$, computes a witness $w$ with
        $(\mathsf{st},w) \in \mathcal{R}$.
  \item \textbf{Special honest-verifier zero-knowledge (SHVZK).} There is a PPT
        simulator $\Simulator$ that, on input $(\mathsf{st}, \ch)$ alone, outputs a
        transcript $(\com, \ch, \resp)$ distributed identically to a real
        transcript with challenge $\ch$; the simulation uses no witness.
\end{itemize}
\end{definition}

\begin{proof}[Proof of Theorem~\MainThmCompleteness{} (completeness)]
  Immediate by substitution: with $s = v - e\,x \bmod \ell$ and $X=[x]B$,
  $[s]B + [e]X = [v-e\,x]B + [e\,x]B = [v]B = V$,
  so~(\MainEqVerify{}) holds.
\end{proof}

\begin{proof}[Proof of Theorem~\MainThmSoundness{} (special soundness)]
  Both transcripts accept, so by~(\MainEqVerify{})
  $V=[s_1]B+[e_1]X$ and $V=[s_2]B+[e_2]X$. Subtracting,
  \begin{align*}
    \mathcal{O} &= [s_1-s_2]B + [e_1-e_2]X \\
    \Longrightarrow\quad [s_1-s_2]B &= [e_2-e_1]X .
  \end{align*}
  Because $X\in\mathbb{G}=\langle B\rangle$, which enrollment establishes by
  construction (Algorithm~\MainAlgSeal{} publishes $X=[x]B$)
  and the registration endpoint checks
  ($[\ell]X=\mathcal{O}$, \S\MainSecDl{}), we may write $X=[x]B$ for some
  $x\in\mathbb{Z}_{\ell}$, whence $[s_1-s_2]B = [(e_2-e_1)x]B$. Since $B$ has
  prime order $\ell$, this yields the scalar identity
  $s_1-s_2 \equiv (e_2-e_1)\,x \pmod{\ell}$. As $\ell$ is prime and
  $e_1\not\equiv e_2$, the element $e_2-e_1$ is invertible in
  $\mathbb{Z}_{\ell}$, and~(\MainEqExtractor{}) follows. Finally, the
  small-order check excludes $X=\mathcal{O}$, so $x\neq 0$; the extracted
  witness therefore lies in $\mathbb{Z}_{\ell}^{*}$ and satisfies
  $(X,x)\in\mathcal{R}_{\mathrm{DL}}$ as required by
  Definition~\MainDefRel{}.
\end{proof}

\begin{proof}[Proof of Theorem~\MainThmShvzk{} (perfect SHVZK)]
  In a real execution the nonce $v$ is uniform on $\mathbb{Z}_{\ell}$; since
  $s = v - e\,x$ and translation by the constant $-e\,x$ is a bijection of
  $\mathbb{Z}_{\ell}$, the response $s$ is uniform on $\mathbb{Z}_{\ell}$, and by
  Theorem~\MainThmCompleteness{} the commitment satisfies $V=[s]B+[e]X$; that
  is, $V$ is a deterministic function of $(s,e,X)$. In the simulation $s$ is
  uniform by construction and $V$ is computed by the same function. The two
  distributions on $(V,e,s)$ therefore coincide, and the simulation is perfect;
  in particular it uses no witness.
\end{proof}

Theorem~\MainThmShvzk{} can be stated equivalently as a two-game
distinguishing experiment, close to the form in which it is
machine-checked.

\begin{game}[$\mathsf{Exp}^{\mathrm{shvzk}} = (G^{\mathrm{zk}}_{\mathrm{real}}, G^{\mathrm{zk}}_{\mathrm{ideal}})$: SHVZK distinguishing experiment]\label{game:shvzk}
  The experiment is a pair of games, a \emph{real} world
  $G^{\mathrm{zk}}_{\mathrm{real}}$ and an \emph{ideal} world
  $G^{\mathrm{zk}}_{\mathrm{ideal}}$, played by a \emph{distinguisher}
  $\mathsf{D}$, an algorithm whose task is to tell the two worlds apart.
  $\mathsf{D}$ selects $\bigl((X,x),e\bigr)$ with
  $(X,x)\in\mathcal{R}_{\mathrm{DL}}$ and $e\in\mathbb{Z}_{\ell}$. In
  $G^{\mathrm{zk}}_{\mathrm{real}}$ the challenger runs the honest prover,
  sampling $v \uniformly \mathbb{Z}_{\ell}$ and computing $V \gets [v]B$
  and $s \gets v - e\,x \bmod \ell$. In $G^{\mathrm{zk}}_{\mathrm{ideal}}$ it runs
  $\mathsf{Sim}(X,e)$ of Theorem~\MainThmShvzk{}, which uses no witness.
  $\mathsf{D}$ receives the transcript $(V,e,s)$ and outputs a bit; writing
  $G(\mathsf{D})$ for the bit $\mathsf{D}$ outputs in game $G$, perfect
  SHVZK is the identity
  \[
    \Pr\bigl[G^{\mathrm{zk}}_{\mathrm{real}}(\mathsf{D})=1\bigr]
      \;=\; \Pr\bigl[G^{\mathrm{zk}}_{\mathrm{ideal}}(\mathsf{D})=1\bigr]
  \]
  for \emph{every} (even unbounded) $\mathsf{D}$.
\end{game}

The lemma of the EasyCrypt development is an averaged form of
Game~\ref{game:shvzk}: the two games of EasyCrypt's
theory take no input, generate $(X,x)$ with $x$ uniform on
$\mathbb{Z}_{\ell}$, draw $e$ uniformly, and give a distinguisher $\mathsf{D}$ the statement
$X$ and the transcript. Theorem~\MainThmShvzk{} and Game~\ref{game:shvzk},
which fix $(X,x)$ and $e$, follow by an elementary step that is not
mechanized: every pair $(X,e)$ occurs with probability $1/\ell^{2}$ in both
games and $\mathsf{D}$ is arbitrary, so the two transcript distributions
coincide conditionally on each pair.

\emph{Game sequence for Theorem~\MainThmFsEuf.}
The proof is the classical forking argument; we record it as a short game
sequence because every hop is discharged by a theorem of \S\MainSecTierThree.

\begin{game}[$G^{\mathrm{euf}}_{\mathrm{real}}$: real forgery]\label{game:real}
  The EUF-CMA experiment for the Fiat--Shamir scheme: the challenger holds
  $x$, answers up to $q_S$ signing queries with the uniform-nonce
  prover of \S\MainSecTierThree{} (Remark~\MainRemDetNonce{} relates it to
  Algorithm~\MainAlgProve{}), and models $H$ as a random oracle
  answering $q_H$ queries. $\mathcal{A}$ wins by outputting a pair
  $\bigl(m^{*},\pi^{*}=(V^{*},s^{*})\bigr)$ that
  satisfies~(\MainEqVerify{}) with the challenge recomputed over the context
  $m^{*}$, where $m^{*}$ was never submitted for signing; write
  $\varepsilon(\mathcal{A}) = \Pr\bigl[G^{\mathrm{euf}}_{\mathrm{real}}(\mathcal{A})=1\bigr]
   = \mathsf{Adv}^{\text{\normalfont EUF-CMA}}_{\mathcal{A}}$.
\end{game}

\begin{game}[$G^{\mathrm{euf}}_{\mathrm{sim}}$: simulated signing]\label{game:sim}
  As $G^{\mathrm{euf}}_{\mathrm{real}}$ (Game~\ref{game:real}), except every
  signing query is answered by the simulator of Theorem~\MainThmShvzk{}, which draws
  $s \uniformly \mathbb{Z}_{\ell}$ and $e \uniformly \mathbb{Z}_{\ell}$, sets
  $V \gets [s]B+[e]X$, and programs the oracle, $H(\cdots\|V\|\cdots)
  \coloneqq e$. Because the simulation is \emph{perfect}
  (Theorem~\MainThmShvzk{}), the games differ only when programming collides
  with an earlier oracle query, so
  $\bigl|\Pr[G^{\mathrm{euf}}_{\mathrm{sim}}(\mathcal{A})=1] -
   \varepsilon(\mathcal{A})\bigr| \le q_S\,(q_S+q_H)/\ell$, the
  statistical loss that forms the $q_S(q_S+q_H)/\ell$ part of the additive term
  of~(\MainEqFsBound{}). The witness is no longer used anywhere.
  Write
  $\varepsilon_{\mathrm{sim}} = \Pr[G^{\mathrm{euf}}_{\mathrm{sim}}(\mathcal{A})=1]$.
\end{game}

\begin{game}[$G^{\mathrm{euf}}_{\mathrm{fork}}$: forking and extraction]\label{game:fork}
  Run the adversary of $G^{\mathrm{euf}}_{\mathrm{sim}}$
  (Game~\ref{game:sim}) to a forgery, rewind it to the $H$-query
  that fixed the challenge of the forgery, and
  re-run it with a fresh oracle answer. By the forking
  lemma~\cite{bellare2006forking} this produces two accepting transcripts
  $(V,e_1,s_1)$ and $(V,e_2,s_2)$ with $e_1 \neq e_2$, with probability at
  least $\bigl(\varepsilon_{\mathrm{sim}}-q_H/\ell\bigr)^{2}/q_H$
  when $\varepsilon_{\mathrm{sim}} \ge q_H/\ell$; the
  extractor~(\MainEqExtractor{}) of Theorem~\MainThmSoundness{} then returns
  $x$, whence
  $\mathsf{Adv}^{\mathrm{DL}}_{\mathcal{B}} \;\ge\;
   \bigl(\mbox{$\varepsilon_{\mathrm{sim}}$} - q_H/\ell\bigr)^{2}/q_H$.
\end{game}

\noindent Solving the inequality of Game~\ref{game:fork} for
$\varepsilon_{\mathrm{sim}}$ and adding the loss of
Game~\ref{game:sim} yields~(\MainEqFsBound{}); when
$\varepsilon_{\mathrm{sim}} < q_H/\ell$ the bound holds without the
reduction.

\emph{Tightness.} Remark~\MainRemFsStatus{} evaluates the bound
numerically. The square-root loss in~(\MainEqFsBound{}) is
  inherent to rewinding-based proofs and is the reason such reductions are termed
  non-tight; tighter alternatives require an idealized model in addition to the random
  oracle, such as the algebraic group model~\cite{fkl2018agm}, or assumptions stronger than the
  discrete logarithm; we adopt neither, nor interactive assumptions such as the
  one-more discrete logarithm~\cite{bnps2003omdl}.

\emph{Sign convention.}
The EasyCrypt development follows the textbook convention
$z = r + e\,w$ with verification $[z]B = V + [e]X$, whereas
\S\MainSecProtocol{} specifies $s = v - e\,x$ with
verification~(\MainEqVerify). The two are the same protocol under the
relabeling $e \mapsto -e$, since substituting $-e$ for the challenge in the
EasyCrypt scheme gives $V=[z]B-[-e]X=[z]B+[e]X$ and $z = r+(-e)\,x = r-e\,x$,
recovering~(\MainEqVerify). Negation is a bijection of $\mathbb{Z}_{\ell}$
and $e$ is a random-oracle output, so the relabeling preserves the challenge
distribution and every statement transfers verbatim; the extractor maps to
(\MainEqExtractor) accordingly.

\emph{Derived nonce: the games behind Remark~\MainRemDetNonce.}
The oracle $H$ is a random function onto $\mathbb{Z}_{\ell}$. The encoding
of \S\MainSecNotation{} is injective and the first fields of the three
kinds of input have different lengths (\S\MainSecProtocol), so
$H_{\kappa}$, $H_{v}$, and the challenge hash are three independent random
oracles. Let $q_{\kappa}$, $q_{v}$, and $q_{c}$ be the numbers of queries
that the adversary $\mathcal{A}$ makes to them, with
$q_{\kappa}+q_{v}+q_{c} \le q_H$. The adversary receives $X$ and obtains
proofs on at most $q_S$ contexts of its choice. Let $E_1$ be the event that
$\mathcal{A}$ queries $H_{\kappa}$ on $x$, and $E_2$ the event that it
queries $H_{v}$ on an input $\kappa \,\|\, \mathsf{ctx}'$ in which $\kappa$ is
the nonce key.

In the game $G_0$ the proofs are those of
Algorithm~\MainAlgProve. In $G_1$ the nonce of a context is the value
$F(\mathsf{ctx})$ of a random function $F$ onto $\mathbb{Z}_{\ell}$ that is
independent of the oracles, and the nonce key is a uniform scalar that
serves only to define $E_2$. In $G_0$ the nonce key $H_{\kappa}(x)$ is
uniform until $E_1$ occurs, and until $E_2$ occurs $\mathcal{A}$ has
queried $H_{v}$ on none of the inputs $\kappa_v \,\|\, \mathsf{ctx}$, which
differ for different contexts; the nonces are then the values of a random
function of the context that is independent of the view. Hence $G_0$ and
$G_1$ proceed identically until $E_1$ or $E_2$ occurs, and $G_1$ is the
uniform-nonce scheme of Theorem~\MainThmFsEuf{} in which a repeated context
returns the same proof. In $G_2$ a new context is answered as in
Game~\ref{game:sim}, with $s$ and $e$ uniform,
$V = [s]B+[e]X$, and the oracle programmed to $e$ at
$B \,\|\, V \,\|\, \mathsf{ctx}$; the proof is stored, and a repeated
context returns it. By Theorem~\MainThmShvzk, $G_1$ and $G_2$ proceed
identically unless a point to be programmed is already defined, an event
that we write $C$. The commitment $V$ is uniform on $\mathbb{G}$ and
independent of the earlier view, and the points programmed for other
contexts differ from the new one, so each new context meets a defined
point with probability at most $q_{c}/\ell$, and
$\Pr[C] \le q_S\,q_{c}/\ell$.

The game $G_2$ does not use $x$. The algorithm $\mathcal{B}'$ of
Remark~\MainRemDetNonce{} receives $X$, runs $G_2$ with $\mathcal{A}$, and
tests each query $x'$ to $H_{\kappa}$ by $[x']B = X$, so the probability
of $E_1$ in $G_2$ is $\mathsf{Adv}^{\mathrm{DL}}_{\mathcal{B}'}$. The
probability of $E_2$ in $G_2$ is at most $q_{v}/\ell$, since the nonce key
is independent of everything else in that game. The three games coincide
until the first of $E_1$, $E_2$, and $C$ occurs. This first occurrence
therefore has the same probability $\delta$ in each of them, and
$\delta \le \mathsf{Adv}^{\mathrm{DL}}_{\mathcal{B}'} + (q_{v} + q_S\,q_{c})/\ell$,
which is at most
$\mathsf{Adv}^{\mathrm{DL}}_{\mathcal{B}'} + (q_H + q_S(q_S+q_H))/\ell$.

Two statements follow. First, the probabilities of any event
defined on the view of $\mathcal{A}$ differ by at most $\delta$ between
$G_0$ and $G_2$, which is the simulation statement of
Remark~\MainRemDetNonce. Second, $\mathcal{A}$ forges in $G_0$ with at most
the probability with which it forges in $G_1$, plus $\delta$. The latter
is the forgery probability of the adversary $\mathcal{A}'$ of the remark
against the uniform-nonce scheme: $\mathcal{A}'$ answers $H_{\kappa}$ and
$H_{v}$ itself, forwards each new context to its signing oracle, and
stores the answer, so a context that $\mathcal{A}$ never submitted is one
that $\mathcal{A}'$ never submitted. This is the inequality of
Remark~\MainRemDetNonce, whose additive term is larger than the argument
requires. The argument is for one key and a prover that executes
Algorithm~\MainAlgProve{} without fault. If SHA-512 is modeled as a random
function onto 512-bit strings and reduced modulo $\ell$ afterwards, each
oracle value is at statistical distance $r(\ell-r)/(2^{512}\ell) < 2^{-262}$
from uniform, where $r = 2^{512} \bmod \ell$, which adds less than
$(q_H + 2q_S + 2)\,2^{-262}$ to the bounds above.

\section{STRIDE and OWASP API Security Top 10}\label{supp:owasp}

This section supports \S\MainSecStride: Tables~\ref{tab:stride}
and~\ref{tab:owasp} give the two assessments that it summarizes; they are
structured arguments, not proofs (Table~\MainTabClaims). Table~\ref{tab:stride} applies
STRIDE~\cite{kohnfelder1999stride,microsoft-stride} to the trust boundaries
of Figure~\MainFigArch, recording for each category the control
applied to it and the tier or mechanism that substantiates the claim
(in the layer column, \emph{NIPoK core} denotes the proof system itself, as
distinct from the three envelope layers of \S\MainSecArch).
Table~\ref{tab:owasp} gives the second mapping risk by risk.
API1:2023 is addressed by
the consent binding that queries A5/A6 verify on the model, whose non-vacuity
Remark~\MainRemTeeth{} establishes; API2:2023 is addressed for
credential storage and replay,
since NIPoK-SE stores no password and no reusable customer credential,
authentication being a fresh, single-use, channel-bound proof
(Theorem~\MainThmCvBound{}) throttled by the AS's lockout and rate
limits. We claim nothing for API6--API10:
inventory management, misconfiguration, and unsafe third-party consumption
are operational disciplines of a deployment, not properties a protocol
design can discharge.

\begin{table*}[!t]
  \centering
  \caption{Consolidated STRIDE threat assessment: category, envelope layer,
    control applied, and supporting evidence.}
  \label{tab:stride}
  \small
  \setlength{\tabcolsep}{4pt}
  \begin{tabularx}{\textwidth}{@{}>{\raggedright\arraybackslash}p{1.75cm}>{\raggedright\arraybackslash}p{2.05cm}>{\raggedright\arraybackslash}p{4.1cm}X@{}}
    \toprule
    \textbf{Category} & \textbf{Envelope layer} & \textbf{Control} & \textbf{Basis (evidence)} \\
    \midrule
    Spoofing & NIPoK core; back-channel & NIPoK proof $\pi$ (PSU); mTLS client certificate (TPP); JARM response signature (AS) &
      Unforgeability of the non-interactive proof (Theorems~\MainThmSoundness{} and~\MainThmFsEuf; Remarks~\MainRemDetNonce{} and~\MainRemFsStatus) reduces impersonation without $x$ to the discrete-logarithm problem, with a loss;
      ProVerif~A1 binds acceptance to the enrolled key; A3 authenticates the issuing AS.
      These results assume an authentic enrollment and an uncompromised client endpoint (\S\MainSecThreat); the controls behind the former are given in \S\MainSecLifecycle. \\
    \addlinespace
    Tampering & Front-channel; client custody & PAR~\cite{rfc9126}; JARM (JSON Web Signature, JWS)~\cite{jarm}; signed access tokens; AEAD-sealed wallet &
      ProVerif~A3: a modified code fails signature verification; the RS checks the token signature, which no query exercises;
      PAR removes the user-agent from the integrity-critical path; a modified
      blob $\bar{x}$ fails tag verification at unsealing
      (Algorithm~\MainAlgProve). \\
    \addlinespace
    Repudiation & NIPoK core; back-channel & Authentication outcome recorded in the hash-chained audit trail &
      Without $x$, a valid $\pi$ is producible only with the probability that bound~(\MainEqFsBound{}), with the further loss of Remark~\MainRemDetNonce{}, allows (Theorems~\MainThmSoundness{} and~\MainThmFsEuf; Remarks~\MainRemDetNonce{} and~\MainRemFsStatus), and Fiat--Shamir proofs are publicly verifiable, so a deployment that logs $\mathsf{ctx}$ and $\pi$ can show them to a third party. Our implementation logs the outcome, a prefix of the nonce, and the length of $\mathit{cb}$, not the proof (argued from unforgeability; not separately formalized in any tier). \\
    \addlinespace
    Information disclosure & NIPoK core; client custody & Proof simulatable without $x$; sealed wallet; data minimization; TLS~1.3 on every channel &
      Perfect SHVZK of the interactive protocol (Theorem~\MainThmShvzk) and the simulation of Game~\ref{game:sim} in the programmable ROM (not mechanized; Remark~\MainRemDetNonce{} for the derived nonce) support that $\pi$ gives an adversary without $x$ nothing it can use to recover $x$, under the DL assumption;
      ProVerif~S1 and the artifact's custody models~\cite{nipok-artifact} cover custody and its boundary. \\
    \addlinespace
    Denial of service & NIPoK core; service mesh & Server nonce; rate limiting at AS and RS &
      Verification costs two fixed-base multiplications (\S\MainSecEval);
      no per-request asymmetric handshake beyond TLS. Issuing a nonce is
      itself a state-creating request, so the store's TTL and the AS rate
      limit together bound its size. Lockout is not such a control: it is per username, so a third party can keep a customer locked out by submitting invalid proofs. As the witness cannot be guessed, a deployment should throttle by source and keep per-user lockout short. \\
    \addlinespace
    Elevation of privilege & Back-channel; mesh; data &
      Certificate-bound tokens~\cite{rfc8705}; RAR~\cite{rfc9396}; least-privilege scope; microsegmentation &
      The protection of certificate-bound tokens is that of RFC~8705, whose check the model contains but no query exercises; ProVerif~A4 establishes that a served token was issued by the AS, and A5/A6 the consent binding (Remark~\MainRemTeeth). \\
    \bottomrule
  \end{tabularx}
  \vspace{-1.5em}
\end{table*}

\begin{table}[!t]
  \centering
  \caption{NIPoK-SE against the OWASP API Security Top 10
    (2023)~\cite{owasp2023api}; API6--API10 concern operational practice
    outside the protocol's scope.}
  \label{tab:owasp}
  \small
  \setlength{\tabcolsep}{3pt}
  \begin{tabularx}{\columnwidth}{@{}>{\raggedright\arraybackslash}p{2.15cm}X>{\raggedright\arraybackslash}p{1.60cm}@{}}
    \toprule
    \textbf{Risk (2023)} & \textbf{How NIPoK-SE addresses it} & \textbf{Evidence} \\
    \midrule
    API1: broken object-level authorization &
      Consent (RAR) binding enforced at the RS, at customer and account
      granularity; removing the check reinstates the attack trace. &
      A5/A6; Remark~\MainRemTeeth{} \\
    \addlinespace
    API2: broken authentication &
      No password and no reusable customer credential is stored at the bank;
      authentication is a fresh, single-use, channel-bound proof, throttled
      by AS lockout and rate limits. &
      A1; Theorem~\MainThmCvBound{} \\
    \addlinespace
    API3: object property level authorization &
      RAR fine-grained consent and data minimization limit which properties
      of an object a TPP can obtain. &
      A5/A6 \\
    \addlinespace
    API4: unrestricted resource consumption &
      Constant two-multiplication verification cost; one-time nonce store;
      rate limiting at AS, RS, and mesh. &
      \S\MainSecEval{} \\
    \addlinespace
    API5: broken function-level authorization &
      Least-privilege scopes on microsegmented services; certificate-bound
      tokens confine each caller to its function. &
      RFC 8705; A4 \\
    \bottomrule
  \end{tabularx}
\end{table}

\section[Testbed: topology, inventory and configuration]{\protect{}Testbed: topology, inventory and configuration}\label{supp:topology}

This section supports \S\MainSecImpl{} and \S\MainSecEnv:
Figure~\ref{fig:impl-topology} draws the deployment that they describe, and
the paragraphs below give the addresses, the inventory and the
configuration that were moved from them.

\newsavebox{\impltopofigbox}
\begin{figure}[pos=!htb]
  \centering
  \sbox{\impltopofigbox}{\resizebox{\columnwidth}{!}{\begin{tikzpicture}[x=1mm, y=1mm,
  font=\footnotesize,
  >={Stealth[length=2.2mm,width=1.8mm]},
  fgtag/.append style={font=\scriptsize\bfseries},
  fglab/.append style={font=\scriptsize},
  endpt/.style={fglab, align=right, inner sep=2.5pt},
]
\def\fgD{\,\scalebox{1.5}{$\cdot$}\,}

\node[fgband, draw=fgClient, fill=fgClient!8, anchor=north west,
      minimum width=80mm, minimum height=24.5mm] (clientband) at (0,0) {};
\node[fgtag, fill=fgClient!85!black, anchor=north west] at (clientband.north west)
  {CUSTOMER CLUSTER};
\node[endpt, anchor=north east] at (clientband.north east)
  {NodePort 30090 \fgD 192.168.67.0/24\\[-2pt]\mbox{4\,GiB cap} \fgD CPU shared};
\node[fgcard, draw=fgClient, anchor=north, text width=74mm] (agent) at (40,-8)
  {\textbf{customer-agent}: OAuth~2.0 front channel \fgD psu-auth-spi};
\node[fgaccentbox, anchor=north, text width=75mm] (wallet) at (40,-16)
  {Sealed wallet $\mathcal{W}$:
   \normalfont\color{fgInk} $\bar{x}$ on-heap \fgD KEK off-heap \fgD zeroize};

\node[fgband, draw=fgTpp, fill=fgTpp!8, anchor=north west,
      minimum width=72mm, minimum height=32mm] (tppband) at (8,-30.5) {};
\node[fgtag, fill=fgTpp!85!black, anchor=north west] at (tppband.north west)
  {TPP CLUSTER};
\node[endpt, anchor=north east] at (tppband.north east)
  {NodePort 30081 @ 192.168.58.2\\[-2pt]3\,GiB cap \fgD CPU shared};
\node[fgcard, draw=fgTpp, anchor=north, text width=64mm] (tpp) at (44,-38.5)
  {\textbf{tpp-service}: PAR + PKCE \fgD JARM (JWE/X25519, JWS/EdDSA)};
\node[fgcard, draw=fgTpp, anchor=north, text width=64mm] (vault) at (44,-51.5)
  {\textbf{Vault} (Transit + PKI): TPP key never enters the pod};
\draw[fgdflow] (tpp.south) -- node[fglab, right=2pt] {remote sign} (vault.north);

\node[fgband, draw=fgBank, fill=fgBank!5, anchor=north west,
      minimum width=80mm, minimum height=57mm] (bankband) at (0,-70.5) {};
\node[fgtag, fill=fgBank!85!black, anchor=north west] at (bankband.north west)
  {BANK CLUSTER};
\node[endpt, anchor=north east] at (bankband.north east)
  {NodePort 30443 @ 192.168.49.2\\[-2pt]11\,GiB cap \fgD CPU shared};
\node[fgcard, draw=fgBank, anchor=north, text width=74mm] (gw) at (40,-78.5)
  {\textbf{istio-ingressgateway}: TLS 1.3 \fgD
   $\mathit{cb}=\mathrm{SHA}\mbox{-}256(\mathrm{DER}(\text{leaf}))$ \fgD XFCC sanitize};
\node[fgband, draw=fgGrey, densely dashed, fill=white, anchor=north,
      minimum width=76mm, minimum height=32mm] (mesh) at (40,-93.5) {};
\node[fglab, anchor=north, text=fgGrey] at (mesh.north)
  {\textsc{strict} mTLS \fgD SPIFFE workload identity};
\node[fgcard, draw=fgBank, anchor=north, text width=31mm] (as) at (21.5,-98.5)
  {\textbf{auth-server} (AS)\\[1pt]
   \scriptsize\textcolor{fgAccent!75!black}{\textbf{NipokEngine.verify (FBC)}}\\[-1pt]
   \scriptsize PAR \fgD PKCE \fgD JARM \fgD consent + RAR};
\node[fgcard, draw=fgBank, anchor=north, text width=31mm] (rs) at (58.5,-98.5)
  {\textbf{aggregators} (RS)\\[1pt]
   \scriptsize cert-bound \texttt{cnf} \fgD RAR $\subseteq$ consent\\[-1pt]
   \scriptsize BOLA guard \fgD rate limit};
\node[fgcard, draw=fgBank, anchor=north, text width=68mm] (core) at (40,-115)
  {\scriptsize core services \fgD PostgreSQL \fgD MongoDB \fgD MySQL \fgD SQL Server};
\draw[fgflow] (gw.south) -- (mesh.north);

\draw[fgflow, rounded corners=1.5pt]
  (1.2,-24.5) -- (1.2,-67) -- (30,-67) -- (30,-78.5);
\node[fglab, anchor=west] at (6,-27.5) {front-channel TLS 1.3};
\draw[fgflow] (43,-61.5) -- ($(gw.north)+(3,0)$);
\node[fglab, anchor=east] at (42,-64.8) {back-channel mTLS};
\end{tikzpicture}
}}%
  \ifdim\dimexpr\ht\impltopofigbox+\dp\impltopofigbox\relax>0.82\textheight
    \resizebox{!}{0.82\textheight}{\usebox{\impltopofigbox}}%
  \else
    \usebox{\impltopofigbox}%
  \fi
  \caption{Implementation topology of the NIPoK-SE testbed: three isolated
minikube clusters, one per trust domain, on a single Windows
Subsystem for Linux~2 (WSL2) host, with
per-cluster memory caps and container-level CPU limits on nodes whose own
CPU is uncapped and shared, bridge-to-bridge routing
to per-cluster NodePorts. Cross-cluster traffic runs at host-bridge
speed; wide-area delay enters only through the injected-RTT sweep of
\S\MainSecPerf{}.}
\label{fig:impl-topology}
\end{figure}
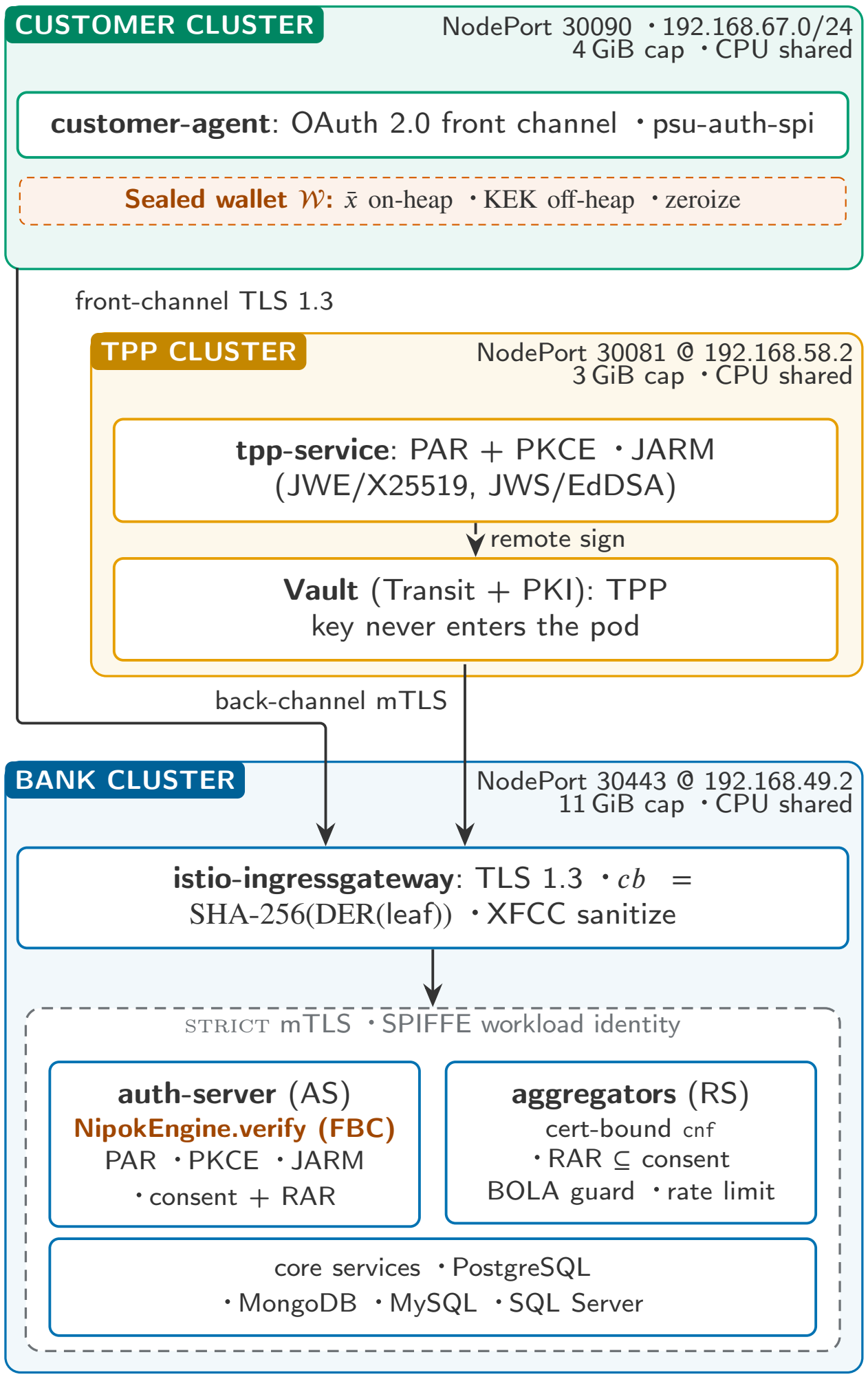

\textit{Network.} The
clusters sit on separate Docker bridge networks; cross-domain traffic is
host-routed between these bridges to each cluster's NodePort (bank
\texttt{192.168.49.2:30443}, TPP \texttt{192.168.58.2:30081}), while
per-cluster loopback aliases (\texttt{127.0.0.1--3}) expose the same
endpoints to host-side tooling such as the load generator.

\textit{Hardware and software.} The
workstation is a laptop with 32\,GB of memory, running Windows~11
(build 26300) on mains power under the high-performance power plan,
with the WSL2 kernel 6.6.87.2, Docker~29.3.1 and Istio~1.24.2.

\textit{Containers and counters.} The authorization-server container
has 4~CPUs and 3\,GiB of memory as both request and limit, with the Java
heap fixed at 1{,}280\,MiB (\S\MainSecEnv). Its Istio sidecar, limited to 2~CPUs with a
10-millicore request, places the pod in the Burstable rather than the
Guaranteed quality-of-service class. The customer-agent has a 4-CPU
limit, a 2-CPU
request, 2\,GiB of memory and a 512\,MiB heap. Memory is capped per
cluster node (11\,GiB bank, 3\,GiB TPP, 4\,GiB customer), node CPU is
not capped, and swap is disabled. The per-client rate limits of the
authorization server remain enabled but are set far above the offered
load, since every load-test journey comes from the single customer-agent.
The CPU time of every container, of
each cluster's namespace and of the WSL2 virtual machine is read from
kernel counters (cgroups and /proc/stat) before and after each run, and
Windows logs processor time and clock frequency throughout.

\textit{Services.} The \textit{tpp-service} implements PAR, PKCE,
and JARM response processing, and holds its client signing key in Vault
(Transit and PKI engines) rather than in the service pod. Behind the gateway, the authorization server hosts the
fixed-base-comb NIPoK verifier, and the resource services enforce
certificate-bound token confirmation and consent-scoped RAR under
\textsc{strict} mutual TLS with Secure Production Identity Framework
for Everyone (SPIFFE) workload identities. The authorization server (Spring
Authorization Server~1.5.0) keeps authorization records in an indexed,
thread-safe in-memory store of up to 10{,}000 entries instead of the
library's default in-memory service, which is intended for development
and testing. It regenerates any PAR request Uniform Resource Identifier (URI)
that the library would fail to parse.

\textit{Baseline mechanisms.} NIPoK, instantiated as a Schnorr-style non-interactive proof of
knowledge in the sense of RFC~8235~\cite{rfc8235}, is compared against
six PSU-authentication baselines, chosen so that each comparison
answers a distinct question rather than enlarging the table.
\textbf{Password} login against a peppered Argon2id
digest~\cite{rfc9106} is the incumbent that NIPoK is designed to
replace; it is measured without the second factor that SCA
adds. \textbf{mTLS-PSU} (TLS~1.3 client-certificate authentication
of the customer-agent with Ed25519
certificates~\cite{rfc8705,rfc8410}, terminated at the bank ingress)
and \textbf{Private-Key-JWT} (an EdDSA-signed
assertion~\cite{rfc7523} with audience, expiry, and single-use
\texttt{jti} claims) are the standards-track public-key mechanisms an
Open Banking deployment would otherwise adopt, and thus fix the bar
that any new mechanism must meet. \textbf{Pure-EdDSA}, a detached
Ed25519 signature~\cite{rfc8032} over the server-issued challenge
mirroring NIPoK's message layout, is the closest conventional
signature over the same curve, so the difference between the two
is the cost of the proof-of-knowledge formulation relative to a signature that is
itself a Fiat--Shamir Schnorr scheme (\S\MainSecSig{}). The
models of \S\MainSecSecurity{} do not distinguish the two. \textbf{Schnorr-IZK}, the interactive
zero-knowledge (IZK) three-pass identification
protocol~\cite{schnorr1991efficient},
differs from NIPoK only in interactivity and thus isolates the cost of
the Fiat--Shamir transform (one hash against one extra round trip plus
server-side session state). Finally, \textbf{ML-DSA-65}, a
module-lattice signature per Federal Information Processing
Standard (FIPS)~204~\cite{fips204} at NIST security
category~3 (the built-in implementation of the Java Development
Kit (JDK)~24), bounds the cost of an
eventual post-quantum migration, serving as context rather than a like-for-like rival. All
six are implemented behind the same provider interface and exercised
through the identical authorization journey, so runs differ in nothing
but the authentication step itself.

\textit{Password baseline.} The parameters $m$, $t$ and $p$ of
Argon2id are discussed in \S\MainSecEnv. Passwords are pre-hashed with a
32-byte server-side pepper (the hash-based message authentication
code $\mathrm{HMAC\text{-}SHA256}$, held in a
Kubernetes secret and never stored with the digest) and processed by
Argon2id (Bouncy Castle~1.79, version~0x13) with $m = 64$\,MiB,
$t = 3$, $p = 1$, a 16-byte per-user random salt, and a 32-byte output
in the Password Hashing Competition (PHC) string format.

\section[Acceptance of the measurement blocks]{\protect{}Acceptance of the measurement blocks}\label{supp:blocks}

\begin{textpart}
This section gives the limits and the history behind the block acceptance
of \S\MainSecEnv. A block was accepted only if no testbed fault occurred
during a measured run and if, for every mechanism, three machine
conditions held. The Windows load outside the
WSL2 virtual machine was at most 2.5~cores. The processor clock
frequency, which Windows reports as a percentage of the nominal
frequency, was at most 3~percentage points below the lowest value
observed in blocks~1 and 3--5. The server-side time per request of two
reference services in the bank mesh was at most 5\% above the highest
value observed in those blocks. The
first limit is a fixed number; the other two were set from blocks~1 and
3--5, the four accepted blocks that ran first, which therefore pass them
by construction.

Eleven runs gave the six accepted blocks: one run each for blocks~1
and 3--5, three for block~2 and four for block~6. Two of the five
replaced runs ended in a testbed fault. In the first run of block~2, the
authorization server stopped serving at the step of 8~journeys/s of the
Password ladder, where 6 of 91 journeys succeeded, and then restarted;
Password's knee in that run came out at 7~journeys/s, against 19--20 in
the accepted blocks, while the machine conditions held for all eight
configurations. Keeping that run would therefore have favored NIPoK. In
the first run of block~6, the container of the transaction service
exceeded its memory limit of \CsevTxMemOrigMiB~MiB and was killed after
15~h~41~min of continuous running; every later journey failed, and the
block stopped part-way. The other three replaced runs did not meet the
machine conditions. In the second run of block~2, the clock frequency was
below its limit for two configurations (Schnorr-IZK and ML-DSA-65), and
the container of the customer aggregator was also killed for lack of
memory. In the second run of block~6, only one configuration of eight met
the conditions: the Windows load outside WSL2 reached 2.5 to 4.1~cores,
the clock frequency was low, and both reference services exceeded their
5\% limit. In the third run of block~6, three configurations
(Schnorr-IZK, NIPoK and ML-DSA-65) failed, mainly on the clock
frequency. In each case the cause lay in the configuration of the host
or of a container, not in the code of a compared mechanism. The
campaign log of the dataset record (\texttt{benchmark-R1-C6/MANIFEST.txt})
lists these five runs with the six accepted ones. Their data are not
archived, and they enter no table or figure.

Before this campaign, a first start on 12 and 13~November was abandoned.
In its first run of block~1, the customer agent, then limited to
1~GiB of memory, was killed twice for lack of memory when the Password
ladder reached 768 virtual users, and 1,621 of 3,189 journeys failed.
The limit of the agent was then raised to 2~GiB and that of the customer
node to 4~GiB. Two further runs of block~1 were not used: the first was
set aside when the images of the authorization server and of the agent
were rebuilt for the conformance tests of this revision, and the second
stopped part-way. The campaign was then restarted from the
microbenchmarks, and its log begins at that restart; the data of the
first start are not archived. In the campaign itself the agent had
2~GiB in all six blocks and in the WAN session, and the container of the
agent was not restarted within any configuration of a block. Within the six accepted
blocks, one run was repeated because of load outside the clusters
(Section~\ref{supp:load}), in block~1.

In
each of blocks~1, 5 and~6, Kubernetes restarted the authorization-server
container once between two Password runs (during the knee refinement,
after the warm-up, and between the two runs at 100\% of the knee,
respectively); the
harness waited for the server to recover before the next run, and no
restart occurred during a measured run.
\end{textpart}

\textit{Order within a block.} The order within a block follows
a $6\times6$ Williams design~\cite{williams1949experimental} over the six
units other than mTLS-PSU, the two Password configurations run back to
back counting as one: each unit occupies every position once and directly follows every
other unit once. mTLS-PSU, which changes the Istio configuration, always
runs last, so its contrasts with the other mechanisms include any effect
of that position, as do those of Password (OWASP parameters), which
always follows Password.

\section[Statistical analysis and load tests: further detail]{\protect{}Statistical analysis and load tests: further detail}\label{supp:load}

This section supports \S\MainSecEnv{} and \S\MainSecPerf{} with
passages moved from them.

\begin{textpart}
\textit{Statistical analysis.} With six blocks per group, the smallest
attainable $p_U$ is 0.0022, or 0.015 after adjustment. The equivalence margins of \S\MainSecEnv{} are our
choice and are symmetric on the log scale: the ratio must lie between
$1/1.05$ and $1.05$, or between $1/1.10$ and $1.10$. The tests treat the
two groups of six blocks as independent samples and do not use the
pairing by block; the artifact also gives the signed-rank test paired by
block.
\end{textpart}

\textit{Warm-up.} Each mechanism is measured after a 90-s warm-up at
16~journeys/s. That rate is below the password knee of 19--20. However,
the password baseline starts cold and serves only about 5 of the
16~journeys/s offered, so it is the only mechanism that is saturated
during its warm-up. Its ladder still returns that knee, so the warm-up
does not set the result.

\textit{Between runs.} Between runs the harness waits, for at
most 600~s, until the authorization server has used less than 0.5~cores
over 3~s and a probe journey completes within 5~s. A run during which
other processes in the virtual machine, outside the clusters and k6,
kept more than 2.5~cores busy is repeated, at most twice; this happened
once in the six accepted blocks.

\textit{Workload.} Every simulated PSU is bound to
the same customer record, so all mechanisms retrieve the identical data
set, and the script draws no randomized request parameter, so the
workload is deterministic and no seed governs it.

\textit{Ceiling of the testbed.} In
the bank mesh the server-side time per journey grows from 25--28~ms at
4--32 offered journeys/s to 376--423~ms at the ceiling (86--89 achieved),
yet this accounts for only 13--27\% of the rise in journey latency, and
the rest lies outside the service calls that Istio records.

\textit{Wide-area sweep.} The sweep of \S\MainSecPerf{} offers a fixed
8~journeys/s to every mechanism. The
fixed rate is what keeps the sweep interpretable: rates calibrated at
60\% of the zero-delay knees drive the system into saturation as delay
grows, where queueing rather than propagation sets the latency, whereas at
8~journeys/s every run completes 473--481 journeys against 480
scheduled, across all 28 operating points ($3\times60$~s each).

\section{Three microbenchmark figures}\label{supp:micro}

\begin{figure}[pos=!htb]
\centering
\begin{floatpart}
\includegraphics[width=\linewidth]{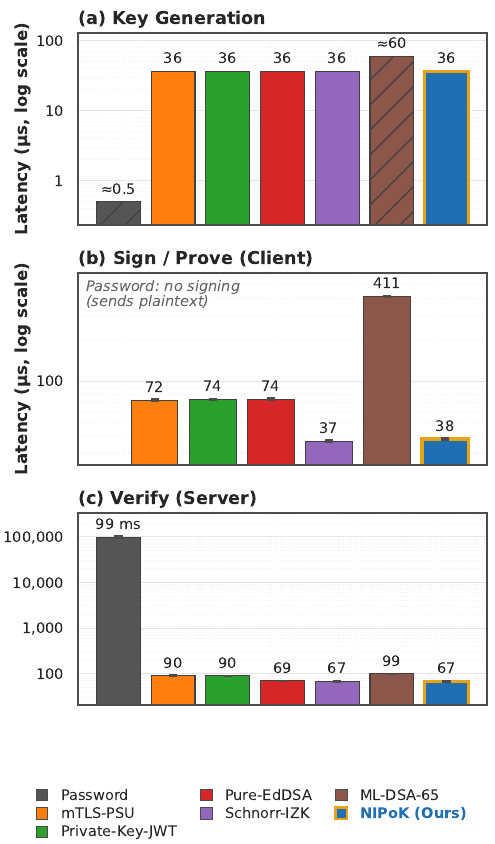}
\end{floatpart}
\caption[Per-operation CPU cost of the seven PSU-authentication
mechanisms]{Per-operation CPU cost of the seven PSU-authentication
mechanisms; whiskers in panels~(b) and~(c) are
95\% confidence intervals across forks (one JVM per fork), often hidden by the bar
outline. In panel~(a), the five elliptic-curve bars take the measured cost of one fixed-base
multiplication (the Schnorr-IZK commitment), which key generation $X=[x]B$ performs; the
hatched ML-DSA-65 and Password bars (marked~$\approx$) are estimates; Password's is the salt draw, and
enrolling a password costs a further Argon2id evaluation.}
\label{fig:micro-cost}
\end{figure}

\begin{figure*}[pos=!t]
\centering
\begin{floatpart}
\includegraphics[width=\linewidth]{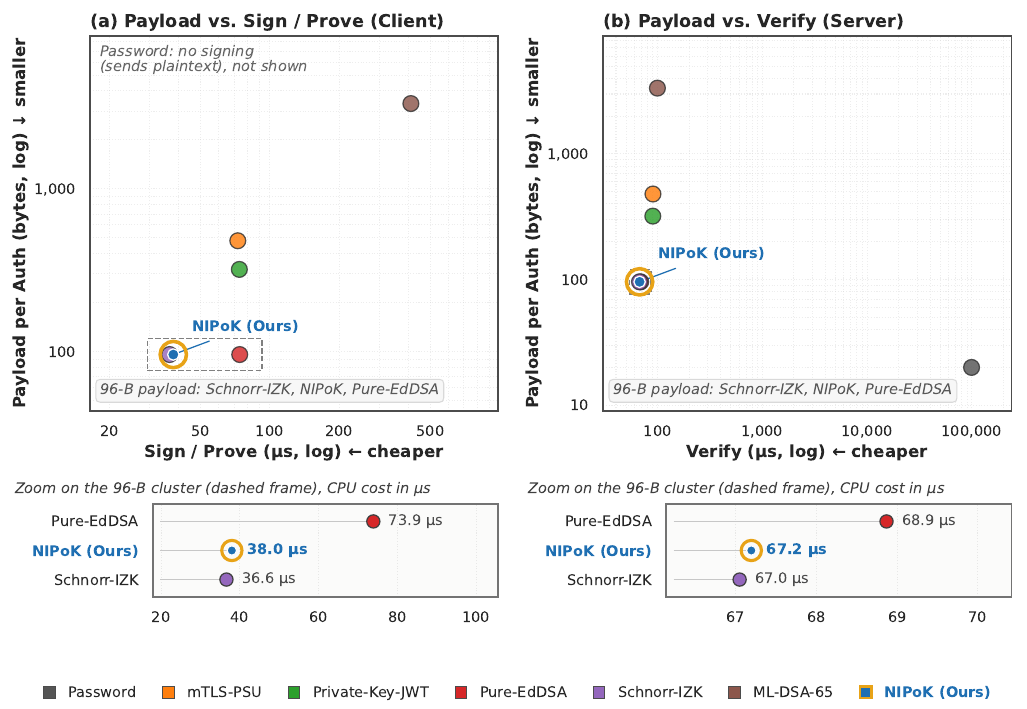}
\end{floatpart}
\caption{Payload versus CPU per authentication (log axes; lower left is
optimal). The three mechanisms with a 96-B payload (NIPoK, Schnorr-IZK,
Pure-EdDSA) have the smallest payload of the public-key schemes and, in
panel~(b), the lowest verification cost. In panel~(a) Pure-EdDSA costs
about as much to sign as mTLS-PSU and Private-Key-JWT; that plane compares
implementations (\S\MainSecPerf). Password sends no signature (omitted from the client plane).}
\label{fig:micro-pareto}
\end{figure*}

\begin{figure}[pos=!htb]
\centering
\begin{floatpart}
\includegraphics[width=\linewidth]{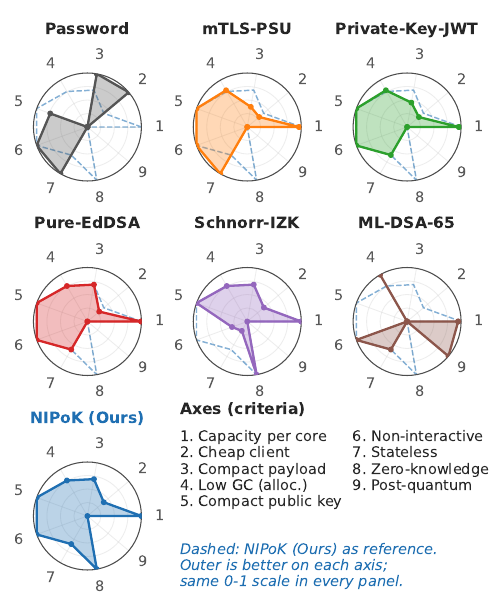}
\end{floatpart}
\caption[Per-scheme profile over nine criteria]{Per-scheme profile over nine criteria, normalized to $[0,1]$;
outward is better \emph{on each axis}, dashed outline marks NIPoK. The
five quantitative axes (verification cost, client cost, payload,
allocation or garbage-collection (GC) pressure $=$ JMH
\texttt{gc.alloc.rate.norm} of the verify path,
public-key size) are log-min-max scaled from the measured benchmarks;
the four qualitative axes (round trips, server state, zero-knowledge,
post-quantum) follow a fixed rule over protocol properties, not a
per-scheme assignment, so no axis is scored by hand and the enclosed
area follows from the measurements and the axis order alone. The
zero-knowledge axis is 1 for the two mechanisms specified as proofs of
knowledge and 0 for the others; it establishes no difference in security
between NIPoK and Pure-EdDSA (\S\MainSecRelated).}
\label{fig:micro-radar}
\end{figure}

This section supports \S\MainSecPerf:
Figures~{\ref{fig:micro-cost}--\ref{fig:micro-radar}} illustrate its
cross-mechanism study
(Table~\MainTabEfficiency). Figure~\ref{fig:micro-cost} gives the cost of
each operation on a logarithmic axis, and the payloads and costs that
Figure~\ref{fig:micro-pareto} plots are those given there.
Figure~\ref{fig:micro-radar} folds in the qualitative properties that
motivated NIPoK in the first place. It is read axis by axis, the
enclosed area being an artifact of the axis ordering. NIPoK is
strong on non-interactivity, per-core capacity, and payload compactness,
and so is Pure-EdDSA. The axis labeled zero-knowledge is 1 for NIPoK and
Schnorr-IZK, which are specified as proofs of knowledge, and 0 for the
other five mechanisms. It records this specification and establishes no
difference in security: an Ed25519 signature is itself a Fiat--Shamir
Schnorr scheme (\S\MainSecSig), and our analysis does not separate NIPoK
from an Ed25519 signature over the same context (\S\MainSecRelated). The
concessions of NIPoK are equally visible: the empty post-quantum axis, a
client cost trivially above Password's, and a bounded nonce store
that keeps it below a fully stateless assertion.

Two passages complete the microbenchmark discussion of
\S\MainSecPerf: the first concerns the cost of proving, the second the
payloads that Figure~\ref{fig:micro-pareto} plots.
Proving costs
\FairNipokProve~\textmu s against
\FairMtlsSign--\FairEdDsaSign~\textmu s for the Ed25519 signature-based
clients, inclusive of the two extra hash
evaluations that derive its nonce deterministically
(\S\MainSecFramework{}). That ordering is an artifact of the
comb, not of the protocols: by operation count an Ed25519 signature (one
fixed-base multiplication and two hashes) is the cheaper computation, so
an equalized client would close most of the gap, and the figure to carry
forward is that proving is affordable on the customer device rather than
that it is cheaper than signing.

Figure~\ref{fig:micro-pareto} sets the CPU cost of each mechanism
against its payload. At \PayloadNipok~B per authentication and 32-B
public keys, NIPoK lies on the Pareto frontier of both the client and
the server plane among the non-interactive mechanisms. On the
server plane it shares the frontier with Pure-EdDSA, whose payload is the
same and whose verification cost is equivalent (\S\MainSecPerf), and the
client plane compares implementations. The other non-interactive
public-key schemes are worse on at
least one axis (Private-Key-JWT and mTLS-PSU carry 320~B and 480~B with
their protocol envelopes), with ML-DSA-65's \PayloadMlDsa-B payload,
${\approx}\mathbf{\PayloadMlDsaRatio}\times$ larger, the visible cost of its post-quantum security. The one mechanism that undercuts
NIPoK is the interactive Schnorr-IZK, which matches its
\PayloadNipok-B payload, verifies within 5\% of it, and proves
about 4\% faster on the client, where NIPoK also computes its
deterministic nonce derivation. That primitive-level saving
does not carry over to the system: driven through the identical
authorization journey, Schnorr-IZK costs 10\% more server CPU per
journey and one extra round trip, as the load test of \S\MainSecPerf{}
quantifies. Payloads follow one rule (signature or
proof plus the 32-byte nonce, no public key on the wire; the JWT and
mTLS figures additionally carry their protocol envelopes), which is
conservative toward ML-DSA-65: counting the public keys of both schemes
(5{,}293~B against 128~B) would widen the gap to $41\times$. Password is the deliberate outlier:
Argon2id concentrates \FairPasswordVerifyMs~ms of memory-hard
work per login on the bank, which NIPoK undercuts by a factor of about
\PasswordVsNipokX{}, and of about 210 at the OWASP floor, while
also eliminating the credential database that
this work protects.

\section[Cost breakdown and operational tests: full account]{\protect{}Cost breakdown and operational tests: full account}\label{supp:cost}

\begin{figure}[pos=!htb]
\centering
\begin{floatpart}
\includegraphics[width=\linewidth]{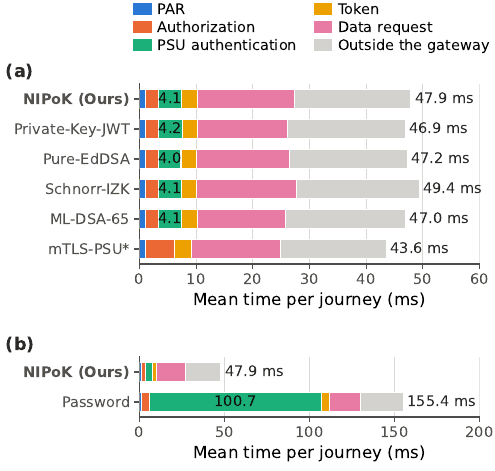}
\end{floatpart}
\caption[Stages of a journey]{Mean journey time at 8~journeys/s, split into the
requests at the bank's gateway by stage and the remainder outside it;
bar labels give the PSU authentication stage (ms). (a)~Six public-key
mechanisms; (b)~NIPoK and Password. $^{*}$\,No separate authentication
stage.}
\label{fig:c7-hops}
\vspace{-1.5em}
\end{figure}

This section supports \S\MainSecCost{} with the full account of its
tests. The main text keeps Tables~\MainTabAblation{} and~\MainTabLifecycle,
Figure~\MainFigBurst{} and one paragraph of results for each test;
Figure~\ref{fig:c7-hops} and the paragraph on the stages of a journey are
given only here.

\begin{textpart}
\paragraph{Cost of each security operation.} We measure each layer on its
own rather than remove it, which is a weaker test than an ablation by
removal, since a journey without, say, its channel
binding or audit record would no longer run the protocol of
\S\MainSecFramework{}. Table~\MainTabAblation{} gives JMH
means (settings of \S\MainSecEnv{}, but 5~forks) for the
deployed cryptographic module and the envelope libraries of the
authorization server, configured as on the testbed: Conscrypt, a
provider built on BoringSSL, computes SHA-512 when the server verifies a
proof, the channel binding hashes the certificate of the testbed
gateway, and SunEC, the elliptic-curve provider of the JDK, signs the
EdDSA tokens. The TLS rows give the CPU time of the gateway's Envoy
proxy per full, server-authenticated handshake in a separate load test
(one 8-s run, 24 workers); $n$ counts executions per journey, from the
requests logged at the gateway and the code of the services.

Proof verification is a small part of these costs. The authorization
server verifies a proof in \textbf{\CsevVerifyPrepUs}~\textmu s with the
precomputed key (\CsevVerifyColdUs~\textmu s without it). The call
\texttt{authenticate()}, which also decodes the payload and consumes the
nonce but excludes the database and the audit record, takes
\CsevAuthTotalUs~\textmu s. A key is precomputed only when it is new or
has been evicted from the cache, which takes \CsevCacheMissMs~ms.
Since Table~\MainTabAblation{} comes from a later JMH session with the
providers of the authorization server, we also measured in that session
the default Java Cryptography Architecture (JCA) provider of
Table~\MainTabEfficiency{} and Table~\ref{tab:fbc-ab}:
\CsevJcaVerifyPrepUs~\textmu s with a precomputed key and
\CsevJcaVerifyColdUs~\textmu s without, \CsevSessionDiff\% below those
tables, and precomputation saves \CsevJcaGainPct\%
(\VerifyLatGainPct\% in Table~\ref{tab:fbc-ab}). On the client,
unsealing takes \CsevUnsealUs~\textmu s, proving with the sealed wallet
costs \CsevSealedOverheadUs~\textmu s more than with the resident one
(Welch interval), and the channel binding takes \CsevCbUs~\textmu s; on
the server, a nonce is issued and consumed in \CsevNonceOneUs~\textmu s,
or \CsevNonceEightUs~\textmu s when eight threads share the store.

The envelope costs more. Its three signed objects, the access token
(\CsevTokenSunecUs~\textmu s), the audit record (\CsevAuditUs~\textmu s)
and the JARM response (\CsevJarmUs~\textmu s), take \textbf{\CsevEnvSignedMs}~ms
of the \CsevSumAsMs~ms that the authorization server spends on the
marked operations of a journey (\textbf{\CsevEnvSignedPct}\%), and the resource
server verifies the token in \CsevRsVerifyUs~\textmu s. Most of this is
SunEC signing (\CsevTokenSignSunecUs~\textmu s for the token,
\CsevAuditSignUs~\textmu s for the audit record; inside the running
server a token signature averages \CsevSignTimerUs~\textmu s), whereas
Conscrypt builds and signs the token in \CsevTokenConscryptUs~\textmu s:
the envelope's cost depends more on the signature provider than on the
protocol. At the gateway, a full handshake costs Envoy
\CsevTlsEcdsaUs~\textmu s with the ECDSA P-256 certificate of the
testbed, and \CsevTlsRsaRatio{} times as much with RSA-3072.

These \CsevSumAsMs~ms amount to \CsevShareAsPct\% of the \CsevCpuAsMs~ms of CPU
that the authorization server used per NIPoK journey at 8~journeys/s
(median of the three stage runs below; 9.6--14.3\% over the three runs) and \CsevShareAsTabEightPct\% of the
\LtNipokCpuMs~ms of Table~\MainTabEfficiency{}. The TLS connections,
\CsevTlsConnPerJourney{} per journey, each counted as a full handshake, take
\CsevShareGwPct\% of the gateway's \CsevCpuGwMs~ms, and the customer-agent's
operations \CsevShareAgentPct\% of its \CsevCpuAgentMs~ms (its side of
the handshake is not measured); the rest of their CPU is not decomposed.

\paragraph{Stages of a journey.} In three runs per mechanism at
8~journeys/s (about 1{,}440 journeys per mechanism), the gateway's access
log, enabled for these runs, times every request at the bank's ingress
in whole milliseconds (Figure~\ref{fig:c7-hops}). Of NIPoK's mean journey of
\CsevJourneyNipokMs~ms, \CsevGatewayNipokMs~ms are spent in requests at
the gateway and \CsevOutsideNipokMs~ms outside it (customer-agent, TPP,
connection set-up and the network between clusters, not measured
separately). The PSU authentication stage takes
\CsevAuthReqMinMs--\CsevAuthReqMaxMs~ms for the five public-key mechanisms
that have one (two requests for Schnorr-IZK; mTLS-PSU authenticates in
the TLS handshake and within the authorization request) and
\CsevAuthReqPwdMs~ms, \CsevPwdAuthSharePct\% of the journey, for
Password. The longest stage of the public-key mechanisms is the
data request (\CsevDataReqMinMs--\CsevDataReqMaxMs~ms). Proof verification
is thus about \textbf{\CsevVerifyShareAuthPct}\% of NIPoK's authentication stage,
and the token checks of the resource server (\CsevSumRsUs~\textmu s)
about \CsevRsShareDataPct\% of the data request, a comparison of orders
of magnitude only. These runs agree with the load test: every mean
journey lies within, or at most \CsevBlocksMaxBelowPct\% below, its range
at the 8-journeys/s steps of the six blocks.
\end{textpart}

\begin{textpart}
\paragraph{Registration, key lifecycle, failures, and concurrency.} A
probe client sends each request of Table~\MainTabLifecycle{} through
the gateway, checks the response and, for a failed NIPoK request, reads
from the log of the authorization server the stage that rejected it;
every test gave the expected result. Registering a public key takes
\CsevRegMinMs--\CsevRegMaxMs~ms (median) for the six public-key mechanisms
and \CsevRegPwdMs~ms for Password, which computes an Argon2id digest;
requests without a valid onboarding token or with an invalid key are
refused. The prototype has no rotation endpoint, so a key is rotated by the
operator procedure of \S\MainSecLifecycle{} (revocation, then
deletion of the old record), ten times: a second registration is
refused while the old key is active, the revoked key is refused even
with a challenge issued before the revocation, the uniqueness constraint
refuses the new key until the revoked record is deleted, and only the
new key logs in afterward. The same steps re-enroll a PSU who has lost
the key, which is recovery of the credential. Recovery of the service is
tested by restarting the authorization server. In each of three restarts, the first valid login succeeds at
the first attempt \CsevFirstLoginMinS--\CsevFirstLoginMaxS~s after the
pod of the authorization server is deleted and takes
\CsevFirstLoginMs~ms against \CsevLoginRefMs~ms in steady state, and
challenges issued before the restart are refused whether or not they had
been used, as \S\MainSecProtocol{} expects.

Each of the ten failure classes is rejected at the stage meant to catch
it, in \CsevRejectEarlyMinMs--\CsevRejectEarlyMaxMs~ms before verification
and \CsevRejectVerifyMinMs--\CsevRejectVerifyMaxMs~ms at it: malformed
payloads at decoding; replayed, unknown and expired nonces at the nonce
store; forged responses and proofs bound to another channel, verifier or
PSU at verification. After five
failures, a valid login is refused until the 60-s lockout ends, here
after \CsevUnlockS~s. One proof submitted from four sessions at once is
accepted exactly once in each of 20~rounds, the single winner that
compare-and-delete admits, and 32 PSUs logging in from 16 threads all
succeed, with a median of \CsevConcFirstMs~ms against \CsevLoginRefMs~ms
one at a time.

\paragraph{Bursty traffic.} The profiles of
\S\MainSecEnv{} are stationary, so
Figure~\MainFigBurst{} adds a burst under the open arrival model of
the wide-area sweep: 8~journeys/s for 60~s, 64 for 30~s and 8 again for
90~s, three times per mechanism. The base rate, that of the sweep and of
the stage runs, is below every knee; 64~journeys/s is the highest ladder
step below the knees of the six public-key mechanisms
(\CsevBurstKneeMinPct--\CsevBurstKneeMaxPct\% of them) and
\CsevBurstPwdKneeX{} times the knee of Password. These six completed every
scheduled journey without an error: their p99 rose from
\CsevBurstPreMinMs--\CsevBurstPreMaxMs~ms to
\CsevBurstMinMs--\CsevBurstMaxMs~ms during the burst and returned to
\CsevBurstPostMinMs--\CsevBurstPostMaxMs~ms after it. In every run, the
p99 of the first 5-s interval after the burst was already within
1.2~times its level before the burst. NIPoK's median during the burst is the highest
(\CsevBurstNipokMs~ms), but its three runs
(\CsevBurstRunNipokMinMs--\CsevBurstRunNipokMaxMs~ms) lie within the
spread of the other five
(\CsevBurstRunOthersMinMs--\CsevBurstRunOthersMaxMs~ms), so the burst does
not rank them. Password fell behind: in each run, k6 had no free virtual
user for \CsevPwdDropMin--\CsevPwdDropMax{} of the 1{,}920 journeys
scheduled in the burst, completed \CsevPwdDoneMin--\CsevPwdDoneMax{}
(about \CsevPwdFailPct\% with an error, median) and left
\CsevPwdOpenMin--\CsevPwdOpenMax{} running when it stopped the phase.
Figure~\MainFigBurst{}(b) covers only successful journeys, so
Password's burst latency is a lower bound (k6 abandons a request after
60~s), and Password had not recovered 90~s later. For this test, the
memory limit of the transaction service, which the data request
reaches, was raised from \CsevTxMemOrigMiB~MiB to 1~GiB without changing
its Java heap.
\end{textpart}

\section[Conformance tests and interoperability: full account]{\protect{}Conformance tests and interoperability: full account}\label{supp:conformance}

\begin{figure}[pos=!htb]
  \centering
  \begin{floatpart}
  \resizebox{\linewidth}{!}{\begin{tikzpicture}[x=1mm, y=1mm,
  font=\footnotesize,
  >={Stealth[length=2.0mm,width=1.6mm]},
  fgtag/.append style={font=\scriptsize\bfseries},
  fglab/.append style={font=\scriptsize},
  card/.style={fgcard, draw=fgBank, inner sep=1.4pt, font=\scriptsize, text width=32mm},
]
\def\fgD{\,\scalebox{1.5}{$\cdot$}\,}

\node[fgband, draw=fgClient, fill=fgClient!8, anchor=north west,
      minimum width=80mm, minimum height=18mm] (cust) at (0,0) {};
\node[fgtag, fill=fgClient!85!black, anchor=north west] at (cust.north west) {CUSTOMER};
\node[fgcard, draw=fgClient, anchor=north, text width=74mm, inner sep=1.6pt, font=\scriptsize] (agent) at (40,-5)
  {\textbf{customer-agent}: $\mathrm{id}_P$ and $\mathrm{id}_V$ per bank, set at enrollment \fgD
   $\mathit{cb}$ from the certificate it receives};
\node[fgaccentbox, anchor=north, text width=74mm, inner sep=1.6pt] (wallet) at (40,-11.6)
  {Sealed wallet $\mathcal{W}$:
   \normalfont\color{fgInk} $x_A$ (Bank~A) \fgD $x_B$ (Bank~B): one key per bank};

\foreach \B/\x in {A/0, B/44.5} {
  \node[fgband, draw=fgBank, fill=fgBank!5, anchor=north west,
        minimum width=35.5mm, minimum height=29mm] (bank\B) at (\x,-31) {};
  \node[fgtag, fill=fgBank!85!black, anchor=north west] at (bank\B.north west) {BANK \B};
  \node[card, anchor=north] (gw\B) at (\x+17.75,-35.4)
    {\textbf{gateway}: certificate$_\B$ $\to$ $\mathit{cb}_\B$};
  \node[card, anchor=north] (reg\B) at (\x+17.75,-50.6)
    {\textbf{registration}: canonical $X$,\\ $[8]X\neq\mathcal{O}$, $[\ell]X=\mathcal{O}$};
}
\node[card, anchor=north] (asA) at (17.75,-41.6)
  {\textbf{AS}: $\mathrm{id}_V$ = issuer of A\\ nonce store A \fgD verifies $\pi$};
\node[card, anchor=north] (asB) at (62.25,-41.6)
  {\textbf{AS}: $\mathrm{id}_V$ = issuer of B\\ rejects $\pi_A$: $X$, $\mathit{cb}$, $\mathrm{id}_V$ differ};

\node[fgband, draw=fgTpp, fill=fgTpp!8, anchor=north west,
      minimum width=80mm, minimum height=8.5mm] (tpp) at (0,-72) {};
\node[fgtag, fill=fgTpp!85!black, anchor=north west] at (tpp.north west) {TPP};
\node[fglab, anchor=west, align=left, text width=68mm] at (9.5,-76.25)
  {no NIPoK parameter: PAR, JARM, mTLS client authentication and
   certificate-bound tokens unchanged};

\draw[fgflow] (5,-18) -- (5,-31);
\node[fgnum, fill=fgClient!85!black] at (5,-22.4) {1};
\node[fglab, anchor=west, align=left] at (6.9,-22.4) {$X_A$ +\\[-1pt] onboarding token};
\draw[fgflow, densely dashed] (75,-18) -- (75,-31);
\node[fgnum, fill=fgClient!85!black] at (75,-22.4) {1};
\node[fglab, anchor=east] at (73.1,-22.4) {$X_B$};
\draw[<->, line width=0.8pt, fgAccent] (30.5,-18) -- (30.5,-31);
\node[fgnum, fill=fgAccent] at (30.5,-26.6) {2};
\node[fglab, anchor=west, align=left] at (32.4,-26.6)
  {$N_A$, then $\pi_A$ bound to\\[-1pt] $(X_A,\mathrm{id}_P,N_A,\mathit{cb}_A,\mathrm{id}_V^{A})$};
\coordinate (fwdA) at (asA.east);
\coordinate (fwdB) at ($(asB.west |- asA.east)+(-1.75,0)$);   %
\node[circle, draw=fgAccent!75!black, line width=0.7pt, fill=white, minimum size=2.5mm, inner sep=0pt] (stop) at (fwdB) {};
\draw[fgflow, shorten >=0.15mm] (fwdA) -- (stop.west);
\draw[line width=0.75pt, fgAccent!75!black] ($(stop.center)+(-0.62,-0.62)$) -- ($(stop.center)+(0.62,0.62)$)
                                          ($(stop.center)+(-0.62,0.62)$) -- ($(stop.center)+(0.62,-0.62)$);
\node[fgnum, fill=fgInk] at ($(fwdA)!0.42!(fwdB)+(0,3.0)$) {3};
\foreach \x in {17.75, 62.25} {
  \draw[fgflow] (\x,-72) -- (\x,-60);
  \node[fgnum, fill=fgTpp!85!black] at (\x,-67.2) {4};
}
\end{tikzpicture}
}%
  \end{floatpart}
  \caption[Deployment with two banks]{Two banks served by one customer-agent
  (guidance; the testbed has one bank): (1)~one key per bank, registered behind the
  onboarding token and checked as in \S\MainSecDl{}; (2)~login at Bank~A;
  (3)~the same proof fails at Bank~B, where $X$, $\mathit{cb}$ and $\mathrm{id}_V$
  differ (IV28--IV31); (4)~TPP messages unchanged.}
  \label{fig:c8-deployment}
\end{figure}
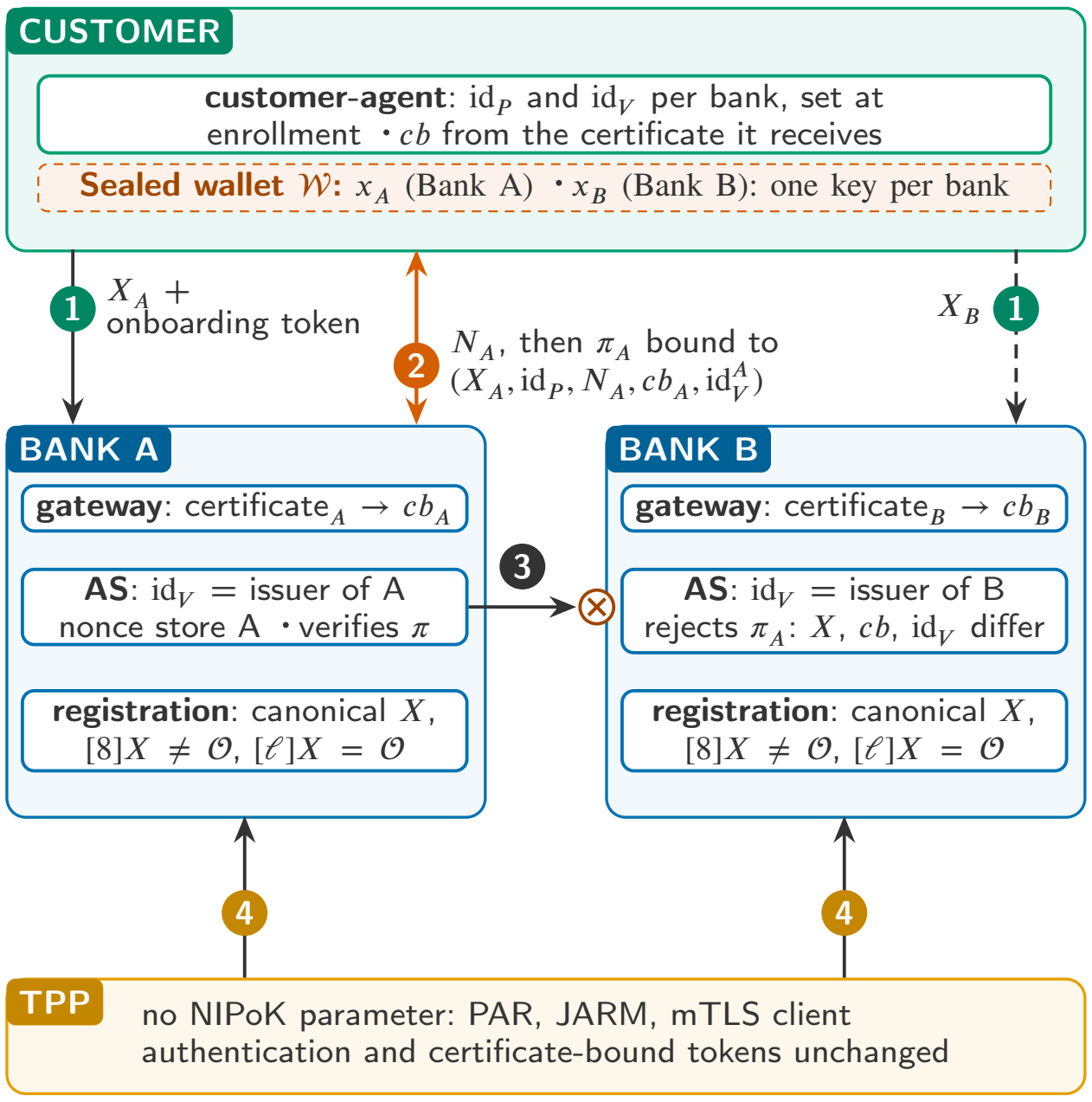

This section supports \S\MainSecConformance{} with its full account.
The main text keeps Table~\MainTabConformance{} and one paragraph for each
of the four topics; Table~\ref{tab:c8-parameters} and
Figure~\ref{fig:c8-deployment} are given only here.

\begin{textpart}
\paragraph{Test vectors.} We publish \textbf{\CeiVecTotal{}} test vectors for the
encoding, challenge and verification rules of \S\MainSecNotation{}
and Algorithms~\MainAlgProve{}--\MainAlgVerify{},
grouped in Table~\MainTabConformance{} by the cases a deployment has
to handle: \CeiVecValid{} valid proofs with every intermediate value (the
nonce $v$, $V$, $e$, $s$ and the 96-byte payload), \CeiVecInvalid{}
invalid proofs and \CeiVecKeys{} public keys for registration. Each
invalid vector and each rejected key names the stage that must reject
it. Every vector gives the expected result at that stage in
\CeiImplWord{} implementations: the Java module of the prototype with
each of its two curve backends (elisabeth and libsodium), a Python
implementation written from the specification using only its standard
library, and a check on libsodium through PyNaCl. The 23 vectors added
in this revision were generated with the Python implementation and
checked by the other three. Replay, expiry,
concurrent submission and restart depend on the verifier's state, so
they are scenarios tested through the gateway
(Table~\MainTabLifecycle{}; last column of
Table~\MainTabConformance{}).

Two decoding rules make the result independent of the curve library. A
response is accepted only if $0 \le s < \ell$, before any state changes
(\S\MainSecDl{}). Without this rule, a valid proof has up to 15
further encodings $s+k\ell$, and IV15 ($k=15$) satisfies the verification
equation in a library that reduces $s$ modulo $\ell$ but not in
libsodium, which ignores the top bit of a scalar. A public key is
accepted only as the canonical encoding of a point of order $\ell$, the
set that libsodium accepts; KV04, a point of mixed order, and KV05, a
non-canonical encoding, both decompress in elisabeth.

\paragraph{Provisioning and registration.} The customer-agent of the
testbed receives its witness as described in \S\MainSecImpl{},
and the enrollment script registers $X$ with \texttt{POST /psu/register}
behind the shared onboarding token. The endpoint stores $X$ only after
the checks above and answers 400 for a key that fails them, 403 without
a valid token and 409 while the PSU holds an active key for the method
(Table~\MainTabLifecycle{}). A deployment would add the controls of
\S\MainSecLifecycle{} and could require a NIPoK proof over a
registration nonce, so that the bank knows the agent holds $x$ before
$X$ becomes active; the prototype does not.

\paragraph{Shared parameters.} The suite and the wire format
(Table~\ref{tab:c8-parameters}) are fixed by the protocol, so
banks need only agree on its version; the nonce, its lifetime and the
lockout stay inside each authorization server, since the agent only
returns $N$. The identifier $\mathrm{id}_V$ is set by each bank and
reaches the agent at enrollment; a deployment should use the issuer
identifier of its authorization server~\cite{rfc8414}. The agent
computes $\mathit{cb}$ from the certificate it receives, and the server
holds the value of its gateway: one in the prototype, one per
certificate when several gateways serve the bank or a certificate is
rotated. Either binding alone stops a proof
forwarded to another bank (IV29, IV30); if both banks turned channel
binding off and kept the default $\mathrm{id}_V$, a proof relayed
between them would pass for a PSU with the same key and username at
both. A deployment should therefore keep channel binding on at the agent
and the server and give each bank its own $\mathrm{id}_V$, and the agent
should hold one key per bank (Figure~\ref{fig:c8-deployment}), which also keeps two banks from linking a
PSU by its key. A TPP needs no NIPoK parameter: PAR, JARM, its client
authentication and its certificate-bound tokens are unchanged.
\end{textpart}

Figure~\ref{fig:c8-deployment} illustrates this guidance; the vectors
IV28--IV31 are those of Table~\MainTabConformance.

\begin{table*}[!t]
\centering
\caption[Protocol parameters]{Protocol parameters of a bank and the customer-agents of its
PSUs: value in the prototype, who sets it and how it reaches the other
side, and the stage that rejects a login when the two sides differ
(-:~nothing to agree on).}
\label{tab:c8-parameters}
\footnotesize
\setlength{\tabcolsep}{4pt}
\begin{floatpart}
\centering
\begin{tabular}{@{}>{\raggedright\arraybackslash}p{0.09\textwidth}>{\raggedright\arraybackslash}p{0.5\textwidth}>{\raggedright\arraybackslash}p{0.22\textwidth}>{\raggedright\arraybackslash}p{0.13\textwidth}@{}}
\toprule
Parameter & Value in the prototype & Set by; reaches the other side & Rejected at if they differ \\
\midrule
Suite & edwards25519 subgroup $\mathbb{G}$; SHA-512 over 4-byte length-prefixed fields in a fixed order; untagged challenge & protocol version & verification \\
Wire format & base64url without padding of $N \| V \| s$ (96~bytes), as the password field of \texttt{POST /psu/auth} & protocol version & decoding \\
$N$ & 32 random bytes in the login page (\texttt{nipokNonce}); single use; TTL 60~s; at most 100{,}000 live nonces & authorization server; returned by the agent & nonce store \\
$\mathrm{id}_V$ & \texttt{bank} in the testbed; in a deployment, the issuer identifier of the authorization server & bank; set in the agent at enrollment & verification \\
$\mathit{cb}$ & SHA-256 of the DER leaf certificate of the bank's gateway; the agent hashes the certificate it receives; the server ignores a forwarded hash header unless configured to trust it & bank certificate; set in the server, updated at rotation & verification \\
$\mathrm{id}_P$ & UTF-8 bytes of the username registered at the bank, not normalized & bank account; fixed at enrollment & verification \\
$X$ & 32-byte canonical encoding of a point of order $\ell$; one per PSU and method at each bank & wallet; registered once per bank & registration (400) \\
Registration & \texttt{POST /psu/register} (username, method, public key) behind the onboarding gate (enforced in the testbed); 201, 400, 403, 409 & bank onboarding & 400, 403, 409 \\
Lockout & 5 consecutive failures, then 60~s, doubling per further failure, at most 900~s & bank policy & - \\
TPP & no NIPoK parameter; PAR, JARM, client authentication and certificate-bound tokens unchanged & - & - \\
\bottomrule
\end{tabular}

\end{floatpart}
\vspace{-1.5em}
\end{table*}

\begin{textpart}
\paragraph{Open-banking profiles.} NIPoK replaces only the login step
inside the authorization server, and the FAPI profiles leave the
authentication method to that server: FAPI~1.0 Advanced requires the
user to be authenticated to an appropriate level of assurance (LoA) without
fixing how~\cite{fapi1-advanced}, and FAPI~2.0 does not address user
authentication~\cite{fapi2-securityprofile}. National profiles built on
FAPI~1.0 Advanced, such as the UK Open Banking
Standard~\cite{obl-security-profile} and Open Finance
Brasil~\cite{ofb-security-profile}, also leave the method to the bank,
so the messages they specify between the TPP and the bank do not change.
A profile may fix how the result is reported:
Open Finance Brasil requires an authentication context class reference
(acr) value in the ID token, LoA2 for one
factor and LoA3 for several~\cite{ofb-security-profile}. A NIPoK login
is one possession factor, which corresponds to LoA2 and to the
authentication methods reference (amr) value
swk~\cite{rfc8176}; with a personal identification number (PIN) checked
at wallet unlock
(\S\MainSecConclusion{}) it would correspond to LoA3, with the amr
values swk, pin and mfa. The protocol version and the method behind
$\mathit{cb}$ could be published as additional authorization-server
metadata~\cite{rfc8414}; the prototype configures them instead.

These statements rest on the text of the profiles: we have not run the
prototype against a profile conformance suite. The envelope of the
prototype also departs from two of the profiles in its signature
algorithm. It signs tokens and JARM responses with EdDSA over Ed25519,
which FAPI~2.0 permits~\cite{fapi2-securityprofile}, whereas FAPI~1.0
Advanced allows only PS256 and ES256~\cite{fapi1-advanced} and Open
Finance Brasil requires PS256~\cite{ofb-security-profile}. A deployment
under those profiles would change this algorithm, which is independent
of the login step.
\end{textpart}

\FloatBarrier
\bibliographystyle{cas-model2-names}